\documentclass[reprint,aps,prd,nofootinbib,longbibliography,superscriptaddress,floatfix]{revtex4-2}
\usepackage[utf8]{inputenc}
\usepackage[T1]{fontenc}
\usepackage{array}[=2016-10-06]
\usepackage{amsmath,amssymb,bm,graphicx,booktabs,etoolbox}
\usepackage{multirow}
\usepackage{xcolor,tikz}
\usetikzlibrary{arrows.meta,calc,positioning,fit,backgrounds}
\usepackage[colorlinks,linkcolor=blue,citecolor=blue,urlcolor=blue]{hyperref}
\usepackage{cleveref}
\usepackage{placeins}
\newcommand{\ket}[1]{\lvert #1\rangle}
\newcommand{\bra}[1]{\langle #1\rvert}
\newcommand{\Tr}{\operatorname{Tr}}
\newcommand{\ii}{i}

\newcommand{\rhog}{\hat \rho_G}
\newcommand{\rhom}{\hat \rho_m}

\graphicspath{{figures/}}
\makeatletter
\patchcmd{\NAT@citexnum}{--\NAT@penalty}{-\NAT@penalty}{}{}
\let\papertocsubsection\l@subsection
\renewcommand{\l@subsection}[2]{%
 \ifnum\c@tocdepth>1\relax\papertocsubsection{#1}{#2}\fi}
\let\l@subsubsection\@gobbletwo
\makeatother
\AtBeginEnvironment{thebibliography}{\label{sec:references}}
\hypersetup{pdftitle={Adaptive thermal-state preparation with qubits and qumodes},pdfauthor={Athanasakos, Economou, Ramoa, Ringer, Sambasivam, Tejedor-Garcia}}
\begin{document}
\title{Adaptive thermal-state preparation with qubits and qumodes}

\author{Gloria Tejedor-Garc\'ia
}
\thanks{ \href{mailto:gloria.tejedorgarcia@stonybrook.edu}{gloria.tejedorgarcia@stonybrook.edu}}
\affiliation{Department of Physics and Astronomy, Stony Brook University, Stony Brook, NY 11794, USA}
\author{Dimitrios Athanasakos}

\affiliation{Quantum Technologies Group, HSBC, Singapore, 117439, Singapore}
\affiliation{Department of Physics and Astronomy, Stony Brook University, Stony Brook, NY 11794, USA}

\author{Mafalda Ram\^oa}
\affiliation{Department of Physics, Virginia Tech, Blacksburg, VA 24061, USA}
\affiliation{Virginia Tech Center for Quantum Information Science and Engineering, Blacksburg, VA 24061, USA}

\author{Bharath Sambasivam}
\affiliation{Department of Physics, Virginia Tech, Blacksburg, VA 24061, USA}
\affiliation{Virginia Tech Center for Quantum Information Science and Engineering, Blacksburg, VA 24061, USA}

\author{Sophia E. Economou}
\affiliation{Department of Physics, Virginia Tech, Blacksburg, VA 24061, USA}
\affiliation{Virginia Tech Center for Quantum Information Science and Engineering, Blacksburg, VA 24061, USA}

\author{Felix Ringer}
\affiliation{Department of Physics and Astronomy, Stony Brook University, Stony Brook, NY 11794, USA}

\begin{abstract}

Thermal fluctuations and quantum correlations shape the physics of interacting bosons, lattice field theories, and coupled light-matter systems. Simulating these systems at finite temperature on quantum devices requires preparing thermal ensembles rather than individual ground and excited eigenstates. We develop an adaptive approach to thermal-state preparation that combines qubits with bosonic modes, or qumodes. A central ingredient is a family of qubit-controlled loading circuits that encodes finite-rank thermal mixtures while respecting the symmetries of the physical system. Starting from these reference ensembles, the algorithm adaptively constructs a circuit that captures interactions by minimizing the physical free energy. We consider several representative lattice models, such as the Bose-Hubbard model across different interaction regimes, as well as hybrid light-matter systems such as the Jaynes-Cummings-Hubbard model and a molecule coupled to an optical cavity. We obtain efficient circuits and accurate finite-rank thermal states in both bosonic (qumode) and hybrid (qubit-qumode) settings. We further use the prepared states to compute time-dependent thermal correlation functions, including autocorrelations and out-of-time-ordered correlators, testing the thermal states on dynamical observables that are not included in the optimization objective. Together, these developments establish an efficient framework for investigating equilibrium properties and finite-temperature dynamics with qubit-qumode hybrid platforms.
\end{abstract}

\maketitle
\setcounter{tocdepth}{2}
\tableofcontents

\section{Introduction}
\label{sec}

Quantum simulations of interacting matter require preparing thermal states, whose equilibrium and dynamic properties are shaped by thermal fluctuations and quantum correlations. Unlike ground- and excited-state preparation, where the target is a single eigenstate, thermal-state preparation must reproduce a statistical mixture with temperature-dependent probabilities. At low temperatures, higher-energy states are exponentially suppressed, so a small part of the spectrum defines almost all of the thermal probability. At the same time, this regime can be particularly challenging to represent and sample classically, as accurately resolving the thermally relevant low-energy states may require substantial computational resources. This combination motivates low-rank approaches that truncate the Hamiltonian’s spectrum to the thermally relevant low-energy subspace, with the required rank determined by both the temperature and the spectral structure, including possible degeneracies.

Such low-rank approaches are particularly appealing for systems with bosonic degrees of freedom, whose Hilbert spaces can be infinite-dimensional even when only a few low-energy eigenstates contribute appreciably to the thermal ensemble. Bosonic lattice models and coupled light-matter systems are well suited to finite-temperature quantum simulation on hybrid qubit-qumode hardware. Bosonic degrees of freedom can be represented directly by continuous-variable (CV) modes, or qumodes, via occupations and quadratures \cite{braunstein2005,weedbrook2012}, while discrete-variable (DV) degrees of freedom, such as spins or fermionic occupations, can be represented by qubits. Combining them produces hybrid qubit-qumode (DV-CV) architectures that can natively encode systems such as coupled cavity arrays \cite{hartmann2006,greentree2006,angelakis2007}, coupled light-matter systems, the electronic and nuclear
dynamics of molecules~\cite{ruggenthaler2023,Taher:2026bqn,Yung:2013ijb,Shen:2017txh,
MacDonell:2021xwm,Valahu:2022kfg,Kang:2023xfb,Navickas:2024pmm,Dutta:2024cso,Athanasakos:2026vcx}, and lattice gauge theories or other interacting quantum field theories \cite{davoudi2021phonon,ale2025qed,ale2026gkp,than2026spinphonon,saner_aharonovbohm_2026,crane_hybrid_2026,Abel:2026gao,Wang:2026kcu,Araz:2026spn}. CV and hybrid DV-CV architectures represent bosons directly, which can reduce compilation overhead by avoiding decompositions into long sequences of qubit gates \cite{liu2026hybrid}.

Hybrid qubit-qumode control has been demonstrated experimentally in trapped ions, where internal states couple to motional modes \cite{leibfried2003,sutherland2021,araz2025}, neutral atoms in optical tweezers \cite{kaufman2012motion,shaw2025motion}, and superconducting circuits coupling qubits to microwave cavities \cite{gao2019exchange,eickbusch2022universal,chapman2023beamsplitter}. These platforms enable qubit-conditioned displacements, excitation exchange between qubits and qumodes, and mediated nonlinear operations. Recent constructions extend these capabilities to non-polynomial trigonometric gates \cite{chalermpusitarak2025fourier,rainaldi2026trig}.

Several quantum algorithms have been developed for thermal-state preparation in spin and fermionic systems. These include Gibbs-sampling methods \cite{poulin2009,temme2011,chen2023efficient,chen2025efficient}, quantum imaginary-time evolution \cite{motta2020}, variational approaches that optimize mixed states or purifications \cite{martyn2019,wuhsieh2019,verdon2019}, and dissipative protocols based on engineered system-bath interactions \cite{Ding2026Thermal,Farrell2026Thermal}. Hybrid strategies have also used qumodes as auxiliary resources for preparing thermal states for qubit-encoded models through CV-assisted thermal filtering \cite{zhang2021cvthermal} or variational spin-motion control in lattice gauge theories \cite{than2025thermalqcd}.

For bosonic Hamiltonians, thermal-state preparation can use either qubit-based encodings or direct CV representations. The former has been explored for interacting bosonic models by truncating and encoding their occupation numbers in qubit registers \cite{becker2026bosethermal}. Direct CV approaches include Gaussian thermal-state purifications for vibronic boson sampling \cite{huh2017thermal} and quantum Boltzmann machines that use imaginary-time operations to learn thermal states of effective Hamiltonians from data \cite{bangar2025cvqbm}. These two CV approaches address specific settings, relying on Gaussian thermal states or learned effective Hamiltonians. More generally, universal CV quantum computation requires non-Gaussian resources \cite{lloyd1999}, which are particularly relevant for capturing correlations induced by nonlinear interactions. Extending thermal-state preparation to such interacting bosonic and hybrid Hamiltonians therefore requires methods that can efficiently represent the thermally relevant spectrum while respecting the conserved quantities of the underlying Hamiltonian. In particular, leveraging CV architectures to prepare low-rank thermal ensembles within symmetry-constrained subspaces remains an open problem.

For variational thermal-state preparation, a central challenge is the evaluation of the entropy. The free-energy objective depends on both the mean energy of a trial ensemble and its entropy, but unlike energy expectation values, the entropy is a nonlinear function of the density matrix and is difficult to evaluate for a generic mixed state, even on a quantum computer. Proposed strategies include approximating the entropy through a truncated series \cite{wang2021thermal} and using a reference register whose measurable probabilities determine the spectrum of the prepared ensemble \cite{consiglio2024}. A useful way to retain direct access to the entropy, proposed by the TEPID-ADAPT algorithm~\cite{tepid2025}, is to construct an ensemble from orthogonal reference states with independently adjustable probabilities. Applying the same unitary to every reference state preserves orthogonality, so the probabilities remain the eigenvalues of the resulting density matrix. The von Neumann entropy then reduces to the Shannon entropy of these known probabilities \cite{martyn2019,verdon2019,consiglio2024,tepid2025,liu2021betavqe}. This separates the variational problem into finding a suitable basis and assigning its thermal weights, without reconstructing the full density matrix to evaluate the entropy. The first of these tasks is closely related to the weighted subspace-search variational quantum eigensolver (SSVQE)~\cite{nakanishi2019subspace}, and other variational approaches suggested in Refs.~\cite{guo2024concurrentvqe,grimsley2025more} which optimize a shared unitary to minimize a weighted sum of the energies of orthogonal states, with weights fixed in advance.
For qubit systems, TEPID-ADAPT proposed this construction in combination with adaptive circuit growth and variationally adjustable thermal weights to simultaneously prepare low-temperature Gibbs states and a low-energy eigenbasis \cite{tepid2025}. Unlike earlier adaptive Gibbs-state preparation protocols~\cite{warren2022adaptivevariationalalgorithmsquantum}, TEPID-ADAPT directly minimizes the free energy without introducing approximations to the objective function.

The variational quantum eigensolver (VQE) \cite{peruzzo2014variational} searches for low-energy states by minimizing the energy of a parameterized quantum circuit, known as the ansatz. In particular, ADAPT-VQE \cite{adapt2019,tang2021qubitadapt,yordanov2021qeb,zhang2021adaptx,farrell2024scadapt, hotadapt2025} constructs this ansatz adaptively rather than fixing its structure in advance. This algorithm iteratively appends operators to grow the ansatz, selecting among candidates in an operator pool based on their energy gradient. The CV-ADAPT-VQE algorithm we proposed extended adaptive circuit construction to interacting bosonic lattice models using CV gates \cite{cvadapt2026}. Related CV optimization approaches have also been explored \cite{Bharadwaj:2026byz}. As in variational and adaptive multistate eigensolvers \cite{nakanishi2019subspace,grimsley2025more}, the same circuit acts on several orthogonal inputs, and the gradients are evaluated over the ensemble rather than a single state. In thermal-state preparation, the statistical weights are additionally optimized
through free-energy minimization. The reference states must also be efficiently preparable on quantum hardware, either coherently or through repeated sampling. This makes the preparation of the input ensemble an essential part of a practical thermal-state algorithm.

In this work, we extend TEPID-ADAPT to interacting bosonic and hybrid DV-CV systems, representing bosonic degrees of freedom directly in qumodes and constructing adaptive circuits from native oscillator and qubit-qumode gates. 
We develop symmetry-adapted loading circuits to prepare a set of orthogonal bosonic and qubit-qumode reference states. Building on sideband control and oscillator state synthesis \cite{law1996,leibfried2003}, these circuits prepare each reference state while respecting conserved quantities such as particle number and parity. The reference states are then combined with independently adjustable probabilities to form the initial finite-rank ensemble. In the coherent approach, an auxiliary index register encodes these probabilities in its amplitudes and controls the loading of the corresponding reference states, yielding a purification of the mixed state. Alternatively, the same ensemble can be realized by classically sampling each reference state according to its variational probability.

\begin{figure*}[t]
\centering
\includegraphics[width=\textwidth]{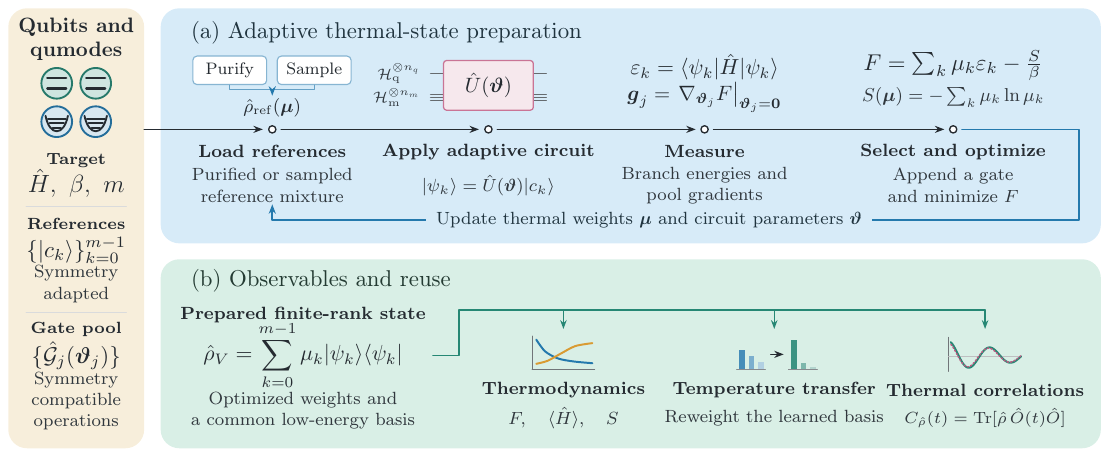}
\caption{Overview of adaptive thermal-state preparation with qubits and qumodes. (a) Orthogonal reference states are prepared by coherent loading or classical sampling. Qubits control the loading of bosonic references even for purely bosonic Hamiltonians. The shared adaptive circuit $\hat U(\boldsymbol\vartheta)$ acts on the physical system. Physical qubits are included for hybrid models, while loading ancillas are separate. Symmetry-compatible operations $\hat{\mathcal G}_j(\vartheta_j)$ are selected using free-energy gradients, and the adaptive circuit parameters and thermal probabilities are optimized. (b) We can use the resulting finite-rank density operator $\hat\rho_V$ to evaluate thermodynamic observables and as the initial state for time-dependent correlation functions. The learned basis and branch energies can also be reused at different temperatures by adjusting the thermal weights without changing the circuit. Single and triple wires denote qubits and qumodes, respectively. The register labels $\mathcal H_{\rm q}^{\otimes n_q}$ and $\mathcal H_{\rm m}^{\otimes n_m}$ specify the numbers of physical qubits and qumodes.}
\label{fig:overview}
\end{figure*}

A shared adaptive circuit then introduces interactions on top of these reference ensembles. At each step, we select symmetry-compatible gates based on free-energy gradients and optimize the circuit parameters and statistical weights to minimize the physical free energy. Because the weights of the reference ensemble determine the entropy, evaluating the objective requires measuring only the energies of its constituent states, which we refer to as branches. We can also reuse the learned basis at other temperatures by reweighting its branches, avoiding the need to reconstruct the adaptive circuit for each temperature. Fig.~\ref{fig:overview} summarizes our protocol and its applications.

We benchmark the protocol across four representative systems: the number-conserving Bose-Hubbard (BH) model, the parity-conserving bosonic Kitaev chain (BKC) with a Kerr nonlinearity, the Jaynes-Cummings-Hubbard (JCH) lattice, and a Pauli-Fierz (PF) molecule-cavity system. To assess the resulting states, we compute thermodynamic observables and compare them against exact values. Across different temperatures, the prepared states accurately reproduce finite-rank thermodynamic properties, including through temperature transfer by reweighting the learned branches. We further investigate their accuracy for dynamical observables beyond the optimization objective, including density-imbalance and bond-current autocorrelations in the BH model, electronic dipole autocorrelations in the PF model, and thermal out-of-time-ordered correlators (OTOCs) in the BKC model.

The remainder of this paper is organized as follows. Section~\ref{sec:method} introduces the hybrid gate set, variational ensemble, and adaptive optimization. Sections~\ref{sec:loading} and~\ref{sec:implementation} detail the symmetry-adapted loading circuits, operator pools, and resource requirements. Section~\ref{sec:applications} presents the numerical benchmarks and concludes with upper bounds on the CNOT cost of implementing their CV and hybrid gates on qubit-only hardware (Sec.~\ref{sec:cnot_resources}). Sections~\ref{sec:correlations} and~\ref{sec:OTOCs} examine dynamical correlation functions and OTOCs, respectively. Finally, we present our conclusions in Sec.~\ref{sec:conclusions}.
\section{Thermal-state preparation with qubits and qumodes}
\label{sec:method}

\subsection{Quantum computing with qubits and qumodes}
\label{sec:hybrid-gates}

\subsubsection*{Registers and notation}
\label{sec:Registers-and-notation}

A hybrid qubit-qumode quantum computer combines two-level systems (qubits) with harmonic-oscillator modes (qumodes). Qubits are used to represent spins, fermions, or two-level emitters, while qumodes naturally describe bosonic degrees of freedom, such as gauge fields, bosonic occupations on lattice sites, cavity photons, and molecular vibrations.

For $n_q$ physical qubits and $n_m$ qumodes, the full Hilbert space is
\begin{equation}
\begin{gathered}
\mathcal H=\mathcal H_{\rm q}^{\otimes n_q}\otimes\mathcal H_{\rm m}^{\otimes n_m},\\
\mathcal H_{\rm q}=\mathbb C^2,\;\; \mathcal H_{\rm m}\cong L^2(\mathbb R).
\end{gathered}
\label{eq:system-tensor-registers}
\end{equation}
We label the physical qubits by $q_r$, with $r=0,\ldots,n_q-1$, and the qumodes by $m_r$, with $r=0,\ldots,n_m-1$. We label the Pauli operators on qubit $r$ as $\hat X_r$, $\hat Y_r$, and $\hat Z_r$, with computational basis $\{\ket{\downarrow}_r,\ket{\uparrow}_r\}$. Qumode $r$ has the Fock basis $\{\ket{n}_r\}_{n=0}^{\infty}$, where $n$ counts the encoded bosonic excitations. Throughout this work, single and triple wires in circuit diagrams denote qubits and qumodes, respectively.

Suppressing the mode index, the bosonic annihilation and creation operators $\hat a$ and $\hat a^\dagger$ satisfy $[\hat a,\hat a^\dagger]=\hat I$, where $\hat I$ is the identity operator. The dimensionless quadrature operators $\hat q$, $\hat p$ and number operator $\hat N$ are
\begin{equation}
\hat q=\frac{\hat a^\dagger+\hat a}{\sqrt{2}},\qquad \hat p=\frac{\ii(\hat a^\dagger-\hat a)}{\sqrt{2}},\qquad \hat N=\hat a^\dagger\hat a,
\label{eq:quadratures}
\end{equation}
with $[\hat q,\hat p]=\ii\hat I$ and $\hat N\ket{n}=n\ket{n}$. For a multimode system, the total boson-number operator is $\hat N_{\rm tot}=\sum_r \hat N_r$, with eigenvalue $N_{\rm tot}$ in a fixed-particle-number sector.

\subsubsection*{Qubit and qumode gates}

We set $\hbar=1$ throughout, except in real-time correlation functions, where it is retained to make the physical time scales explicit. Gate amplitudes $\theta$ and phases $\phi$ are real. We denote the parameters of gate $j$ by $\boldsymbol{\vartheta}_j$: a one-parameter gate has $\boldsymbol{\vartheta}_j=\theta_j$, while a two-parameter gate has $\boldsymbol{\vartheta}_j=(\theta_j,\phi_j)$. We write $\boldsymbol{\vartheta}$ for the full set of adaptive circuit parameters.

Qubit operations include single-qubit rotations,
\begin{equation}
{\rm R}_A(\theta)=\exp\left(-\ii\frac{\theta}{2}\hat A\right),\qquad \hat A\in\{\hat X,\hat Y,\hat Z\},
\label{qubit_rot}
\end{equation}
and entangling gates such as CNOT and CZ.

For qumodes, the single-qumode Gaussian operations are the phase rotation,
\begin{equation}
{\rm R}(\theta)=\exp(\ii\theta\hat N),
\end{equation}
the displacement,
\begin{equation}
{\rm D}(\theta,\phi)=\exp\left[\theta(e^{\ii\phi}\hat a^\dagger-e^{-\ii\phi}\hat a)\right],
\end{equation}
and single-mode squeezing,
\begin{equation}
{\rm S}(\theta,\phi)=\exp\left[\frac{\theta}{2}(e^{-\ii\phi}\hat a^2-e^{\ii\phi}\hat a^{\dagger 2})\right].
\label{eq:single-mode-gates}
\end{equation}
Two-qumode Gaussian operations include the beam splitter,
\begin{equation}
{\rm BS}(\theta,\phi)=\exp\left[\theta(e^{\ii\phi}\hat a_i\hat a_j^\dagger-e^{-\ii\phi}\hat a_i^\dagger\hat a_j)\right],
\label{eq:beam-splitter}
\end{equation}
and two-mode squeezing,
\begin{equation}
{\rm S}_2(\theta,\phi)=\exp\left[\theta(e^{\ii\phi}\hat a_i\hat a_j-e^{-\ii\phi}\hat a_i^\dagger\hat a_j^\dagger)\right].
\label{eq:two-mode-gates}
\end{equation}
Beam splitters conserve total boson number. Single- and two-mode squeezing create or annihilate boson pairs and preserve global boson-number parity.

We also use the number-preserving non-Gaussian Kerr and cross-Kerr gates,
\begin{equation}
{\rm K}(\theta)=\exp(\ii\theta\hat N^2),\qquad {\rm CK}(\theta)=\exp(\ii\theta\hat N_i\hat N_j).
\label{eq:bosonicgenerators}
\end{equation}

Hybrid qubit-qumode gates include the $Z$-conditioned displacement
\begin{align}
{\rm CD}_Z(\theta,\phi) &= \exp\!\left[\theta \hat Z\otimes (e^{\ii\phi}\hat a^\dagger - e^{-\ii\phi}\hat a)\right]. \label{eq:conditional-displacement}
\end{align}
Additionally, we use red- and blue-sideband gates, which couple qubit transitions to changes in qumode occupation. Defining the qubit raising and lowering operators as $\hat\sigma^{\pm}=(\hat X\mp\ii\hat Y)/2$, with $\hat\sigma^{+}\ket{\downarrow}=\ket{\uparrow}$ and $\hat\sigma^{-}\ket{\uparrow}=\ket{\downarrow}$, these gates take the form:
\begin{align}
{\rm RSB}(\theta,\phi)&=\exp\left[-\ii\theta(e^{\ii\phi}\hat a\hat\sigma^{+}+e^{-\ii\phi}\hat a^\dagger\hat\sigma^{-})\right],\label{eq:loading-rsb}\\
{\rm BSB}(\theta,\phi)&=\exp\left[-\ii\theta(e^{\ii\phi}\hat a^\dagger\hat\sigma^{+}+e^{-\ii\phi}\hat a\hat\sigma^{-})\right].\label{eq:loading-bsb}
\end{align}
The red and blue sidebands couple $\ket{\downarrow}\ket{n}$ to $\ket{\uparrow}\ket{n-1}$ and $\ket{\uparrow}\ket{n+1}$, respectively, with effective rotation angles $\theta\sqrt{n}$ and $\theta\sqrt{n+1}$.

\subsubsection*{Molecular gate operations}

We denote the bonding and antibonding spatial orbitals by $p\in\{g,u\}$ and electron spins by $\sigma\in\{\alpha,\beta\}$, with fermionic creation and annihilation operators $\hat c_{p\sigma}^\dagger$ and $\hat c_{p\sigma}$, respectively. The electronic degrees of freedom are encoded in qubits through a fermion-to-qubit mapping. The molecular gate operations introduced below are independent of the particular mapping employed.

With this encoding, we define the spin-summed orbital transition, pair excitation, and antibonding-orbital population operators as
\begin{align}
\hat T&=\sum_{\sigma}\hat c_{u\sigma}^\dagger\hat c_{g\sigma},\label{eq:molecular-orbital-transition}\\
\hat{\mathrm{PE}}&=\hat c_{u\alpha}^\dagger\hat c_{u\beta}^\dagger\hat c_{g\beta}\hat c_{g\alpha},\label{eq:molecular-pair-excitation}\\
\hat N_u&=\sum_{\sigma}\hat c_{u\sigma}^\dagger\hat c_{u\sigma}.\label{eq:molecular-orbital-population}
\end{align}

The electronic double-excitation gates are
\begin{align}
\mathrm{DE}_Y(\theta)&=\exp\left[\theta(\hat{\mathrm{PE}}-\hat{\mathrm{PE}}^\dagger)\right],\label{eq:electronic-double-y}\\
\mathrm{DE}_X(\theta)&=\exp\left[-\ii\theta(\hat{\mathrm{PE}}+\hat{\mathrm{PE}}^\dagger)\right].\label{eq:electronic-double-x}
\end{align}
The orbital-population phase gate is
\begin{equation}
{\rm R}_u(\theta)=\exp(-\ii\theta\hat N_u).
\label{eq:electronic-orbital-phase}
\end{equation}

The Hermitian transition quadratures $\hat X_T=\hat T+\hat T^\dagger$ and $\hat Y_T=-\ii(\hat T-\hat T^\dagger)$ define two collective electron-photon operations. Replacing $\hat Z$ in Eq.~\eqref{eq:conditional-displacement} by $\hat X_T$ at phase zero or by $\hat Y_T$ at phase $\pi/2$ gives
\begin{align}
\mathrm{CD}_T^X(\theta)&=\exp\left[\theta\hat X_T\otimes(\hat a^\dagger-\hat a)\right],\label{eq:transition-conditioned-displacement-x}\\
\mathrm{CD}_T^Y(\theta)&=\exp\left[\ii\theta\hat Y_T\otimes(\hat a+\hat a^\dagger)\right].\label{eq:transition-conditioned-displacement-y}
\end{align}
The electronic factors act on the encoded qubits and the bosonic factors on the cavity mode, preserving the product of electronic inversion and photon number parity. The five operations $\mathrm{DE}_{X,Y}$, $\mathrm{R}_u$, and $\mathrm{CD}_T^{X,Y}$, together with $\mathrm{R}(\theta)$, $\mathrm{K}(\theta)$, and fixed-phase squeezing $\mathrm{S}(\theta,0)$, form the molecular adaptive pool.

\subsubsection*{Universality and implementation}

Conditional displacements combined with qubit rotations provide universal oscillator control~\cite{eickbusch2022universal, lloyd2000hybridquantumcomputing, PhysRevX.14.011055}. They can approximate unitary evolutions $\exp(-\ii t\hat H_{\rm hybrid})$ generated by polynomial hybrid Hamiltonians of the form:
\begin{equation}
\hat H_{\rm hybrid}=\sum_{\boldsymbol\nu}\hat\sigma_{\boldsymbol\nu}\otimes f_{\boldsymbol\nu}(\hat{\boldsymbol q},\hat{\boldsymbol p}).
\label{eq:hybrid-polynomial}
\end{equation}
Here $\hat\sigma_{\boldsymbol\nu}=\bigotimes_{j=0}^{n_q-1}\hat\sigma_{\nu_j}$ denotes a Pauli string, with $\nu_j\in\{I,X,Y,Z\}$ labeling $\hat I,\hat X,\hat Y,\hat Z$, respectively.
Ancilla-assisted constructions also enable the synthesis of non-polynomial trigonometric gates and their multimode counterparts~\cite{chalermpusitarak2025fourier, rainaldi2026trig}.

\subsection{Thermal ansatz and free-energy principle}
\label{sec:method-ansatz}

In this section and Sec.~\ref{sec:method-adapt}, we review TEPID-ADAPT \cite{tepid2025}. This section covers the overall structure of the algorithm, while the next section focuses on its adaptive component.

At finite temperature, a system in thermal equilibrium is generally described by a statistical mixture of energy eigenstates. Our goal is to variationally prepare a density operator that reproduces this ensemble. We consider a quantum system with Hamiltonian $\hat H$ acting on a $d$-dimensional Hilbert space. We set $k_{\rm B}=1$, such that the inverse temperature is $\beta=1/T$. In this case, the Gibbs state, partition function, and equilibrium free energy can be written
\begin{equation}
\hat\rho_G=\frac{e^{-\beta\hat H}}{Z},\qquad Z=\Tr e^{-\beta\hat H},\qquad F_{\rm G}=-\beta^{-1}\ln Z.
\label{eq:gibbs}
\end{equation}
For a trial density operator $\hat\rho$, the free energy
\begin{equation}
F(\hat\rho)=\Tr(\hat\rho\hat H)-\beta^{-1}S(\hat\rho)
\label{eq:free_energy}
\end{equation}
balances its mean energy $\Tr(\hat\rho\hat H)$ against its von Neumann entropy,
\begin{equation}
S(\hat\rho)=-\Tr(\hat\rho\ln\hat\rho).
\label{eq:entropy}
\end{equation}
The free energy difference satisfies
\begin{equation}
F(\hat\rho)-F_{\rm G}=\beta^{-1}D(\hat\rho\Vert\hat\rho_G)\geq0,
\label{eq:gibbsvariational}
\end{equation}
where $D(\hat\rho\Vert\hat\sigma)=\Tr\left[\hat\rho\left(\ln\hat\rho-\ln\hat\sigma\right)\right]$ is the quantum relative entropy. From Eq.~\eqref{eq:gibbsvariational}, we can see that the Gibbs state minimizes the free energy. Therefore, we can prepare the Gibbs state by minimizing the free energy of a suitable variational state.

At sufficiently low temperatures, highly excited states have exponentially small thermal populations, motivating a finite-rank approximation that retains only $m\leq d$ states. Writing
\begin{equation}
\hat H\ket{E_k}=E_k\ket{E_k},\qquad E_0\leq E_1\leq\cdots\leq E_{d-1},
\end{equation}
the lowest free energy at fixed rank $m$ is obtained by retaining the lowest $m$ eigenstates and assigning them renormalized Boltzmann weights~\cite{tepid2025}. This defines the ideal rank-$m$ thermal state,
\begin{align}
\hat\rho_m&=\frac{1}{Z_m}\sum_{k=0}^{m-1}e^{-\beta E_k}\ket{E_k}\bra{E_k},
\label{eq:ranktarget}\\
Z_m&=\sum_{k=0}^{m-1}e^{-\beta E_k},\qquad F_m=-\beta^{-1}\ln Z_m.\nonumber
\end{align}
For $m=d$, this reduces to the full Gibbs state, $\hat\rho_m=\hat\rho_G$. 

To approximate $\hat\rho_m$, we start with $m$ orthonormal, efficiently preparable reference states $\{\ket{c_k}\}_{k=0}^{m-1}$, such as distinct Fock configurations in a bosonic symmetry sector, with probabilities $\mu_k$. A shared parameterized unitary $\hat U(\bm\vartheta)$ maps each reference state $\ket{c_k}$ to the corresponding branch state $\ket{\psi_k(\bm\vartheta)}=\hat U(\bm\vartheta)\ket{c_k}$. The resulting variational density operator is given by
\begin{align}
\hat\rho_V(\bm\mu,\bm\vartheta)
&=\sum_{k=0}^{m-1}\mu_k\ket{\psi_k(\bm\vartheta)}\bra{\psi_k(\bm\vartheta)},
\label{eq:ansatz}\\
\mu_k&\geq 0, \qquad \sum_k\mu_k=1.\nonumber
\end{align}
The shared unitary preserves orthonormality, so $\hat\rho_V\ket{\psi_k(\bm\vartheta)}=\mu_k\ket{\psi_k(\bm\vartheta)}$. The circuit determines the branch basis, while the probabilities $\mu_k$ determine the spectrum and entropy of $\hat\rho_V$.

The entropy and free energy are
\begin{align}
S(\bm\mu)&=-\sum_k\mu_k\ln\mu_k,
\label{eq:variational_entropy}\\
F(\bm\mu,\bm\vartheta)&=\sum_k\mu_k\varepsilon_k(\bm\vartheta)+\beta^{-1}\sum_k\mu_k\ln\mu_k,
\label{eq:freeenergy}
\end{align}
where the $\varepsilon_k(\bm\vartheta)$ denote the branch energies $\varepsilon_k(\bm\vartheta)=\bra{c_k}\hat U^\dagger(\bm\vartheta)\hat H\hat U(\bm\vartheta)\ket{c_k}$. Thus, to evaluate the free energy, we can calculate the entropy term classically from the probabilities $\mu_k$, while the energy term can be evaluated on a quantum computer. A classical optimizer minimizes $F(\bm\mu,\bm\vartheta)$ over $\bm\vartheta$ and $\bm\mu$.

To assess the accuracy of our state preparation protocol, we decompose the total free-energy error into two contributions: the variational preparation error and the rank-truncation error,
\begin{align}
\Delta F_{\rm opt}&=F(\hat\rho_V)-F_m,\nonumber\\
\Delta F_{\rm trunc}&=F_m-F_{\rm G}=-\beta^{-1}\ln w_m,\quad w_m=Z_m/Z.
\label{eq:rank_errors}
\end{align}
Here, $\Delta F_{\rm opt}$ quantifies the variational error relative to the rank-$m$ target, while $\Delta F_{\rm trunc}$ accounts for the error introduced by retaining only the $m$ lowest-energy eigenstates. The quantity $w_m$ is the total Gibbs probability of these states. The total free-energy error is then given by $F(\hat\rho_V)-F_{\rm G}=\Delta F_{\rm opt}+\Delta F_{\rm trunc}$. Thus, once $\Delta F_{\rm opt}\ll\Delta F_{\rm trunc}$, further optimization at fixed rank has little effect on the total error.

\subsection{Adaptive circuit construction and temperature transfer}
\label{sec:method-adapt}

We use CV-ADAPT-VQE to construct the shared circuit by iteratively adding symmetry-compatible parameterized gates $\hat{\mathcal G}_j(\bm\vartheta_j)$ from a gate pool, where $\bm\vartheta_j$ collects the independent parameters of gate $j$. Here, we review the adaptive procedure that we use in this work. After $n$ additions, the circuit is
\begin{equation}
\hat U_n(\bm\vartheta)=\hat{\mathcal G}_{j_n}(\bm\vartheta_n)\cdots\hat{\mathcal G}_{j_1}(\bm\vartheta_1),
\label{eq:adaptunitary}
\end{equation}
where $j_\ell$ labels the gate selected at step $\ell$, while $\bm\vartheta_\ell$ denotes its independent variational parameters in the circuit. At each ADAPT iteration, we evaluate the free-energy gradients with respect to the independent parameters of the eligible pool operations at the identity reference point, $\bm\vartheta_j=\bm 0$. Since unitary transformations preserve the ensemble entropy, these gradients depend only on the mean energy and reduce to weighted sums of the individual branch-energy gradients:
\begin{equation}
\begin{aligned}
\bm g_j
&=\left.\nabla_{\bm\vartheta_j}F\!\left(\hat{\mathcal G}_j(\bm\vartheta_j)\hat\rho_V\hat{\mathcal G}_j^\dagger(\bm\vartheta_j)\right)\right|_{\bm\vartheta_j=\bm 0}\\
&=\left.\sum_k\mu_k\nabla_{\bm\vartheta_j}\varepsilon_k^{(j)}(\bm\vartheta_j)\right|_{\bm\vartheta_j=\bm 0},
\end{aligned}
\label{eq:poolgradient}
\end{equation}
where $\varepsilon_k^{(j)}(\bm\vartheta_j)=\bra{\psi_k}\hat{\mathcal G}_j^\dagger(\bm\vartheta_j)\hat H\hat{\mathcal G}_j(\bm\vartheta_j)\ket{\psi_k}$. We can estimate these gradients directly on the ensemble or separately on each branch, allocating shots according to $\mu_k$. For gates with a variable phase, $\bm\vartheta_j=(\theta_j,\phi_j)$, and we evaluate the gradient at $(\theta_j,\phi_j)=(0,0)$. For fixed-phase pool operations, only the amplitude is an independent parameter, and its derivative is evaluated at zero amplitude with the prescribed phase held fixed. The phase derivative vanishes at zero amplitude because $\hat{\mathcal G}_j(0,\phi_j)=\hat I$ for all $\phi_j$. We rank candidate operators by the Euclidean norm $\|\bm g_j\|_2$, which therefore reduces to the magnitude of the amplitude derivative at the specified phase.

\begin{figure}[tbp]
\centering
\includegraphics[width=\columnwidth]{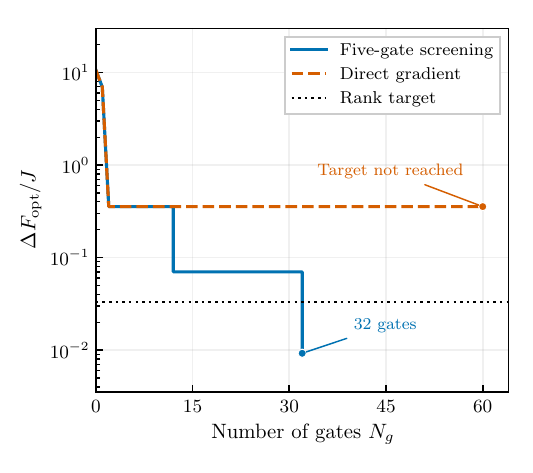}
\caption{Supplementary matched comparison of five-gate screening (solid blue) and direct gradient selection (dashed orange) for the Bose-Hubbard model with $n_m=3$, $N_{\rm tot}=9$, $\Lambda_{\mathrm{BH}}=+3$, $\beta J\simeq 0.25$, and $m=3$. Both use the same fresh initialization. The dotted line marks the common target $\tau_m/J\simeq 0.033$. Screening reaches the target at $N_g=32$ with error $0.0092J$, while direct gradient selection remains above target through $N_g=60$ with error $0.36J$.}
\label{fig:bh_screening_comparison}
\end{figure}

One standard ADAPT-VQE iteration appends the gate with the largest gradient norm. In our case, we test the five highest-ranked candidates individually, temporarily appending each gate and optimizing only its own parameters while holding the existing circuit and thermal probabilities fixed. From the five candidates, we select the one yielding the lowest trial free energy. In the BH example of Fig.~\ref{fig:bh_screening_comparison}, five-gate screening reaches the free-energy target with 32 gates, while direct gradient selection remains above the same target through 60 gates. Both runs start from the same reference ensemble.

After accepting a gate from the pool, we jointly reoptimize the thermal probabilities and the active circuit parameters. This procedure is repeated until we reach the desired accuracy. The numerical details are described in Sec.~\ref{sec:protocol}. For $m=1$, the entropy vanishes and the method reduces to a ground-state ADAPT-VQE~\cite{adapt2019} scheme with candidate screening. For $m>1$, the method prepares thermal states and corresponds to the TEPID-ADAPT protocol~\cite{tepid2025}.

In our simulation, we parameterize the probabilities using $m-1$ Givens rotation angles (Sec.~\ref{sec:method-transfer}) and optimize these angles jointly with the circuit parameters. Once we have optimized a circuit at a particular temperature, we can reuse the branch energies to classically calculate the optimal thermal probabilities for the same basis at other temperatures via Eq.~\eqref{eq:profiledweights}.

Alternatively, following an approach analogous to that employed in HOT-ADAPT-VQE~\cite{hotadapt2025}, the thermal probabilities can be optimized analytically at fixed circuit parameters $\bm\vartheta$. Minimizing the free energy over $\bm\mu$ gives the optimal probabilities and the corresponding profiled free energy,
\begin{align}
\mu_k^\star(\bm\vartheta;\beta)&=\frac{e^{-\beta\varepsilon_k(\bm\vartheta)}}{\sum_l e^{-\beta\varepsilon_l(\bm\vartheta)}},
\label{eq:profiledweights}\\
F_{\rm prof}(\bm\vartheta)&=-\beta^{-1}\ln\sum_k e^{-\beta\varepsilon_k(\bm\vartheta)}.
\label{eq:profiledfreeenergy}
\end{align}

\subsection{Preparation routes}
\label{sec:method-transfer}

The variational ensemble in Eq.~\eqref{eq:ansatz} can be prepared in two equivalent ways: coherent purification or classical sampling. In the coherent approach, an auxiliary index register $R$ contains $n_R=\lceil\log_2m\rceil$ qubits, initialized in $\ket{\downarrow}_R^{\otimes n_R}$, which encode the reference-state labels and corresponding probabilities. Following Ref.~\cite{tepid2025}, a sequence of $m-1$ Givens rotations, denoted by $\hat U_\mu(\bm\varphi)$, prepares the register in a superposition of $m$ orthogonal index states,
\begin{equation}
\begin{aligned}
\ket{\xi(\bm\varphi)}_R&=\hat U_\mu(\bm\varphi)\ket{\downarrow}_R^{\otimes n_R}\\
&=\sum_{k=0}^{m-1}\sqrt{\mu_k(\bm\varphi)}\ket{\bm\eta^{(k)}}_R,
\end{aligned}
\label{eq:givensweights}
\end{equation}
where
\begin{equation}
\hat U_\mu(\bm\varphi)=
\prod_{k=0}^{m-2}\hat G^{(k,k+1)}(\varphi_k)
\end{equation}
with the rotations applied in increasing order of $k$, starting with $\hat G^{(0,1)}(\varphi_0)$. Here $\ket{\bm\eta^{(k)}}_R$ is the computational basis state encoding the integer $k$ in binary. Each index state labels a distinct reference branch, while its squared amplitude gives the corresponding thermal probability. The $m-1$ independent angles $\bm\varphi=(\varphi_0,\ldots,\varphi_{m-2})$ parameterize these amplitudes as
\begin{equation}
\sqrt{\mu_k(\bm\varphi)}=
\begin{cases}
\displaystyle\left(\prod_{j=0}^{k-1}\sin\varphi_j\right)\cos\varphi_k, & 0\leq k<m-1,\\[6pt]
\displaystyle\prod_{j=0}^{m-2}\sin\varphi_j, & k=m-1,
\end{cases}
\label{eq:weightparametrization}
\end{equation}
with $\varphi_j\in[0,\pi/2]$ and the convention that an empty product equals unity. This parameterization guarantees nonnegative and normalized probabilities. The angles are optimized jointly with the adaptive circuit parameters to minimize the free energy.

The index register then controls the preparation of the corresponding physical reference states $\ket{c_k}$ in the system register $S$. Applying the shared adaptive circuit to the physical system yields the joint state $\ket{\Psi}$, a purification of the variational ensemble $\hat \rho_V$:
\begin{equation}
\ket{\Psi}=\sum_{k=0}^{m-1}\sqrt{\mu_k}\ket{\bm\eta^{(k)}}_R\ket{\psi_k}_S,\qquad \hat\rho_V=\Tr_R\ket{\Psi}\bra{\Psi}.
\label{eq:purification}
\end{equation}

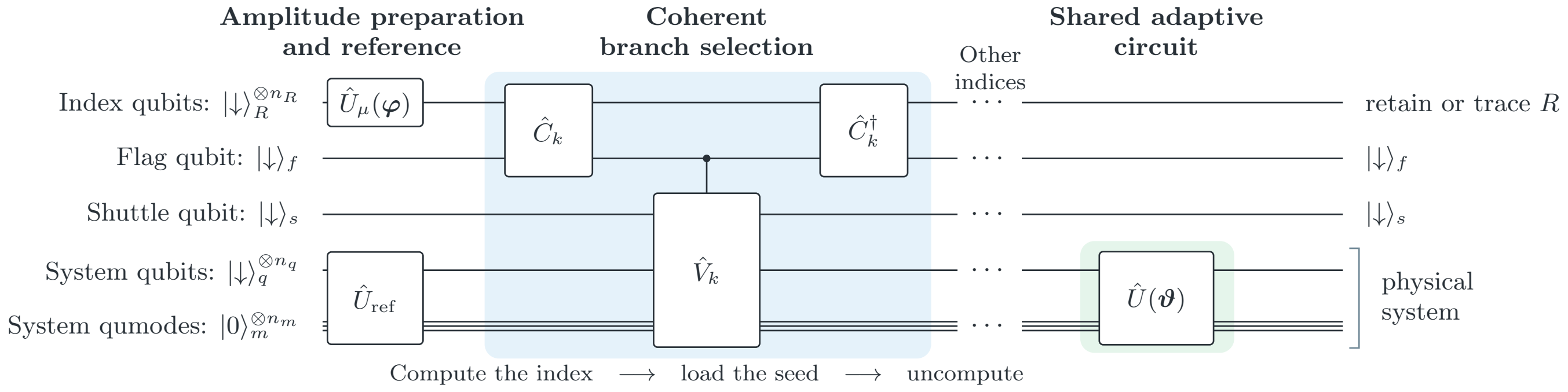
\begin{figure*}[t]
\centering
\begingroup%
\definecolor{loadArchBlue}{RGB}{229,242,250}%
\definecolor{loadArchGreen}{RGB}{229,245,235}%
\definecolor{loadArchInk}{RGB}{40,48,55}%
\definecolor{loadArchRule}{RGB}{113,137,151}%
\resizebox{\linewidth}{!}{%
\begin{tikzpicture}[
 x=1cm,y=1cm,
 font=\small,
 text=loadArchInk,
 line width=.55pt,
 loadArchGate/.style={draw=loadArchInk,fill=white,rounded corners=1.4pt,
   minimum width=1.18cm,minimum height=.44cm,inner sep=3pt},
 loadArchTitle/.style={font=\small\bfseries,align=center},
 loadArchLabel/.style={anchor=east,font=\small},
 loadArchOutput/.style={anchor=west,font=\small}
]
 \fill[loadArchBlue,rounded corners=5pt] (4.88,-.02) rectangle (10.39,3.52);
 \fill[loadArchGreen,rounded corners=5pt] (12.23,.05) rectangle (14.13,1.43);

 \node[loadArchTitle] at (3.49,4.02) {Amplitude preparation\\and reference};
 \node[loadArchTitle] at (7.62,4.02) {Coherent\\branch selection};
 \node[loadArchTitle] at (13.17,4.02) {Shared adaptive\\circuit};

 \node[loadArchLabel] at (2.72,3.14) {Index qubits: $\ket{\downarrow}_R^{\otimes n_R}$};
 \node[loadArchLabel] at (2.72,2.45) {Flag qubit: $\ket{\downarrow}_f$};
 \node[loadArchLabel] at (2.72,1.76) {Shuttle qubit: $\ket{\downarrow}_s$};
 \node[loadArchLabel] at (2.72,1.07) {System qubits: $\ket{\downarrow}_q^{\otimes n_q}$};
 \node[loadArchLabel] at (2.72,.38) {System qumodes: $\ket{0}_m^{\otimes n_m}$};

 \foreach \yy in {3.14,2.45,1.76,1.07}{
   \draw[loadArchInk] (2.88,\yy)--(15.47,\yy);
 }
 \foreach \off in {-.055,0,.055}{
   \draw[loadArchInk] (2.88,.38+\off)--(15.47,.38+\off);
 }

 \node[loadArchGate] at (3.53,3.14) {$\hat U_{\mu}(\bm\varphi)$};
 \node[loadArchGate,minimum height=1.14cm] at (3.53,.725) {$\hat U_{\rm ref}$};

 \node[loadArchGate,minimum width=1.08cm,minimum height=1.14cm]
   at (5.67,2.795) {$\hat C_k$};
 \draw[loadArchInk] (7.62,2.45)--(7.62,1.99);
 \fill[loadArchInk] (7.62,2.45) circle (.047);
 \node[loadArchGate,minimum width=1.31cm,minimum height=1.90cm]
   at (7.62,1.07) {$\hat V_k$};
 \node[loadArchGate,minimum width=1.08cm,minimum height=1.14cm]
   at (9.56,2.795) {$\hat C_k^\dagger$};

 \node[font=\footnotesize,align=center] at (7.62,-.22)
   {Compute the index\quad $\longrightarrow$\quad load the seed\quad $\longrightarrow$\quad uncompute};

 \foreach \yy in {3.14,2.45,1.76,1.07,.38}{
   \fill[white] (10.72,\yy-.12) rectangle (11.51,\yy+.12);
   \node[font=\normalsize] at (11.11,\yy) {$\cdots$};
 }
 \node[font=\footnotesize,align=center] at (11.12,3.57) {Other\\indices};

 \node[loadArchGate,minimum width=1.41cm,minimum height=1.15cm,
   fill=white] at (13.17,.725) {$\hat U(\bm\vartheta)$};

 \node[loadArchOutput] at (15.63,3.14) {retain or trace $R$};
 \node[loadArchOutput] at (15.63,2.45) {$\ket{\downarrow}_f$};
 \node[loadArchOutput] at (15.63,1.76) {$\ket{\downarrow}_s$};
 \draw[loadArchRule] (15.55,.11)--(15.67,.11)--(15.67,1.34)--(15.55,1.34);
 \node[loadArchOutput,align=left] at (15.83,.725) {physical\\system};
\end{tikzpicture}%
}%
\endgroup%
\caption{Coherent preparation of the reference ensemble [Eq.~\eqref{eq:loading-map}]. The circuits $\hat U_\mu(\bm\varphi)$ and $\hat U_{\rm ref}$ prepare the index register and common physical reference, respectively. For each branch $k$, the comparison $\hat C_k$ flips the flag qubit $f$ when the index register is in $\ket{\bm\eta^{(k)}}_R$, controlling the branch operation $\hat V_k$, and $\hat C_k^\dagger$ resets $f$. The completed loading sequence also resets the shuttle qubit $s$. The shared adaptive circuit $\hat U(\bm\vartheta)$ subsequently acts only on the physical system. Physical system qubits are present only in hybrid models, and single and triple wires denote qubits and qumodes, respectively.}
\label{fig:loading-architecture}
\end{figure*}

Alternatively, the same ensemble can be prepared through classical sampling, without a coherent index register. On each circuit execution, an index $k$ is drawn with probability $\mu_k$, the corresponding reference state $\ket{c_k}$ is prepared, and the shared circuit $\hat U(\bm\vartheta)$ is applied. Averaging measurements of a system observable $\hat O$ over these executions gives
\begin{equation}
\langle\hat O\rangle_{\hat\rho_V}=\Tr (\hat\rho_V\hat O)=\sum_{k=0}^{m-1}\mu_k\bra{\psi_k} \hat O \ket{\psi_k}.
\label{eq:sampled-observable}
\end{equation}
Thus, classical sampling produces the same system expectation values as the reduced state in Eq.~\eqref{eq:purification}. Alternatively, we can estimate the expectation value of $\hat O$ separately for each branch and compute the weighted average using the known probabilities $\mu_k$. 

This route is ancilla-free with respect to the purification register: it removes the index qubits and their comparison flag. A temporary shuttle qubit may still be required to prepare a bosonic reference, as described in Sec.~\ref{sec:loading}. The sampled states can also be evolved to measure thermal dynamics. However, protocols requiring coherence between branches must use the purification approach. This includes protocols such as the thermofield-double-based measurement of regularized OTOCs discussed in Sec.~\ref{sec:OTOCs}. The shared unitary $\hat U(\bm\vartheta)$ can still be optimized without the purification register, which can be introduced afterward for applications requiring coherence between branches.
\section{Symmetry-adapted loading circuits}
\label{sec:loading}

We now describe the circuits that prepare the physical reference states $\{\ket{c_k}\}_{k=0}^{m-1}$ in the targeted symmetry sectors, such as fixed particle number or total parity.

\subsection{Index-controlled preparation}
\label{sec:loading-index}

Once the index register $R$ is prepared in the superposition $\ket{\xi(\bm\varphi)}_R$ of Eq.~\eqref{eq:givensweights}, we initialize the physical system in
\begin{equation}
\ket{\mathrm{vac}}_S=\ket{\downarrow}_q^{\otimes n_q}\otimes\ket{0}_m^{\otimes n_m},
\label{eq:loading-system-vacuum}
\end{equation}
where $q$ and $m$ denote the physical qubit and qumode registers, respectively. For purely bosonic models, $n_q=0$ and we omit the qubit factor. An index-independent unitary $\hat U_{\rm ref}$ first prepares a common system reference $\ket{c_{\rm ref}}_S=\hat U_{\rm ref}\ket{\mathrm{vac}}_S$. We then implement the transformation
\begin{equation}
\sum_{k=0}^{m-1}\sqrt{\mu_k}\ket{\bm\eta^{(k)}}_R\ket{c_{\rm ref}}_S\longmapsto\sum_{k=0}^{m-1}\sqrt{\mu_k}\ket{\bm\eta^{(k)}}_R\ket{c_k}_S
\label{eq:loading-map}
\end{equation}
using a controlled loading unitary
\begin{align}
\hat U_{\rm load}&=\sum_{k=0}^{m-1}\hat P_k^{(R)}\otimes\hat V_k+\left(\hat I_R-\sum_{k=0}^{m-1}\hat P_k^{(R)}\right)\otimes\hat I_S,
\label{eq:loading-multiplexer}\\
\hat P_k^{(R)}&=\ket{\bm\eta^{(k)}}_R\!\bra{\bm\eta^{(k)}}_R,\nonumber
\end{align}
where $\hat V_k$ is a branch-dependent unitary satisfying $\hat V_k\ket{c_{\rm ref}}=\ket{c_k}$, $\hat P_k^{(R)}$ is a projector onto the index state associated with branch $k$, and the second term in $\hat U_{\rm load}$ leaves unused index states unchanged to preserve unitarity on the full register. The conditional operations $\hat V_k$ use two auxiliary qubits initialized in $\ket{\downarrow}$: a flag qubit $f$ that identifies the selected branch and controls the application of $\hat V_k$, and a temporary shuttle qubit $s$ that transfers bosonic excitations. Because all auxiliary degrees of freedom used for loading are qubits, even purely bosonic target Hamiltonians require both qubit and qumode resources. Both $f$ and $s$ are reset to $|\downarrow\rangle$ after loading.

\begin{figure*}[t]
\centering
\begingroup%
\definecolor{loadMotifBlue}{RGB}{232,243,251}%
\definecolor{loadMotifGreen}{RGB}{232,246,236}%
\definecolor{loadMotifPeach}{RGB}{252,241,225}%
\definecolor{loadMotifInk}{RGB}{40,48,55}%
\resizebox{\linewidth}{!}{%
\begin{tikzpicture}[
 x=1cm,y=1cm,
 font=\small,
 text=loadMotifInk,
 line width=.55pt,
 loadMotifGate/.style={draw=loadMotifInk,fill=white,rounded corners=1.2pt,
   minimum width=1.04cm,inner sep=2pt},
 loadMotifLabel/.style={anchor=east,font=\footnotesize},
 loadMotifTitle/.style={font=\small\bfseries,anchor=west},
 loadMotifMap/.style={font=\small,align=center}
]

 \begin{scope}
   \fill[loadMotifBlue,rounded corners=5pt] (0,.03) rectangle (5.65,4.48);
   \node[loadMotifTitle] at (.20,4.12) {(a) Number transfer};
   \node[loadMotifLabel] at (1.56,3.42) {$\ket{\uparrow}_f$};
   \node[loadMotifLabel] at (1.56,2.75) {$\ket{n_a}_a$};
   \node[loadMotifLabel,align=right] at (1.56,2.08) {$\ket{\downarrow}_s$};
   \node[loadMotifLabel] at (1.56,1.41) {$\ket{n_b}_b$};
   \draw (1.73,3.42)--(5.29,3.42);
   \draw (1.73,2.08)--(4.95,2.08);
   \foreach \yy in {2.75,1.41}{
     \foreach \off in {-.055,0,.055}{
       \draw (1.73,\yy+\off)--(5.29,\yy+\off);
     }
   }
   \draw (2.64,3.42)--(2.64,2.98);
   \fill (2.64,3.42) circle (.046);
   \node[loadMotifGate,minimum height=1.13cm] at (2.64,2.415) {${\rm RSB}_a$};
   \draw (4.22,3.42)--(4.22,2.31);
   \fill (4.22,3.42) circle (.046);
   \node[loadMotifGate,minimum height=1.13cm] at (4.22,1.745) {${\rm RSB}_b$};
   \node[font=\footnotesize,anchor=west,inner sep=1pt] at (5.01,2.08) {$\ket{\downarrow}_s$};
   \node[loadMotifMap] at (2.825,.66)
     {$\ket{n_a,n_b}_{ab}\to\ket{n_a-1,n_b+1}_{ab}$};
   \node[font=\footnotesize] at (2.825,.26) {Two controlled red-sideband pulses};
 \end{scope}

 \begin{scope}[xshift=5.88cm]
   \fill[loadMotifGreen,rounded corners=5pt] (0,.03) rectangle (5.65,4.48);
   \node[loadMotifTitle] at (.20,4.12) {(b) Pair loading};
   \node[loadMotifLabel] at (1.56,3.42) {$\ket{\uparrow}_f$};
   \node[loadMotifLabel] at (1.56,2.75) {$\ket{n_a}_a$};
   \node[loadMotifLabel,align=right] at (1.56,2.08) {$\ket{\downarrow}_s$};
   \node[loadMotifLabel] at (1.56,1.41) {$\ket{n_b}_b$};
   \draw (1.73,3.42)--(5.29,3.42);
   \draw (1.73,2.08)--(4.95,2.08);
   \foreach \yy in {2.75,1.41}{
     \foreach \off in {-.055,0,.055}{
       \draw (1.73,\yy+\off)--(5.29,\yy+\off);
     }
   }
   \draw (2.64,3.42)--(2.64,2.98);
   \fill (2.64,3.42) circle (.046);
   \node[loadMotifGate,minimum height=1.13cm] at (2.64,2.415) {${\rm BSB}_a$};
   \draw (4.22,3.42)--(4.22,2.31);
   \fill (4.22,3.42) circle (.046);
   \node[loadMotifGate,minimum height=1.13cm] at (4.22,1.745) {${\rm RSB}_b$};
   \node[font=\footnotesize,anchor=west,inner sep=1pt] at (5.01,2.08) {$\ket{\downarrow}_s$};
   \node[loadMotifMap] at (2.825,.66)
     {$\ket{n_a,n_b}_{ab}\to\ket{n_a+1,n_b+1}_{ab}$};
   \node[font=\footnotesize] at (2.825,.26) {Controlled blue and red sidebands};
 \end{scope}

 \begin{scope}[xshift=11.76cm]
   \fill[loadMotifPeach,rounded corners=5pt] (0,.03) rectangle (5.65,4.48);
   \node[loadMotifTitle] at (.20,4.12) {(c) Single-boson addition};
   \node[loadMotifLabel] at (1.56,3.42) {$\ket{\uparrow}_f$};
   \node[loadMotifLabel,align=right] at (1.56,2.42) {$\ket{\downarrow}_s$};
   \node[loadMotifLabel] at (1.56,1.41) {$\ket{n_a}_a$};
   \draw (1.73,3.42)--(5.29,3.42);
   \draw (1.73,2.42)--(4.95,2.42);
   \foreach \off in {-.055,0,.055}{
     \draw (1.73,1.41+\off)--(5.29,1.41+\off);
   }
   \draw (2.64,3.42)--(2.64,2.65);
   \fill (2.64,3.42) circle (.046);
   \node[loadMotifGate,minimum height=1.47cm] at (2.64,1.915) {${\rm BSB}_a$};
   \draw (4.22,3.42)--(4.22,2.64);
   \fill (4.22,3.42) circle (.046);
   \node[loadMotifGate,minimum height=.44cm,minimum width=.74cm]
     at (4.22,2.42) {$\hat X_s$};
   \node[font=\footnotesize,anchor=west,inner sep=1pt] at (5.01,2.42) {$\ket{\downarrow}_s$};
   \node[loadMotifMap] at (2.825,.66) {$\ket{n_a}_a\to\ket{n_a+1}_a$};
   \node[font=\footnotesize] at (2.825,.26) {Controlled blue sideband and reset};
 \end{scope}
\end{tikzpicture}%
}%
\endgroup%
\caption{Elementary seed-loading circuits, active when the flag is $\ket{\uparrow}_f$. (a) Two red-sideband pulses transfer one boson between modes. (b) A blue-sideband pulse followed by a red-sideband pulse adds a pair (the two modes may coincide). (c) A blue-sideband pulse and a flag-controlled shuttle flip add one boson with unrestricted parity. Every completed motif returns the shuttle to $\ket{\downarrow}_s$. The controlled sidebands are decomposed into uncontrolled sideband pulses and qubit gates in Appendix~\ref{app:loading-details}. In the sampled implementation, the same motifs run without the flag controls.}
\label{fig:loading-motifs}
\end{figure*}
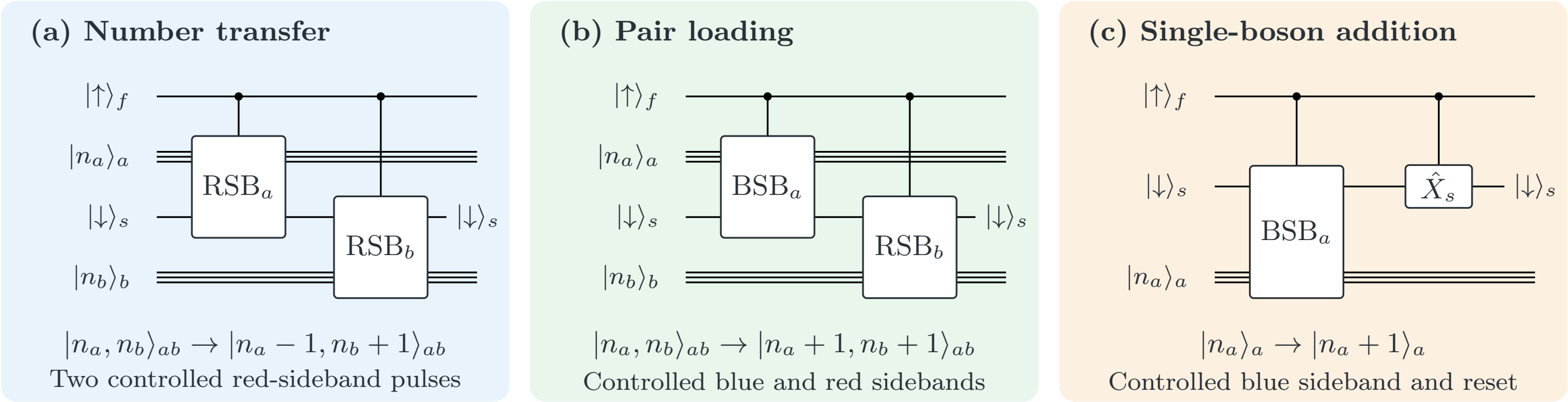

As shown in Fig.~\ref{fig:loading-architecture}, for each branch $k$, a comparison circuit $\hat C_k$ flips the flag qubit $f$ when the index register is in $\ket{\bm\eta^{(k)}}_R$:
\begin{equation}
\hat C_k=(\hat I_R-\hat P_k^{(R)})\otimes\hat I_f+\hat P_k^{(R)}\otimes\hat X_f.
\label{eq:loading-comparison}
\end{equation}
The flag then controls the seed operation $\hat V_k$, after which the comparison is uncomputed to reset the flag. The complete loading operation for branch $k$ is
\begin{equation}
\hat B_k=\hat C_k^\dagger\hat C_f[\hat V_k]\hat C_k,
\label{eq:loading-branch}
\end{equation}
where $\hat C_f[\hat V_k]$ applies $\hat V_k$ when the flag is in $\ket{\uparrow}_f$ and acts as the identity when it is in $\ket{\downarrow}_f$. Since the blocks $\hat{B}_k$ address orthogonal index branches, they can be applied in any order. Moreover, adjusting the thermal probabilities modifies only the index-register amplitudes, leaving the physical seed circuits unchanged. Applying all  $m$ blocks implements $\hat U_{\rm load}$. Tracing out the index register then gives $\hat\rho_{\rm ref}=\sum_k\mu_k\ket{c_k}\!\bra{c_k}$. 

\subsection{Loading primitives and conserved quantities}
\label{sec:loading-primitives}

We build the bosonic parts of $\hat{V}_k$ using the red- and blue-sideband gates of Eqs.~\eqref{eq:loading-rsb} and \eqref{eq:loading-bsb} by acting on a temporary shuttle qubit, which returns to $\ket{\downarrow}_s$ after each sequence. For zero sideband phase, the gates $\mathrm{\rm RSB}(\theta,0)$ and $\mathrm{\rm BSB}(\theta,0)$ transfer $\ket{\downarrow}_s\ket{n}_r$ to $\ket{\uparrow}_s\ket{n-1}_r$ and $\ket{\uparrow}_s\ket{n+1}_r$, respectively. Complete transfers require:
\begin{equation}
\theta_R(n)=\frac{\pi}{2\sqrt n}, \qquad \theta_B(n)=\frac{\pi}{2\sqrt{n+1}},
\label{eq:loading-times}
\end{equation}
where $n\geq1$ is required for the red-sideband transfer. Since the occupations along each seed path are known, each pulse amplitude is fixed in advance. Fig.~\ref{fig:loading-motifs}  shows the three motifs that cover the relevant symmetry structures.

\paragraph{Fixed boson number.}
For systems with a fixed total boson number $N_{\rm tot}$, a convenient common reference is
\begin{equation}
    \ket{c_\text{ref}}_S=\ket{N_{\rm tot}}_{m_0}\otimes\ket{0}_m^{\otimes(n_m-1)},
\end{equation}
where the vacuum factors refer to $m_1,\ldots,m_{n_m-1}$. We then construct each $\hat V_k$ by sequentially transferring bosons between modes until the desired Fock configuration $\ket{c_k}$ is obtained. We can use two red-sideband pulses to transfer one boson from mode $a$ to mode $b$ via the shuttle qubit:
\begin{align}
\ket{\downarrow}_s\ket{n_a,n_b}_{ab} &\xrightarrow{\rm RSB_a}\ket{\uparrow}_s\ket{n_a-1,n_b}_{ab} \nonumber\\
&\xrightarrow{\rm RSB_b}\ket{\downarrow}_s\ket{n_a-1,n_b+1}_{ab},
\label{eq:loading-number-path}
\end{align}
up to phase factors with gate amplitudes $\theta_R(n_a)$ and $\theta_R(n_b+1)$, respectively. The phases acquired during loading and their relevance for coherent purification are discussed in Appendix~\ref{app:Sideband-evolution-and-branch-phases}.

The bosonic system returns to its fixed-$N_{\rm tot}$ sector after each motif. During a pulse, an excitation can reside in the shuttle, so the conserved quantity is
\begin{equation}
\hat N_{\rm tot}+\ket{\uparrow}_s\!\bra{\uparrow}_s.
\end{equation}

\paragraph{Fixed bosonic parity.}
When boson number is not conserved but bosonic parity $\hat\Pi_{\mathrm B}=(-1)^{\hat N_{\mathrm{tot}}}$ is, the reference states may have different total occupations. For the even-parity sector, we choose the vacuum as the common reference and construct each $\hat V_k$ by successively adding pairs of bosons. A blue-sideband pulse followed by a red-sideband pulse adds a pair,
\begin{align}
\ket{\downarrow}_s\ket{n_a,n_b}_{ab} &\xrightarrow{\rm BSB_a}\ket{\uparrow}_s\ket{n_a+1,n_b}_{ab} \nonumber\\
&\xrightarrow{\rm RSB_b}\ket{\downarrow}_s\ket{n_a+1,n_b+1}_{ab},
\label{eq:loading-parity-path}
\end{align}
up to phase factors. Addressing the same mode twice increases its occupation by two. Starting from the vacuum, we add pairs  to individual modes and then pair up the modes with odd target occupations, adding one boson to each. Even total parity ensures an even number of such modes.

Bosonic parity is restored after each motif, while during a pulse, the conserved parity includes the shuttle,
\begin{equation}
(-1)^{\hat N_{\rm tot}+\ket{\uparrow}_s\!\bra{\uparrow}_s}.
\end{equation}
For the odd-parity sector, we start from a common reference containing a single boson and apply pair additions and number transfers as needed.

\paragraph{Unrestricted occupation.}
When neither boson number nor bosonic parity is fixed, we choose the vacuum as the common reference and construct each $\hat V_k$ by adding individual bosons. A blue-sideband pulse followed by a shuttle flip (a Pauli-$\hat{X}$  on the shuttle qubit) adds one boson:
\begin{equation}
\ket{\downarrow}_s\ket{n}_a\xrightarrow{\rm BSB_a}\ket{\uparrow}_s\ket{n+1}_a \xrightarrow{\hat X_s}\ket{\downarrow}_s\ket{n+1}_a,
\label{eq:loading-addition}
\end{equation}
up to a phase. Repeating the motif allows us to prepare any specified Fock product state starting from vacuum.

\begin{table*}[t]
\centering
\setlength{\tabcolsep}{3pt}
\renewcommand{\arraystretch}{1.2}
\resizebox{\textwidth}{!}{%
\begin{tabular}{llcccc}
\hline\hline
Family & Gate & BH & BKC+Kerr & JCH & PF \\
\hline
Beam splitter
& $\mathrm{BS}_{ij}(\theta,\phi)
   =e^{\theta(e^{i\phi}\hat a_i\hat a_j^\dagger
              -e^{-i\phi}\hat a_i^\dagger\hat a_j)}$
& $42\%\,(40\%)$ & $19\%\,(20\%)$
& $42\%\,(44\%)$ & - \\

Mode phase
& $\mathrm{R}_i(\theta)=e^{i\theta\hat N_i}$
& $<1\%\,(<1\%)$ & $6\%\,(7\%)$
& $2\%\,(2\%)$ & $6\%$ \\

Kerr
& $\mathrm{K}_i(\theta)=e^{i\theta\hat N_i^2}$
& $31\%\,(33\%)$ & $12\%\,(12\%)$
& $2\%\,(3\%)$ & $5\%$ \\

Cross-Kerr
& $\mathrm{CK}_{ij}(\theta)=e^{i\theta\hat N_i\hat N_j}$
& $27\%\,(27\%)$ & $15\%\,(14\%)$
& $3\%\,(4\%)$ & - \\

Single-mode squeezing
& $\mathrm{S}_i(\theta,\phi)
   =e^{\frac{\theta}{2}
       (e^{-i\phi}\hat a_i^2-e^{i\phi}\hat a_i^{\dagger 2})}$
& - & $24\%\,(23\%)$
& - & $12\%$ \\

Two-mode squeezing
& $\mathrm{S}_{2,ij}(\theta,\phi)
   =e^{\theta(e^{i\phi}\hat a_i\hat a_j
              -e^{-i\phi}\hat a_i^\dagger\hat a_j^\dagger)}$
& - & $24\%\,(24\%)$
& - & - \\

Qubit phase
& $\mathrm{R}_Z (\theta)=e^{-i\theta\hat Z/2}$
& - & -
& $3\%\,(3\%)$ & - \\

Red sideband
& $\mathrm{RSB}_i(\theta,\phi)
   =e^{-i\theta(e^{i\phi}\hat a_i\hat\sigma_{i}^{+}
                +e^{-i\phi}\hat a_i^\dagger\hat\sigma_{i}^{-})}$
& - & -
& $48\%\,(44\%)$ & - \\

Pair-excitation evol. ($Y$)
& $\mathrm{DE}_Y(\theta)=e^{\theta(\hat{\mathrm{PE}}-\hat{\mathrm{PE}}^\dagger)}$
& - & -
& - & $23\%$ \\

Pair-excitation evol. ($X$)
& $\mathrm{DE}_X(\theta)=e^{-i\theta(\hat{\mathrm{PE}}+\hat{\mathrm{PE}}^\dagger)}$
& - & -
& - & $4\%$ \\

Orbital phase
& $\mathrm{R}_u(\theta)=e^{-i\theta\hat N_u}$
& - & -
& - & $4\%$ \\

Cond.\ displacement ($X$)
& $\mathrm{CD}_T^X(\theta)
   =e^{\theta\hat X_T\otimes(\hat a^\dagger-\hat a)}$
& - & -
& - & $25\%$ \\

Cond.\ displacement ($Y$)
& $\mathrm{CD}_T^Y(\theta)
   =e^{i\theta\hat Y_T\otimes(\hat a+\hat a^\dagger)}$
& - & -
& - & $21\%$ \\
\hline\hline
\end{tabular}%
}
\caption{Adaptive gate families and their selection frequency for the four benchmark models: Bose-Hubbard (BH), bosonic Kitaev chain with on-site Kerr interaction (BKC+Kerr), Jaynes-Cummings-Hubbard (JCH), and molecule-cavity Pauli-Fierz (PF). Percentages are calculated from the counts of gates selected from the corresponding pool across the final adaptive circuits. A dash indicates exclusion from the corresponding pool. For BH, BKC+Kerr, and JCH, values outside (inside) parentheses correspond to $|\Lambda_{\rm BH}|=1$ ($3$), $U/J=-0.5$ ($-1.0$), and $J/g=1.5$ ($0.5$), respectively. The JCH percentages combine the $\delta/g=0$ and $2$ cases at each $J/g$, and beam-splitter and red-sideband gates each contribute two fixed-phase quadratures ($\phi=0$ and $\phi=\pi/2$) to the pool. The PF pool includes only fixed-phase single-mode squeezing, $S(\theta,0)$. Percentages are rounded to whole numbers and adjusted to total $100\%$. Nonzero frequencies below $1\%$ are then shown as $<1\%$. Gate definitions are given in Sec.~\ref{sec:hybrid-gates}.}
\label{tab:adaptive-gate-pools}
\end{table*}

\subsection{Qubit-qumode reference states}
\label{sec:loading-hybrid}

For a hybrid system, a convenient class of reference states consists of products of physical qubit and qumode states,
\begin{equation}
\ket{c_k}=\ket{\bm\chi^{(k)}}_q\otimes\ket{\bm n^{(k)}}_m,
\end{equation}
where $\ket{\bm\chi^{(k)}}_q\in\mathcal H_{\rm q}^{\otimes n_q}$ is a normalized state of the physical qubit register and $\ket{\bm n^{(k)}}_m\in\mathcal H_{\rm m}^{\otimes n_m}$ specifies the bosonic occupations. In the computational basis,
\begin{align}
\ket{\bm\chi^{(k)}}_q&=\bigotimes_{r=0}^{n_q-1}\ket{\chi_r^{(k)}}_{q_r},\qquad \chi_r^{(k)}\in\{\downarrow,\uparrow\},
\\
\ket{\bm n^{(k)}}_m&=\bigotimes_{r=0}^{n_m-1}\ket{n_r^{(k)}}_{m_r}.
\end{align}

Starting from $\ket{\downarrow}_q^{\otimes n_q}\otimes\ket{0}_m^{\otimes n_m}$, a qubit circuit prepares $\ket{\bm\chi^{(k)}}_q$, while the bosonic loading motifs prepare the corresponding Fock occupations.

Reference states can also be entangled between the physical qubits and qumodes. For example, starting from $\ket{\downarrow}_{q_0}\ket{2}_{m_0}$, a partial red-sideband rotation acting on physical qubit $q_0$ and qumode $m_0$, with amplitude $\theta$ and phase $\phi$, produces
\begin{equation}
\begin{aligned}
\ket{\downarrow}_{q_0}\ket{2}_{m_0}
\longmapsto{}&
\cos(\sqrt{2}\theta)\ket{\downarrow}_{q_0}\ket{2}_{m_0}\\
&-\ii e^{\ii\phi}\sin(\sqrt{2}\theta)\ket{\uparrow}_{q_0}\ket{1}_{m_0}.
\end{aligned}
\label{eq:loading-hybrid-partial}
\end{equation}
Unlike the temporary shuttle, the qubit $q_0$ remains part of the physical system. An explicit example of such a reference set, together with its preparation parameters, is provided in Appendix~\ref{app:An-orthogonal-qubit-qumode-seed-set}.
\section[Gate pools and resources]{Gate pools, measurements, and resources}
\label{sec:implementation}

\subsection{Symmetry-compatible gate pools}
\label{sec:implementation-pools}

The adaptive gate pool for each model preserves the symmetries of the Hamiltonian, so the shared unitary $\hat U(\bm\vartheta)$ evolves each reference state within its initial symmetry subspace. The reference ensemble must therefore contain representatives of every symmetry sector contributing to the target thermal ensemble, since $\hat U(\bm\vartheta)$ cannot transfer branches between different sectors. 

Table~\ref{tab:adaptive-gate-pools} lists the model-specific pools built from the gates of  Sec.~\ref{sec:hybrid-gates}, together with how often each family is selected in the final circuit in our numerical studies.

\subsection{Circuit and loading resources}
\label{sec:implementation-resources}

In this section, we discuss the resources required by the adaptive circuit and (separately) by the input-ensemble preparation. For the BH, BKC+Kerr, and JCH models, each selected adaptive pool operation counts as one gate, including two-parameter operations such as beam splitters. For the molecular model, the reported gate counts instead reflect compilation of pool operations into native qubit, qumode, and qubit-qumode gates (see Appendix \ref{app:resources}). We next discuss the resource requirements for reference-ensemble preparation across different symmetry sectors and implementation strategies.

\paragraph{Seed circuits.}
Let $s_k$ and $x_k$ denote the numbers of sideband pulses and shuttle-qubit flips, respectively, required for the bosonic loading of seed $k$. Table~\ref{tab:loading-costs} summarizes these counts for the three loading sequences introduced in Sec.~\ref{sec:loading-primitives}, with $N_{\rm tot}^{(k)}=\sum_r n_r^{(k)}$.

The choice of common reference state can reduce the number of boson transfers required for reference-state preparation. With direct shuttle access between every relevant pair of modes, transferring between two fixed-number Fock products requires $\tfrac12\sum_r|n_r^{(k)}-n_r^{\rm ref}|$ single-boson transfers. Physical-qubit state preparation and any additional qubit-qumode operations add their own compiled costs.

\begin{table}[h!]
\centering
\begin{tabular}{lcc}
\hline\hline
Seed sector & $s_k$ & $x_k$ \\
\hline
Fixed $N_{\rm tot}$ & $2(N_{\rm tot}-n_0^{(k)})$ & $0$ \\
Even parity & $N_{\rm tot}^{(k)}$ & $0$ \\
Unrestricted & $N_{\rm tot}^{(k)}$ & $N_{\rm tot}^{(k)}$ \\
\hline\hline
\end{tabular}
\caption{Bosonic reference-state loading costs. The fixed-number row starts with all $N_{\rm tot}$ bosons in the first mode, while the other rows start from vacuum.}
\label{tab:loading-costs}
\end{table}

\paragraph{Coherent preparation.}
The explicit loader uses $n_R=\lceil\log_2m\rceil$ index qubits, one flag, and one reusable shuttle all initialized in $\ket{\downarrow}_R^{\otimes n_R}\ket{\downarrow}_f\ket{\downarrow}_s$. The probability-preparation circuit $\hat U_\mu(\bm\varphi)$ has $m-1$ independent real parameters and each branch with $\hat V_k\neq\hat I$ requires one block $\hat B_k$ [Eq.~\eqref{eq:loading-branch}]. As shown in Appendix~\ref{app:Exact-flag-control-of-a-sideband}, each flag-controlled sideband decomposes into two ordinary sideband pulses and two qubit $\mathrm{CZ}$ gates, while each flag-controlled shuttle flip requires one $\mathrm{CNOT}$. Appendix~\ref{app:Comparison-logic-and-complete-loading-cost} gives the counts for flag-controlled sidebands and the $n_R$-controlled NOT gates used for index comparisons.

\paragraph{Sampled preparation.}
Classical sampling eliminates the need for the index register, the probability-preparation circuit, and the flag-controlled operations. Each execution runs one uncontrolled seed circuit followed by the shared adaptive unitary. For the paths in Table~\ref{tab:loading-costs}, the mean bosonic loading counts are $\sum_k\mu_k s_k$ ordinary sideband pulses and $\sum_k\mu_k x_k$ shuttle flips.

\subsection{Measurements and shot allocation}
\label{sec:implementation-measurements}

Since the entropy is calculated classically from known probabilities, the statistical uncertainty in the free-energy estimate comes entirely from estimating the mean energy at fixed variational parameters. To quantify finite-shot uncertainty, we consider two strategies for estimating the mean energy $E=\sum_k\mu_k\varepsilon_k$, where $\varepsilon_k$ is the energy expectation value of branch $k$, under a finite measurement budget. We denote by $v_k$ the variance of a single-shot energy estimator for that branch. For ideal projective energy measurements, $v_k=\bra{\psi_k}\hat H^2\ket{\psi_k}-\varepsilon_k^2$. Throughout, tildes denote finite-shot estimators.

With random branch sampling, we draw branch $k$ with probability $\mu_k$ on each of $N$ independent executions and average the single-shot outcomes $X_i$ as $\widetilde E_{\rm rand}=N^{-1}\sum_{i=1}^N X_i$. From the law of total variance, 
\begin{equation}
\operatorname{Var}(\widetilde E_{\rm rand})=\frac{1}{N}\left[\sum_k\mu_k v_k+\sum_k\mu_k(\varepsilon_k-E)^2\right].
\label{eq:randomvariance}
\end{equation}
The first term accounts for measurement fluctuations within each branch, while the second arises from sampling branches with different mean energies.

With per-branch measurement, each branch $k$ is measured separately using a fixed number $N_k$ of shots giving $\widetilde E_{\rm branch}=\sum_k\mu_k\widetilde\varepsilon_k$. For independent measurements, 
\begin{equation}
\operatorname{Var}(\widetilde E_{\rm branch})=\sum_k\frac{\mu_k^2v_k}{N_k}, \qquad N_k\propto\mu_k\sqrt{v_k}.
\label{eq:shotallocation}
\end{equation}
For a fixed total budget $N=\sum_k N_k$, this allocation minimizes the variance by assigning more shots to branches with larger thermal weights or energy variances. In practice, the branch variances \(v_k\) need not be known \emph{a priori}, as they can be estimated from a small number of preliminary shots per branch~\cite{zhu2024optimizing,dai2026stratified}.
\section{Numerical applications}
\label{sec:applications}
\subsection{Benchmark protocol}
\label{sec:protocol}

\subsubsection*{Benchmark space and accuracy targets}

We benchmark finite-rank thermal-state preparation within a model-specific computational space defined by the relevant conserved quantities of the Hamiltonian and, where necessary, a finite local cutoff on the bosonic occupation numbers. Exact diagonalization provides the exact values against which results are compared. We report the rank-truncation and preparation free-energy errors defined in Eq.~\eqref{eq:rank_errors}, as well as the squared Uhlmann fidelity
\begin{equation}
 \mathcal F(\hat\rho,\hat\sigma)=
 \left[\operatorname{Tr}\sqrt{\sqrt{\hat\rho}\,\hat\sigma\,
 \sqrt{\hat\rho}}\right]^2,
 \label{eq:fidelity}
\end{equation}
and the corresponding infidelity $\mathcal{I}=1-\mathcal{F}$. For the exact rank-$m$ target, $\mathcal F(\rhom,\rhog)=w_m$ and $1-w_m$ is the infidelity due to rank truncation alone, where $w_m=Z_m/Z$.

If the rank cutoff splits a degenerate energy multiplet, the exact rank-$m$ reference is nonunique. Its infidelity with the prepared state depends on the chosen projector within the boundary eigenspace, whereas its free energy and comparisons with the full Gibbs state are unchanged.

For each Hamiltonian parameter set, the exact spectrum determines the inverse temperatures $\beta_{\min}$ and $\beta_{\max}$ at which the ground-state population is $5\%$ and $90\%$, respectively. We use six geometrically spaced inverse temperatures,
\begin{equation}
 \beta_i=\beta_{\min}
 \left(\frac{\beta_{\max}}{\beta_{\min}}\right)^{i/5},
 \qquad i=0,\ldots,5.
\end{equation}

For the main scans, the accuracy target at each rank and temperature is
\begin{equation}
 \begin{aligned}
 \Delta F_{\rm opt}&\leq\tau_m,\\
 \tau_m&=\max\!\left[0.01\Delta F_{\rm trunc},10^{-10}\epsilon\right].
 \end{aligned}
 \label{eq:protocol_rank_target}
\end{equation}
The target is thus $1\%$ of the rank-truncation error, subject to a numerical floor of $10^{-10}\epsilon$, where $\epsilon$ denotes
the chosen unit of energy. When the exact spectrum (and thus the rank-truncation error) is unavailable, one could use an alternative stopping criterion based on the free-energy gradients over the gate pool:
\begin{equation}
    \max_{r\in\mathcal P}\|\boldsymbol g_r\|_2\leq g_{\mathrm{stop}}.
\end{equation}
where $\mathcal P$ denotes the adaptive gate pool and $g_{\mathrm{stop}}$ is the gradient-based stopping criterion. 

\subsubsection*{Reference states, initialization, and selection}

For each model, a single symmetry-preserving circuit acts on $m$ orthonormal reference states in the chosen symmetry sector. Their selection and ordering are detailed in Appendix~\ref{app:references}. The initial thermal weights are the normalized Boltzmann weights of the diagonal Hamiltonian matrix elements and are optimized jointly with the active gate parameters to minimize the free energy in Eq.~\eqref{eq:freeenergy}.

At each $(m,\beta)$ point, we compare up to three initialization strategies. A \emph{fresh start} begins from the computational reference states and an empty adaptive circuit. \emph{Temperature continuation} takes the circuit from the lower-$\beta$ point at the same rank, resets its branch probabilities for the new $\beta$, and reoptimizes the circuit and weights. \emph{Rank continuation} takes the circuit from the lower-rank cell at the same $\beta$, adds the new orthogonal reference branches with Boltzmann weights computed from their diagonal energies, and reoptimizes the combined state.

For both types of continuation, we use the circuit from the tenth adaptive step of the preceding calculation. If the accuracy target is reached earlier, we keep the reported state and continue a separate copy to generate the initial circuit. The individual calculations use the gate budgets recorded in the accompanying data.

Among the candidate circuits obtained using the three initialization strategies satisfying Eq.~\eqref{eq:protocol_rank_target}, we select the shortest circuit, breaking ties by lower free energy. If all candidates miss the desired accuracy, we keep the one with the lowest free energy and mark the point as nonconverged.

\subsubsection*{Structured rescue and plateau diagnostics}

To identify and mitigate slow convergence during adaptive circuit growth, we introduce a structured rescue procedure that triggers alternative circuit exploration when plateaus are detected. To detect these plateaus, we monitor the decrease in the variational free energy. Let $F^{(n)}$ denote the free energy after adding $n$ gates from the adaptive pool. We consider the decrease in free energy over the last five gates and the five gates immediately preceding them. If both
\begin{align}
    F^{(n-10)}-F^{(n-5)} &< 10^{-2}\epsilon, \\
    F^{(n-5)}-F^{(n)}    &< 10^{-2}\epsilon,
\end{align}
we reoptimize all circuit parameters and thermal weights and repeat the test using the updated value of $F^{(n)}$. Here, $\epsilon=J$ for the Bose-Hubbard and BKC+Kerr models, $\epsilon=g$ for the Jaynes-Cummings-Hubbard model, and $\epsilon=E_h$ for the molecule-cavity system.

If the plateau persists, we explore an alternative circuit by replacing the last ten gates with a model-specific block of gates from the same adaptive pool. We first optimize the parameters of the new block and subsequently reoptimize the entire circuit, including the thermal weights. We extend the shorter of the two circuits using ordinary ADAPT steps until both contain the same number of pool operations. Following a full reoptimization of both circuits, we retain the one with the lowest free energy, provided it improves upon the original circuit. Otherwise, we resume the adaptive growth from the original circuit.

We require at least ten additional ADAPT steps before attempting another rescue. Each time the ordinary ADAPT continuation is accepted, we double this interval up to a maximum of 40 steps. Acceptance of a rescue block resets the interval to ten steps. This test identifies slow progress on an absolute energy scale; it is independent of $\Delta F_{\rm trunc}$ and can also trigger while smaller, accuracy-relevant improvements continue. An unsuccessful rescue comparison does not itself terminate the calculation.

We have also explored an alternative rescue criterion based on a decrease in the largest pool gradient and obtained qualitatively similar results for all four models. We leave a more systematic study of different rescue criteria to future work.

\subsubsection*{Adaptive growth and numerical optimization}

To reduce the classical optimization cost, we use a windowed optimization scheme similar to that of Ref.~\cite{Skolik:2020jvn}. When comparing candidate gates, we optimize only the parameters of the proposed gate. After each accepted gate, we jointly reoptimize the thermal weights and the parameters of the ten most recently added gates. We perform a full reoptimization after every ten additional gates, when checking for a plateau, before comparing the two circuits in the rescue procedure, and before reporting the final results. For the variational optimization, we use the Broyden-Fletcher-Goldfarb-Shanno (BFGS) algorithm implemented in SciPy~\cite{virtanen_scipy_2020}, with a maximum of 500 iterations per optimization and a gradient tolerance of $g_{\rm tol}^{\rm BFGS}=10^{-10}$.

\begin{figure*}[!t]
 \centering
 \includegraphics[width=\textwidth]{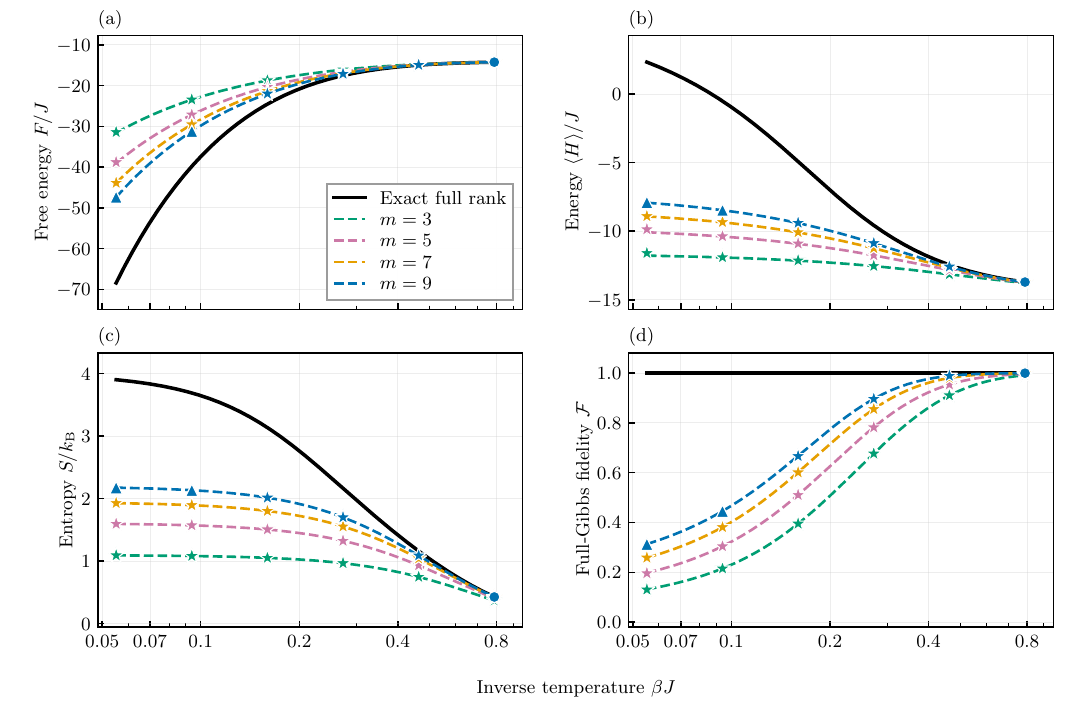}
 \caption{Temperature dependence for the repulsive Bose-Hubbard model at $\Lambda_{\mathrm{BH}}=-3$ ($n_m=3$, $N_{\rm tot}=9$, periodic boundary conditions, $d=55$): (a) free energy $F/J$, (b) mean energy $\langle\hat H_{\mathrm{BH}}\rangle/J$, (c) entropy $S/k_{\rm B}$, and (d) squared Uhlmann fidelity with the full Gibbs state. Solid black and colored dashed curves denote the full Gibbs and exact rank-$m$ references ($m=3,5,7,9$), respectively, where the exact rank-$m$ fidelity equals $w_m=Z_m/Z$. Symbols show selected TEPID results: $\star$ (fresh start), $\bullet$ (temperature continuation), and $\blacktriangle$ (rank continuation).}
 \label{fig:bh_m3_thermodynamics}
\end{figure*}

\begin{figure*}[!t]
 \centering
 \includegraphics[width=\textwidth]{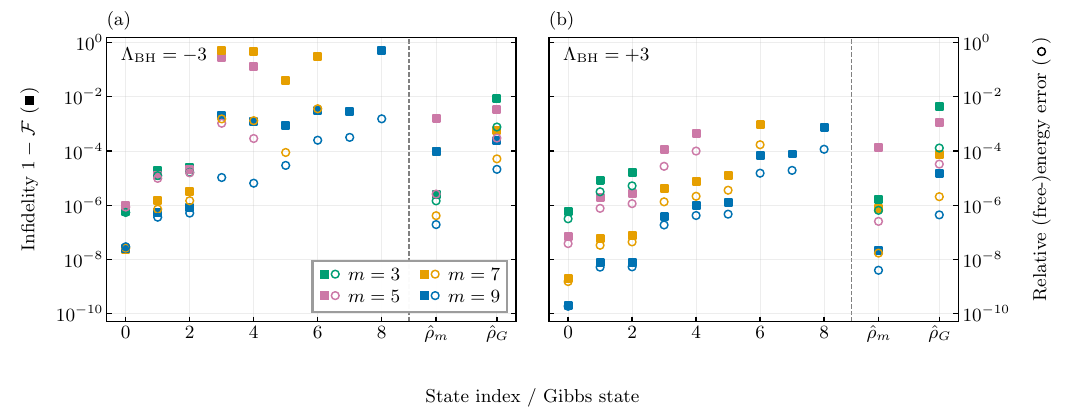}
\caption{Cold-endpoint state and ensemble accuracy for the Bose-Hubbard model ($n_m=3$, $N_{\rm tot}=9$, periodic boundary conditions, $d=55$) at (a) $\Lambda_{\mathrm{BH}}=-3$, $\beta J\simeq 0.79$ and (b) $\Lambda_{\mathrm{BH}}=+3$, $\beta J\simeq 1.6$, both with $90\%$ ground-state population. Colors indicate $m=3,5,7,9$. Filled squares denote infidelity and open circles denote relative error. Columns $i=0,\ldots,m-1$ compare the energy-ordered branches with the corresponding exact eigenspaces (accounting for degeneracy), with relative energy error $|\langle\hat H_{\mathrm{BH}}\rangle_i-E_i|/|E_i|$. Columns $\hat\rho_m$ and $\hat\rho_G$ compare the prepared ensemble against the exact rank-$m$ and full Gibbs states via infidelity and relative free-energy errors $|F_{\rm V}-F_m|/|F_m|$ and $|F_{\rm V}-F_{\rm G}|/|F_{\rm G}|$, where $F_{\rm V}=F(\hat\rho_V)$.}
 \label{fig:bh_state_accuracy}
\end{figure*}

\subsection{Bose-Hubbard model}
\label{sec:bh}

The Bose-Hubbard model provides a number-conserving test of both the reference-state construction and the adaptive thermal circuit. We consider nine bosons on three sites, with each site represented by a qumode, and periodic boundary conditions. The Hamiltonian is
\begin{align}
\hat H_{\mathrm{BH}} ={}& -J\sum_{r=0}^{n_m-1}
\left(\hat a_r^\dagger\hat a_{r+1}+\mathrm{h.c.}\right)\nonumber\\
&-\frac{U}{2}\sum_{r=0}^{n_m-1}
\hat N_r\left(\hat N_r- \hat I\right),
\label{eq:bh_results_hamiltonian}
\end{align}
where $\hat a_r$ annihilates a boson at site $r$, $\hat N_r=\hat a_r^\dagger\hat a_r$ counts its occupation, and $\hat a_{n_m}=\hat a_0$. The first term describes hopping between neighboring sites with amplitude $J>0$. The second term accounts for on-site interactions, where $\hat N_r(\hat N_r-\hat I)/2$ counts the number of boson pairs at site $r$, each contributing an interaction energy of $-U$. In this convention, $U<0$ ($U>0$) corresponds to the repulsive (attractive) BH model. Both terms conserve the total boson number $\hat N_{\rm tot}=\sum_r\hat N_r$. We omit the chemical-potential term $-\mu_{\mathrm{ch}} \sum_{r=0}^{n_m-1}
\hat N_r$ because, within a fixed-$N_{\rm tot}$ sector, it contributes only a constant energy shift. We therefore set $\mu_{\mathrm{ch}}=0$ without loss of generality.

Following Ref.~\cite{yalouz2021}, we characterize the interaction strength by
\begin{equation}
\Lambda_{\mathrm{BH}}=\frac{N_{\rm tot}U}{J}.
\end{equation}
Hopping favors delocalization, whereas repulsion penalizes occupation fluctuations and attraction favors bunching. The repulsive model exhibits a superfluid-Mott insulator transition in the thermodynamic limit~\cite{fisher1989}. For $n_m=3$ and $N_{\rm tot}=9$, the complete fixed-number sector has dimension $d=\binom{N_{\rm tot}+n_m-1}{n_m-1}=55$.  We measure energies in units of $J>0$ and consider $\Lambda_{\mathrm{BH}}\in\{-3,-1,+1,+3\}$ at ranks $m\in\{3,5,7,9\}$.

Fig.~\ref{fig:bh_m3_thermodynamics} shows the temperature dependence of the free energy, mean energy, entropy, and full-Gibbs fidelity for the repulsive case $\Lambda_{\mathrm{BH}}=-3$. The prepared ensembles closely follow their exact rank-$m$ references across the temperature range. At high temperatures (low $\beta$), the finite-rank states differ more substantially from the full Gibbs ensemble because the omitted excited states carry appreciable thermal weight. These differences decrease as $m$ increases, because more thermally populated states are included, or as the system is cooled, because the thermal population becomes increasingly concentrated in the low-energy subspace. Since the other models in this work show the same qualitative behavior, their temperature scans below display only the free-energy panel for one representative parameter set.

Fig.~\ref{fig:bh_state_accuracy} shows the accuracy of the individual prepared branches and thermal ensembles for $\Lambda_{\mathrm{BH}} = \pm3$. Each case is evaluated at its lowest sampled temperature, corresponding to the same Gibbs ground-state population of $90\%$. In both cases, increasing $m$ improves agreement with the full Gibbs state, and at $m=9$ the infidelity approaches the rank-truncation limit. The lower-energy branches are reproduced more accurately than higher-energy branches because their larger thermal probabilities give them greater weight in the free-energy objective. Nearly degenerate levels can result in small energy errors despite relatively low eigenstate fidelity.

Furthermore, the infidelity relative to the exact rank-$m$ state does not always decrease with increasing $m$, due to the independent optimization at each rank and degeneracies in the spectrum. For $\Lambda_{\mathrm{BH}}=\pm3$, the cutoffs at $m=5$ and $m=7$ split degenerate energy levels, making the exact rank-$m$ state nonunique. The circuit can prepare different combinations of states within the degenerate subspace without changing the free energy, so its fidelity depends on the particular reference chosen for comparison. This ambiguity disappears when comparing with the full Gibbs state, which includes all degenerate states with equal Boltzmann weights. As shown in the rightmost column of each panel in Fig.~\ref{fig:bh_state_accuracy}, the prepared-state infidelity relative to $\hat\rho_G$ generally decreases with increasing rank, approaching the exact rank-truncation limit $1-w_m$, which decreases monotonically with $m$.

\begin{table}[tbp]
 \centering
 \begin{tabular}{rcccr}
  \hline\hline
  $\Lambda_{\mathrm{BH}}$ & $\beta_{\min}J$ & $\beta_{\max}J$
      & Target met & Largest $N_g$\\
  \hline
  $-3$ & $0.0551$ & $0.7884$ & $24/24$ & $104$\\
  $-1$ & $0.0598$ & $0.9062$ & $24/24$ & $52$\\
  $+1$ & $0.0654$ & $1.1040$ & $24/24$ & $130$\\
  $+3$ & $0.0722$ & $1.5808$ & $24/24$ & $652$\\
  \hline
  Total & & & $96/96$ &\\
  \hline\hline
 \end{tabular}
 \caption{Bose-Hubbard scans. Each interaction has 24 $(\beta,m)$ points: six temperatures and four ranks, $m=3,5,7,9$. ``Target met'' counts points satisfying Eq. \eqref{eq:protocol_rank_target}. The final column gives the largest selected adaptive gate count.}
 \label{tab:bh_rank_scans}
\end{table}

Table~\ref{tab:bh_rank_scans} summarizes all four scans. All points satisfy the accuracy target of Eq.~\eqref{eq:protocol_rank_target}. The attractive regimes generally require longer circuits than repulsive ones, reflecting the difficulty of preparing coherent superpositions of boson-bunched configurations favored by attraction and hopping, compared with the more balanced occupations favored by repulsion. Starting from Fock reference states, such correlations require longer sequences of beam-splitter operations and nonlinear Kerr phases.

Fresh starts account for $76.0\%$ of the selected circuits, temperature continuation for $8.3\%$, and rank continuation for $15.6\%$. At the $96.9\%$ of points where a fresh start reaches the target, including continuations reduces the aggregate gate count by $5.0\%$. Rank continuation reaches the target at the remaining $3.1\%$ of points.

\subsection{Bosonic Kitaev chain with on-site Kerr interactions}
\label{sec:bkc_kerr}

The bosonic Kitaev chain with on-site Kerr interactions provides a benchmark in which boson-number conservation is replaced by parity conservation. We consider three sites with periodic boundary conditions and the real-coupling Hamiltonian
\begin{align}
\hat H_{\mathrm{BKC+K}} ={}&-J\sum_{r=0}^{n_m-1} \left(\hat a_r^\dagger\hat a_{r+1}+\mathrm{h.c.}\right) \nonumber\\
&-\Delta\sum_{r=0}^{n_m-1} \left(\hat a_r\hat a_{r+1}+\mathrm{h.c.}\right) \nonumber\\
&-\mu_{\mathrm{ch}}\sum_{r=0}^{n_m-1}\hat N_r -\frac{U}{2}\sum_{r=0}^{n_m-1} \hat N_r\left(\hat N_r-\hat I\right),
\label{eq:bkchamiltonian}
\end{align}
where $\hat a_{n_m}=\hat a_0$, and $\hat N_r=\hat a_r^\dagger\hat a_r$. Here $J$ is the hopping amplitude, $\Delta$ is the amplitude for creating or annihilating a boson pair on neighboring sites, and $\mu_{\mathrm{ch}}$ sets the linear occupation term. Quadratic bosonic pairing chains have been studied theoretically and realized in parametrically coupled cavities \cite{mcdonald2018,busnaina2024}. Equation~\eqref{eq:bkchamiltonian} has also been studied in the context of paired Bose-Hubbard chains \cite{vishveshwara2021paired} and corresponds to the real-coupling limit of the interacting model in Ref.~\cite{wang2022}, without three-body interactions. We retain the Bose-Hubbard sign convention of Sec.~\ref{sec:bh} where $U<0$ corresponds to a repulsive local interaction.

Pairing changes total occupation by two, so the Hamiltonian conserves global bosonic number parity:
\begin{equation}
[\hat H_{\mathrm{BKC+K}},\hat N_{\rm tot}]\neq0, \qquad [\hat H_{\mathrm{BKC+K}},\hat\Pi_{\mathrm B}]=0,
\end{equation}
where $\hat\Pi_{\mathrm B}=(-1)^{\hat N_{\mathrm{tot}}}$. Unlike in the fixed-number Bose-Hubbard model, $-\mu_{\mathrm{ch}}\sum_{r=0}^{n_m-1} \hat N_r$ is not constant within a parity sector and must be retained.

We restrict the calculation to even global parity with local occupations $n_r=0,\ldots,D-1$. The truncated Hilbert space has dimension $D^{n_m}$. For even $D$, the odd- and even-parity sectors have dimension $d=\frac{D^{n_m}}{2}$ each. For $n_m=3$ and $D=6$, the even-parity sector has $d=108$. A finite $D$ introduces a local-cutoff error alongside the rank and variational errors.

\begin{figure*}[!t]
 \centering
 \includegraphics[width=0.49\textwidth]{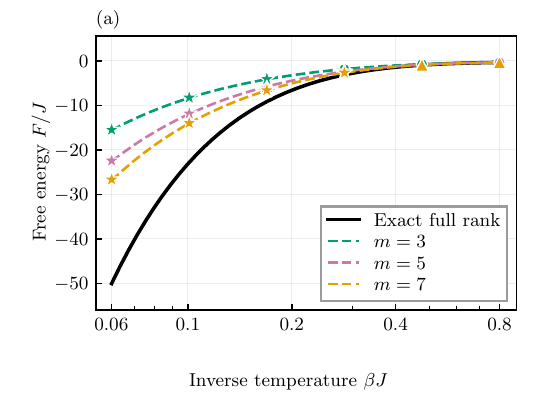}
 \hfill
 \includegraphics[width=0.49\textwidth]{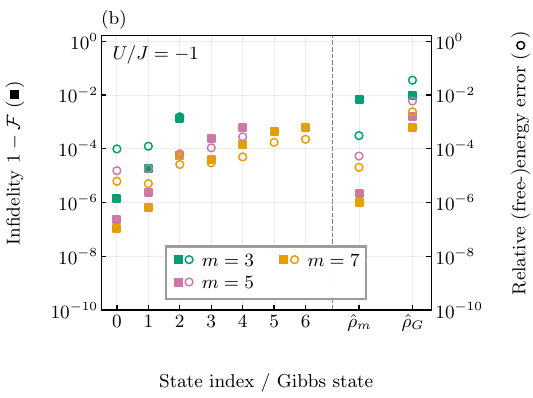}
 \caption{Temperature dependence and state accuracy for the BKC+Kerr model at $U/J=-1.0$ ($n_m=3$, $\Delta/J=0.5$, $\mu_{\mathrm{ch}}/J=-3.5$, periodic boundary conditions, $D=6$, even-parity dimension $d=108$). (a) Free energy $F/J$ versus inverse temperature $\beta J$ for $m=3,5,7$. (b) State and ensemble accuracy at the coldest point, $\beta J\simeq 0.80$ ($90\%$ ground-state population). Curves, symbols, and error metrics follow Figs.~\ref{fig:bh_m3_thermodynamics} and~\ref{fig:bh_state_accuracy}.}
 \label{fig:bkc_kerr_results}
\end{figure*}

To establish the stability of the model in the absence of Kerr interactions, we consider the quadratic limit $U=0$. In this case, the periodic chain has dispersion
\begin{equation}
\omega_q^2=(-2J\cos q-\mu_{\mathrm{ch}})^2-(2\Delta\cos q)^2.
\label{eq:bkcdispersion}
\end{equation}
Here $q=2\pi\ell/n_m$, with $\ell=0,\ldots,n_m-1$, labels the allowed lattice momenta. A positive quadratic Hamiltonian requires $-2J\cos q-\mu_{\mathrm{ch}}>|2\Delta\cos q|$ for every allowed $q$. The parameters below satisfy this condition at $U=0$, while repulsive Kerr interactions add a quadratic energy penalty at higher occupations.

We measure energies in units of $J>0$ and set $n_m=3$, $\Delta/J=0.5$, $\mu_{\mathrm{ch}}/J=-3.5$, $U/J\in\{-0.5,-1.0\}$, $D=6$, and $m\in\{3,5,7\}$. The reference states and initial thermal weights are constructed as described in Appendix~\ref{app:references-bkc}.

Fig.~\ref{fig:bkc_kerr_results} shows the free-energy scan and the state-preparation accuracy for the BKC+Kerr model at $U/J=-1.0$. As in the Bose-Hubbard model, the prepared free energies track the exact rank-$m$ curves across temperature, and at the coldest point rank truncation accounts for most of the full-Gibbs infidelity. At $m=3$, the cutoff splits a degenerate pair, so the infidelity relative to $\hat{\rho}_m$ depends on the choice of reference projector within the degenerate eigenspace, as discussed in Sec.~\ref{sec:protocol}.

\begin{table}[tbp]
 \centering
 \begin{tabular}{rcccr}
  \hline\hline
  $U/J$ & $\beta_{\min}J$ & $\beta_{\max}J$ & Target met & Largest $N_g$ \\
  \hline
  $-0.5$ & $0.0688$ & $0.8787$ & $18/18$ & $232$ \\
  $-1.0$ & $0.0601$ & $0.8000$ & $18/18$ & $274$ \\
  \hline
  Total & & & $36/36$ & \\
  \hline\hline
 \end{tabular}
 \caption{BKC+Kerr scans. Each interaction contains 18 $(\beta, m)$ points: six temperatures and three ranks, $m=3,5,7$. ``Target met'' counts points satisfying Eq.~\eqref{eq:protocol_rank_target}. The final column gives the largest selected adaptive gate count.}
 \label{tab:bkc_kerr_rank_scans}
\end{table}

Table~\ref{tab:bkc_kerr_rank_scans} summarizes both interaction scans. All points satisfy the accuracy target, with comparable maximum circuit sizes for the two interaction strengths (232 and 274 gates for $U/J=-0.5$ and $-1.0$, respectively). Fresh starts account for $63.9\%$ of the selected circuits, temperature continuation for $19.4\%$, and rank continuation for $16.7\%$. At the $97.2\%$ of points where a fresh start reaches the target, including continuations reduces the aggregate gate count by $4.2\%$. The dependence on the bosonic cutoff is examined in Appendix~\ref{app:cutoffs}.

\subsection{Jaynes-Cummings-Hubbard model}
\label{sec:jc}

The Jaynes-Cummings-Hubbard model \cite{jaynes1963,shore1993,greentree2006,angelakis2007} extends the bosonic benchmarks by placing a physical qubit $q_r$ and a qumode $m_r$ at each site. In the cavity interpretation, the qumode represents an electromagnetic field mode and its excitations are photons. For a periodic chain, the Hamiltonian is
\begin{align}
    \hat H_{\mathrm{JCH}} ={}&\sum_{r=0}^{n_m-1}\Bigl[\omega_c\hat N_r+\omega_q\hat N_r^{(q)} \nonumber\\
    &\qquad+g\left(\hat a_r\hat\sigma_r^++\hat a_r^\dagger\hat\sigma_r^-\right)\Bigr] \nonumber\\
    &-J\sum_{r=0}^{n_m-1}\left(\hat a_r^\dagger\hat a_{r+1}+\mathrm{h.c.}\right),
    \label{eq:jchh}
\end{align}
where $\hat a_{n_m}=\hat a_0$. The quantities $\omega_c$ and $\omega_q$ are the qumode and qubit excitation energies, $g$ is the local qubit-qumode coupling, and $J$ is the intersite hopping amplitude. The local excitation-number operators are $\hat N_r^{(q)}=\hat\sigma_r^+\hat\sigma_r^-$ and $\hat N_r=\hat a_r^\dagger\hat a_r$, with totals $\hat N^{(q)}_{\rm tot}=\sum_r\hat N_r^{(q)}$ and $\hat N_{\rm tot}=\sum_r\hat N_r$. The local excitation-number operator is $\hat Q_r=\hat N_r^{(q)}+\hat N_r$. The local coupling exchanges qubit and photon excitations, while hopping redistributes photons across sites. Both processes conserve the total excitation number
\begin{equation}
    \hat Q=\sum_{r=0}^{n_m-1}\hat Q_r=\hat N^{(q)}_{\rm tot}+\hat N_{\rm tot},\qquad [\hat H_{\mathrm{JCH}},\hat Q]=0.
    \label{eq:jchcharge}
\end{equation}

\begin{figure*}[!t]
    \centering
    \includegraphics[width=0.49\textwidth]{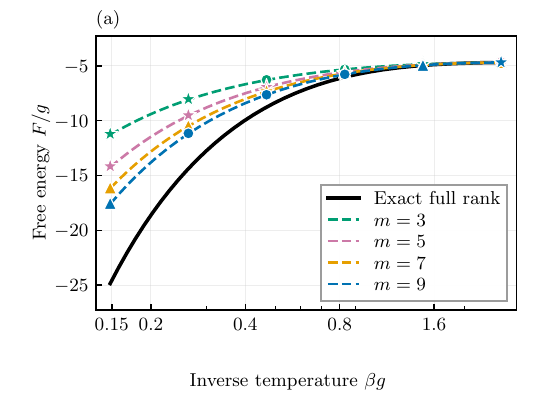}
    \hfill
    \includegraphics[width=0.49\textwidth]{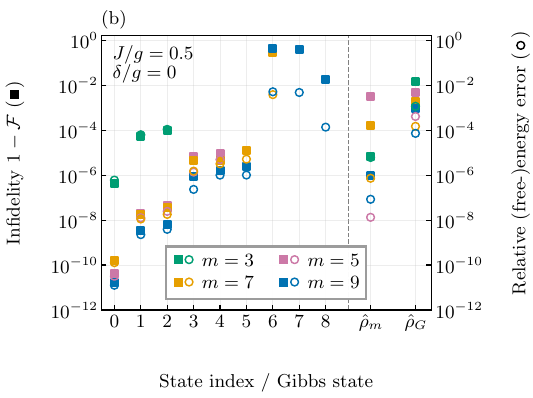}
    \caption{Temperature dependence and state accuracy for the JCH model at $J/g=0.5$ and $\delta/g=0$ ($n_m=n_q=3$, $Q=3$, $D=4$, periodic boundary conditions, $d=38$). (a) Shifted free energy $F/g$ versus inverse temperature $\beta g$ for $m=3,5,7,9$. (b) State and ensemble accuracy at the coldest point, $\beta g\simeq 2.6$ ($90\%$ ground-state population). Curves, symbols, and error metrics follow Figs.~\ref{fig:bh_m3_thermodynamics} and~\ref{fig:bh_state_accuracy}, with all energies and free energies evaluated for the shifted Hamiltonian $\hat H'$.}
    \label{fig:jch_results}
\end{figure*}

We consider a three-site ring ($n_q=n_m=3$) in the sector $Q=3$. Since a single mode can hold at most $Q$ photons, a local cutoff $D=Q+1=4$ retains the complete fixed-$Q$ sector without photon-truncation error. For $D\geq Q+1$, the sector dimension is
\begin{equation}
    d=\sum_{N^{(q)}_{\rm tot}=0}^{\min(Q,n_q)}\binom{n_q}{N^{(q)}_{\rm tot}}\binom{Q-N^{(q)}_{\rm tot}+n_m-1}{n_m-1}.
    \label{eq:jchsector_dimension}
\end{equation}

The first binomial factor counts the possible configurations of the $N^{(q)}_{\rm tot}$ excited qubits, while the second distributes the remaining photons $N_{\rm tot}=Q-N^{(q)}_{\rm tot}$ among the $n_m$ qumodes. We use $D=4$, so the unrestricted space has dimension $512$ and the selected sector has dimension $d=38$.

With detuning $\delta=\omega_q-\omega_c$, the frequency terms in the fixed-$Q$ sector satisfy
\begin{equation}
    \omega_c\hat N_{\rm tot}+\omega_q\hat N^{(q)}_{\rm tot}=\omega_c Q\hat I+\delta\hat N^{(q)}_{\rm tot}.
\end{equation}

We subtract the common contribution $\omega_c Q=3\omega_c$  and report energies and free energies for the shifted Hamiltonian $\hat H^{\prime}=\hat H_{\mathrm{JCH}}-\omega_c Q\hat I$. 

For an isolated cavity ($J=0$), the local coupling mixes the states $\ket{\downarrow}_{q_r}\otimes\ket{Q_r}_{m_r}$ and $\ket{\uparrow}_{q_r}\otimes\ket{Q_r-1}_{m_r}$. The resulting eigenstates are hybrid light-matter excitations known as lower and upper polaritons, with the lower-branch energies given by
\begin{equation}
    E_{Q_r,-}=Q_r\omega_c+\frac{\delta}{2}-\sqrt{\frac{\delta^2}{4}+Q_rg^2},\qquad E_0=0.
    \label{eq:jchlocalpolariton}
\end{equation}

Unlike those of a harmonic oscillator, the energy levels of a lower polariton are not equally spaced because the qubit can accommodate at most one excitation. This anharmonicity produces an effective interaction between polaritons. To characterize it, consider two identical isolated cavities with two total excitations. Placing one lower polariton on each site gives energy $2E_{1,-}$, whereas placing both on the same site gives $E_{2,-}+E_0$. The energy difference defines the effective on-site interaction,
\begin{equation}
    U_{\rm eff}=E_{2,-}+E_0-2E_{1,-}.
    \label{eq:jchueff}
\end{equation}

A positive $U_{\rm eff}$ favors distributing the excitations between the two sites and therefore represents an effective repulsion. As positive detuning increases, the lower polaritons become more photon-like, reducing the influence of the qubit's nonlinearity and weakening this effective interaction.

We measure energies in units of $g>0$. We consider ranks $m\in\{3,5,7,9\}$, and scan four parameter combinations:
\begin{equation}
    \left(\frac{J}{g},\frac{\delta}{g}\right)\in\left\{(0.5,0),\,(1.5,0),\,(0.5,2),\,(1.5,2)\right\},
    \label{eq:jchbenchmarkparameters}
\end{equation}
for which the effective on-site interaction is
\begin{equation}
    \frac{U_{\rm eff}}{g}=\begin{cases}
        2-\sqrt{2}\simeq0.59, & \delta/g=0,\\[2pt]
        2\sqrt{2}-\sqrt{3}-1\simeq0.096, & \delta/g=2.
    \end{cases}
    \label{eq:jcheffectiveinteraction}
\end{equation}

We choose the references to be orthogonal product states of the qubit computational basis and the qumode Fock basis,
\begin{equation}
    \ket{c_k}=\bigotimes_{r=0}^{n_m-1}\left(\ket{\chi_r^{(k)}}_{q_r}\otimes\ket{n_r^{(k)}}_{m_r}\right),\qquad \chi_r^{(k)}\in\{\downarrow,\uparrow\},
\end{equation}
satisfying $\sum_r(e_r^{(k)}+n_r^{(k)})=Q=3$, where $e_r^{(k)}=0,1$ for $\chi_r^{(k)}=\downarrow,\uparrow$. The reference-state selection is described in Appendix~\ref{app:references-jch}.

Fig.~\ref{fig:jch_results} shows the temperature dependence of the free energy and the state-preparation accuracy for the resonant regime $(J/g,\delta/g)=(0.5,0)$. Here the infidelity relative to the exact rank-$m$ state varies nonmonotonically with $m$: the cutoff splits a degenerate pair at $m=5$ and falls across a narrow energy gap at $m=7$, so branch mixing carries little free-energy penalty in either case. At $m=9$, the entire low-energy cluster is retained and the remaining full-Gibbs infidelity is dominated by rank truncation.

\begin{figure*}[!t]
 \centering
 \includegraphics[width=0.49\textwidth]{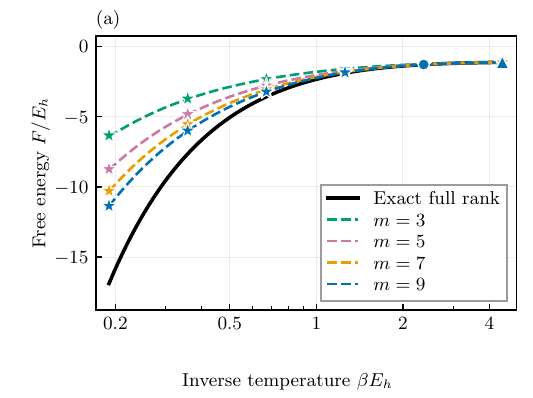}
 \hfill
 \includegraphics[width=0.49\textwidth]{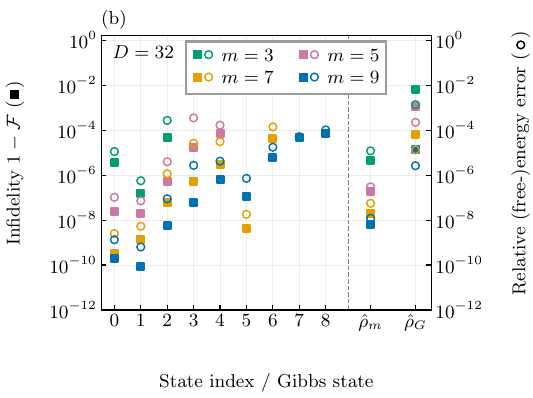}
 \caption{Temperature dependence and state accuracy for the H$_2$/STO-3G molecule-cavity Pauli-Fierz model at $R=0.74$~\AA, $\lambda=0.25$, and $\omega=1\,E_h$ ($n_q=4$, $n_m=1$, $D=32$, $N^{(q)}_{\rm{tot}}=2$, $S_z=0$, $d=128$). (a) Free energy $F/E_h$ versus inverse temperature $\beta E_h$ for $m=3,5,7,9$. (b) State and ensemble accuracy at the coldest point, $\beta E_h\simeq 4.4$ ($90\%$ ground-state population). Curves, symbols, and error metrics follow Figs.~\ref{fig:bh_m3_thermodynamics} and~\ref{fig:bh_state_accuracy}.}
 \label{fig:pf_results}
\end{figure*}

Table~\ref{tab:jch_rank_scans} summarizes the four parameter scans. All points reach the accuracy target, though the maximum adaptive circuit sizes vary considerably between parameter regimes. In particular, the largest circuit occurs for $(J/g,\delta/g)=(0.5,2)$, reaching 952 gates, compared with 347 gates for $(1.5,2)$. Fresh starts and temperature continuation each account for $35.4\%$ of the selected circuits, and rank continuation for $29.2\%$. At the $82.3\%$ of points where a fresh start reaches the target, including continuations reduces the aggregate gate count by $11.0\%$. Continuation reaches the target at the remaining $17.7\%$ of points.

\begin{table}[tbp]
    \centering
    \begin{tabular}{rcccrr}
        \hline\hline
        $J/g$ & $\delta/g$ & $\beta_{\min}g$ & $\beta_{\max}g$ & Target met & Largest $N_g$ \\
        \hline
        $0.5$ & $0$ & $0.1483$ & $2.6170$ & $24/24$ & $457$ \\
        $1.5$ & $0$ & $0.0687$ & $1.0416$ & $24/24$ & $366$ \\
        $0.5$ & $2$ & $0.1162$ & $2.1680$ & $24/24$ & $952$ \\
        $1.5$ & $2$ & $0.0579$ & $0.8066$ & $24/24$ & $347$ \\
        \hline
        Total & & & & $96/96$ & \\
        \hline\hline
    \end{tabular}
    \caption{JCH scans. Each parameter combination contains 24 temperature-rank cells: six temperatures and four ranks, $m=3,5,7,9$. ``Target met'' counts points satisfying Eq.~\eqref{eq:protocol_rank_target}. The final column gives the largest selected adaptive gate count.}
    \label{tab:jch_rank_scans}
\end{table}
\begin{figure*}[!t]
 \centering
 \includegraphics[width=\textwidth]{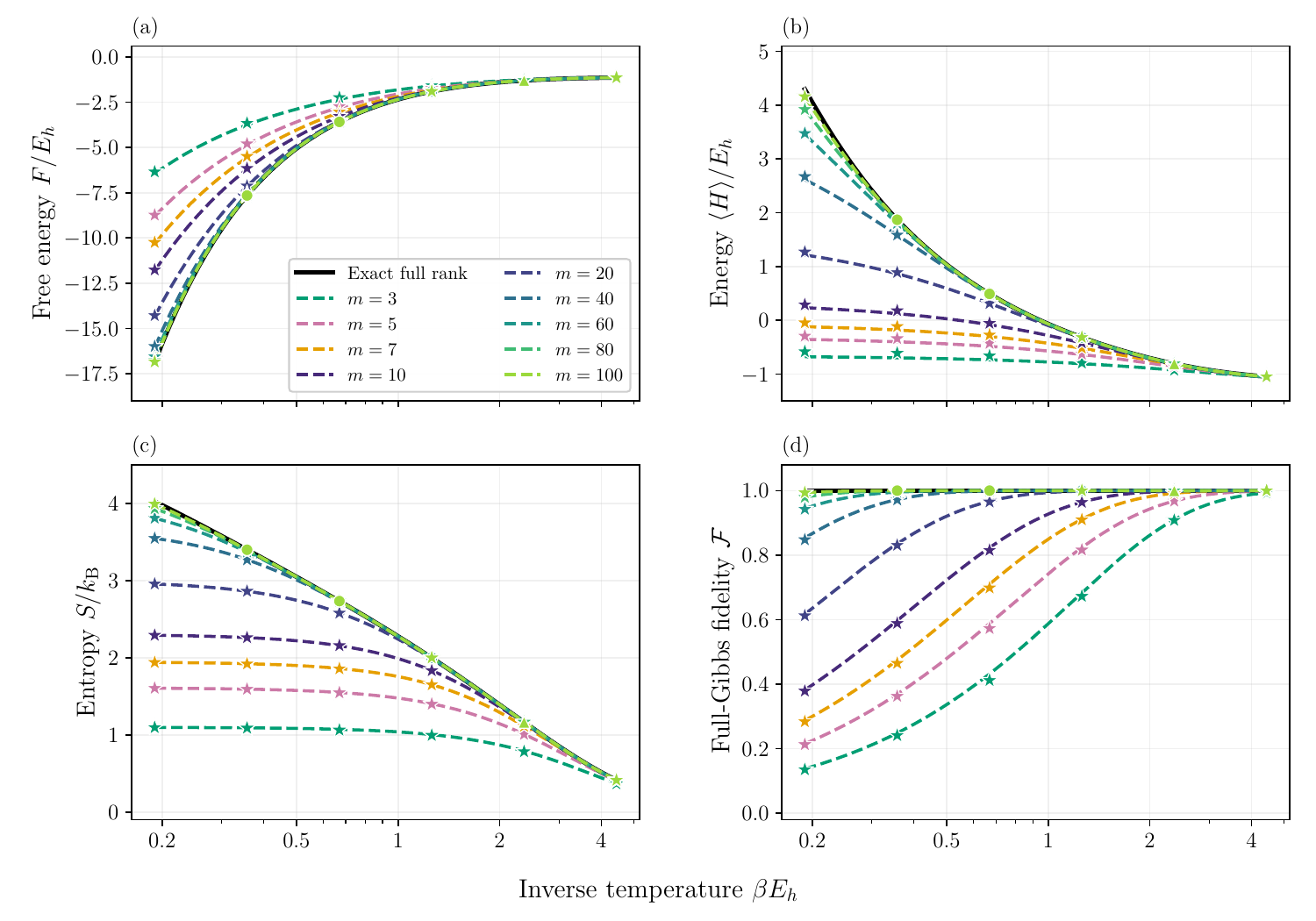}
 \caption{High-rank thermodynamics for the H$_2$/STO-3G Pauli-Fierz model at $D=32$ (parameters as in Fig.~\ref{fig:pf_results}): (a) free energy $F/E_h$, (b) mean energy $\langle\hat H_{\rm PF}\rangle/E_h$, (c) entropy $S/k_{\rm B}$, and (d) squared Uhlmann fidelity with the full Gibbs state. Solid black and colored dashed curves denote the full Gibbs and exact rank-$m$ references for $m=3,5,7,10,20,40,60,80,100$, and symbols show the variational results.}
 \label{fig:pf_high_rank_thermodynamics}
\end{figure*}

\subsection[Molecule-cavity system]{A molecule coupled to a cavity mode}
\label{sec:chemistry}

We next consider a fixed-nuclei H$_2$ molecule coupled to a quantized cavity mode. The molecule is encoded using $n_q=4$ qubits, with $\ket{\downarrow}_{q_r}$ and $\ket{\uparrow}_{q_r}$ representing an empty and occupied spin orbital, respectively, while the cavity field is represented by $n_m=1$ qumode. The resulting Hilbert space is $\mathcal H_{\rm q}^{\otimes 4}\otimes\mathcal H_{\rm m}$. In the long-wavelength, length-gauge description, the Pauli-Fierz Hamiltonian \cite{ruggenthaler2023,rokaj2018,chiari2025} for a single polarization and a finite electronic basis is
\begin{equation}
 \hat H_{\rm PF}=\hat H_e+\omega\hat a^\dagger\hat a
 -\lambda\sqrt{\frac{\omega}{2}}\,\hat d_z(\hat a+\hat a^\dagger)
 +\frac{\lambda^2}{2}\hat d_z^2.
 \label{eq:pf}
\end{equation}
$\hat H_e$ is the molecular electronic Hamiltonian, including nuclear repulsion, $\omega$ is the cavity-mode frequency, $\hat d_z$ is the finite-basis dipole operator along the cavity polarization, and $\lambda$ sets the light-matter coupling strength. The third and fourth terms describe the dipole coupling between the molecule and the cavity field and the dipole self-energy, respectively. The constant photon zero-point energy is omitted. We work in atomic units throughout this section, setting $\hbar=m_e=e=4\pi\varepsilon_0=1$.

As a toy example, we consider H$_2$ in the STO-3G basis set, with the two protons at $z=\pm0.37\,\text{\AA}$, cavity polarization along the bond, $\omega=1\, E_h$, and $\lambda=0.25$, where $E_h$ is the Hartree energy. Molecular integrals were computed with PySCF \cite{sun2018}. Hamiltonian coefficients and orbital conventions are given in Appendix~\ref{app:chemistry}. We choose this value of $\lambda$ to investigate a regime in which electron-photon correlations are appreciable.

The ensemble is restricted to the sector with electron number $N_{\rm tot}^{(q)}=2$ and spin projection $S_z=0$, which contains three electronic singlets and one triplet. We use tensor products of orthogonal spin-adapted electronic configurations and photon Fock states, ordered by their diagonal uncoupled energies. Every gate in the adaptive pool conserves electron number, spin projection, total spin, and combined electronic-inversion and photon-number parity $\hat\Pi_{\mathrm{PF}}=(-1)^{\hat N_u+\hat N_{\mathrm{tot}}}$. Electronic pair rotations, number phases, photon squeezing, and Kerr phases are supplemented by two distinct displacement operations conditioned on electronic transitions (see Table~\ref{tab:adaptive-gate-pools}). 

We retain photon occupations $0,\ldots,D-1$ at $D=16$ and $32$. The resulting truncated Hilbert spaces within the $N^{(q)}_{\rm{tot}}=2,S_z=0$ sector have dimensions $d=4D=64$ and $128$, respectively, and both main benchmarks use $m\in\{3,5,7,9\}$. 

Fig.~\ref{fig:pf_results} shows the free-energy scan and cold-endpoint accuracy at $D=32$. The variational free energies follow the rank-$m$ curves across temperature, and the cold-endpoint full-Gibbs infidelity approaches the rank-truncation limit as $m$ increases.

\begin{table}[h]
 \centering
 \begin{tabular}{rcccr}
  \hline\hline
  $D$ & $\beta_{\min}E_h$ & $\beta_{\max}E_h$
      & Target met & Largest $N_g$\\
  \hline
  16 & $0.1800$ & $4.4361$ & $24/24$ & $862$\\
  32 & $0.1901$ & $4.4361$ & $24/24$ & $839$\\
  \hline
  Total & & & $48/48$ &\\
  \hline\hline
 \end{tabular}
 \caption{Molecule-cavity scans. Each cutoff contains 24 temperature-rank cells: six temperatures and four ranks, $m=3,5,7,9$. ``Target met'' counts points satisfying Eq.~\eqref{eq:protocol_rank_target}. The final column gives the largest selected native-gate count.}
 \label{tab:pq_rank_scans}
\end{table}

Table~\ref{tab:pq_rank_scans} summarizes both cutoff scans. All points satisfy the accuracy target. At both cutoffs, the longest circuit occurs at the lowest temperature and highest rank, with 862 native gates for $D=16$ and 839 for $D=32$. Unlike the preceding models, these counts include the compilation of adaptive pool operations into the native qubit, qumode, and hybrid gate set. At higher temperatures, some low-rank reference ensembles already satisfy the accuracy target without adaptive gates.

Fresh starts account for $87.5\%$ of the selected circuits, temperature continuation for $10.4\%$, and rank continuation for $2.1\%$. At the $95.8\%$ of points where a fresh start reaches the target, including continuations reduces the aggregate native gate count by $1.5\%$. Continuation reaches the target at the remaining $4.2\%$ of points, corresponding to the coldest $m=9$ point for each cutoff.

\begin{table*}[t]
    \centering
    \small
    \setlength{\tabcolsep}{3pt}
    \begin{tabular}{lllllll}
        \hline\hline
        Circuit & $D$ & $m$ & Inverse temperature & CV/hybrid gates & Sum of gate bounds & CNOT upper bound \\
        \hline
        BH, $\Lambda_{\rm BH}=-3$ & 10 & 9 & $\beta J=0.2721$ & 22 & $5N_{\mathrm{CNOT}}^{\mathrm{QSD}}(4)+17N_{\mathrm{CNOT}}^{\mathrm{QSD}}(8)$ & $527{,}840$ \\
        BKC+Kerr, $U/J=-1$ & 6 & 7 & $\beta J=0.2841$ & 91 & $39N_{\mathrm{CNOT}}^{\mathrm{QSD}}(3)+52N_{\mathrm{CNOT}}^{\mathrm{QSD}}(6)$ & $97{,}916$ \\
        JCH, $J/g=0.5$, $\delta=0$ & 4 & 9 & $\beta g=0.8300$ & 256 & $134N_{\mathrm{CNOT}}^{\mathrm{QSD}}(3)+122N_{\mathrm{CNOT}}^{\mathrm{QSD}}(4)$ & $14{,}880$ \\
        PF, molecule-cavity & 32 & 9 & $\beta E_h=1.2583$ & 41 & $9N_{\mathrm{CNOT}}^{\mathrm{QSD}}(5)+32N_{\mathrm{CNOT}}^{\mathrm{QSD}}(6)$ & $63{,}772$ \\
        \hline\hline
    \end{tabular}
    \caption{Native CV and hybrid gate counts and upper bounds on the CNOT cost of their qubit implementation. We count the native gates in each saved adaptive unitary according to Appendix~\ref{app:resources} and sum the per-gate bounds $N_{\mathrm{CNOT}}^{\mathrm{QSD}}(s)$ from Eq.~(\ref{eq:cnot_circuit_total}). The comparison excludes purely qubit gates, reference-state preparation, and thermal-weight loading.}
    \label{tab:cnot_circuits}
\end{table*}

Comparing $D=16$ and $D=32$ shows the role of photon truncation since both cutoffs yield nearly identical low-energy spectra and full-Gibbs free energies at low temperatures, while at higher temperatures their full-Gibbs free energies differ increasingly as higher photon occupations become thermally populated. 

To test performance at larger ranks, Fig.~\ref{fig:pf_high_rank_thermodynamics} extends the $D=32$ calculations up to $m=100$. This separate scan uses $\tau_m=\max(0.1\Delta F_{\rm trunc},10^{-4}E_h)$ and permits the reference updates described in Appendix~\ref{app:references-pf}. All points satisfy this criterion. The figure displays nine of the thirteen sampled ranks. The prepared thermodynamic observables approach the full Gibbs curves as $m$ increases. At the highest temperature, $\beta E_h\simeq 0.19$, the squared fidelity with the full Gibbs state reaches $0.9935$ for $m=100$, close to the rank limit $w_{100}\simeq 0.9938$.
\subsection{Circuit-level overhead of qubit encoding}
\label{sec:cnot_resources}

To estimate the CNOT overhead of implementing the native hybrid circuits using only qubits, we consider the CV and hybrid gates in one representative optimized circuit per model. For each model, we select the circuit at the fourth of the six inverse-temperature points and the largest rank $m$ for the parameter set listed in Table~\ref{tab:cnot_circuits}. We encode the $D$ retained Fock levels of each qumode in $q=\lceil\log_2 D\rceil$ qubits and retain the original physical qubits for hybrid gates. We represent each gate by a unitary on the retained space. When $D<2^q$, we extend this unitary to the full binary register.

Let $s$ denote the number of qubits on which a hybrid gate acts. We have $s=q$ for a single-qumode gate, $s=2q$ for a two-qumode gate, and $s=q+1$ for a gate coupling one qumode to one physical qubit. Assuming arbitrary single-qubit rotations and all-to-all connectivity, the quantum Shannon decomposition (QSD) \cite{Shende:2006onn} implements any $s$-qubit unitary exactly up to a global phase using at most
\begin{equation}
    N_{\mathrm{CNOT}}^{\mathrm{QSD}}(s)=\frac{23}{48}4^s-\frac{3}{2}2^s+\frac{4}{3},
    \qquad s\geq 2,
    \label{eq:cnot_circuit_total}
\end{equation}
CNOTs, as shown in Eq.~(19) of Ref.~\cite{Shende:2006onn}. Summing $N_{\mathrm{CNOT}}^{\mathrm{QSD}}(s)$ over the included gates gives the circuit bounds in Table~\ref{tab:cnot_circuits}.

Because QSD treats each gate as an unstructured $s$-qubit unitary, these counts are upper bounds. A systematic compilation procedure that exploits the bosonic encoding and the structure of the gate generators can bring this CNOT cost down substantially, for instance through Gray-code or basis-transformed encodings~\cite{Sawaya2020QuditEncoding,DiMatteo:2020dhe,Macridin:2018oli} and structure-aware gate synthesis~\cite{Krol:2021jpg,crane_hybrid_2026}.
\section[Thermal correlation functions]{Time-dependent thermal correlation functions}
\label{sec:correlations}

An important application of finite-temperature quantum simulation is to compute dynamical response functions, which allow probing the excitation spectra, among other applications \cite{Somma:2001kjh,Sun:2020dzq,Cohen:2021imf}. Because our adaptive circuits are optimized solely to minimize the equilibrium free energy, time-dependent thermal correlation functions serve as a natural test of whether state-preparation accuracy carries over to real-time dynamics.

For a Hermitian observable $\hat O$, we evaluate the unsymmetrized autocorrelation
\begin{equation}
\begin{aligned}
C_{\hat\rho}^{(O)}(t) &=\operatorname{Tr}[\hat\rho\hat O(t)\hat O],\\
\hat O(t)&=e^{i\hat Ht/\hbar}\hat O e^{-i\hat Ht/\hbar},
\end{aligned}
\label{eq:correlation}
\end{equation}
where $\hat O = \hat O(0)$. We compare the prepared TEPID state $\hat\rho_V$, the exact rank-$m$ Gibbs state $\hat\rho_m$ and the full Gibbs state $\hat\rho_G$. Their correlators are denoted $C_{\rm V}^{(O)}$, $C_m^{(O)}$ and $C_{\rm G}^{(O)}$, respectively.

Since $\hat O$ is Hermitian, the real and imaginary parts of the autocorrelation satisfy
\begin{equation}
\begin{aligned}
\operatorname{Re}C_{\hat\rho}^{(O)}(t) &=\frac{1}{2}\operatorname{Tr}[\hat\rho\{\hat O(t),\hat O\}],\\
\operatorname{Im}C_{\hat\rho}^{(O)}(t) &=\frac{1}{2i}\operatorname{Tr} [\hat\rho[\hat O(t),\hat O]].
\end{aligned}
\label{eq:correlation_components}
\end{equation}
The imaginary component therefore contains noncommutativity information. For the full Gibbs state, Eq.~\eqref{eq:correlation} also gives the spectral representation
\begin{equation}
C_{\rm G}^{(O)}(t)=\sum_{a,b=0}^{d-1}\frac{e^{-\beta E_a}}{Z} \bigl|\langle E_a|\hat O|E_b\rangle\bigr|^2 e^{i(E_a-E_b)t/\hbar}.
 \label{eq:correlation_spectral}
\end{equation}
For the exact rank-$m$ state, the initial-state sum over $a$ is restricted to $a<m$, with normalization $Z_m$, while the intermediate-state sum over $b$ still spans the full propagation space. The energy gaps $E_a - E_b$ produce oscillations in the correlation function. 

\begin{figure*}[!t]
 \centering
 \includegraphics[width=\linewidth]{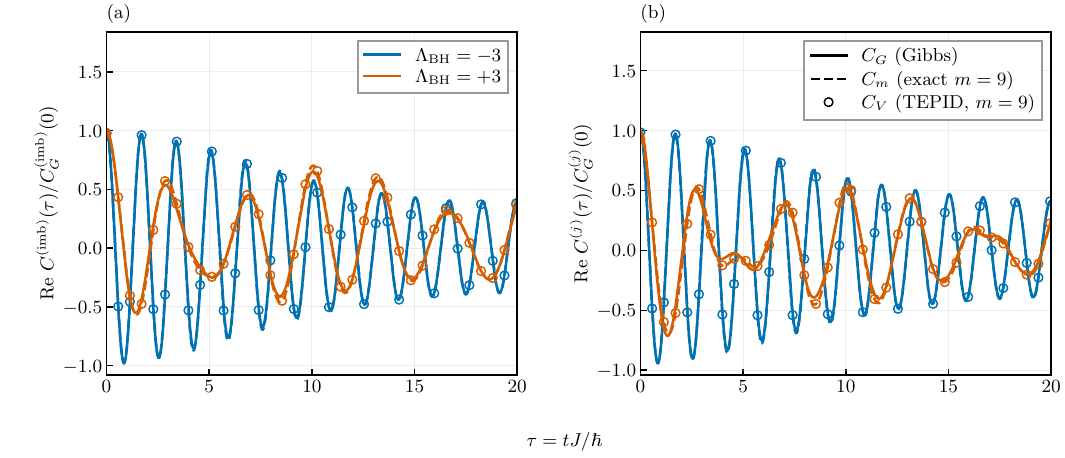}
\caption{Real parts of the normalized BH autocorrelations. Panel (a) uses the density imbalance and panel (b) the bond current. Blue denotes $\Lambda_{\rm BH}=-3$ and $\beta J\simeq 0.4631$, while orange denotes $\Lambda_{\rm BH}=+3$ and $\beta J\simeq 0.4599$, both with $m=9$. Solid curves are the full Gibbs result $C_{\rm G}$, dashed curves are the exact rank-nine result $C_m$, and open circles are the TEPID result $C_{\rm V}$.}
 \label{fig:bh_correlation_real}
\end{figure*}

We define the preparation, rank-truncation and total deviations as
\begin{align}
\delta C_{\rm opt}^{(O)}(t)&=C_{\rm V}^{(O)}(t)-C_m^{(O)}(t),\nonumber\\
\delta C_{\rm rank}^{(O)}(t)&=C_m^{(O)}(t)-C_{\rm G}^{(O)}(t),\nonumber\\
\delta C_{\rm total}^{(O)}(t)&=C_{\rm V}^{(O)}(t)-C_{\rm G}^{(O)}(t) =\delta C_{\rm opt}^{(O)}(t)+\delta C_{\rm rank}^{(O)}(t).
 \label{eq:correlationerrors}
\end{align}

\begin{figure*}[!t]
 \centering
 \includegraphics[width=\linewidth]{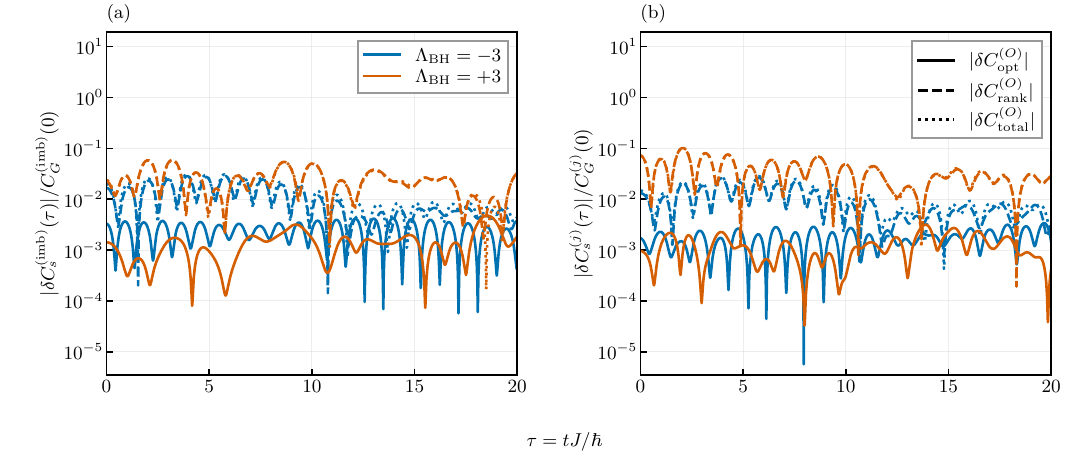}
\caption{Normalized magnitudes of the complex BH correlation deviations, defined in Eq.~\eqref{eq:correlation_error_magnitude}. Panel (a) uses the density imbalance and panel (b) the bond current. Blue denotes $\Lambda_{\rm BH}=-3$ and $\beta J\simeq 0.4631$, while orange denotes $\Lambda_{\rm BH}=+3$ and $\beta J\simeq 0.4599$, with $m=9$ in both cells. Solid curves give the preparation error $|C_{\rm V}-C_m|$, dashed curves the rank-truncation error $|C_m-C_{\rm G}|$, and dotted curves the total error $|C_{\rm V}-C_{\rm G}|$. Every error is divided by its cell's observable-specific $C_{\rm G}^{(O)}(0)$.}
 \label{fig:bh_correlation_error}
\end{figure*}

All correlators and their deviations are normalized by the full-Gibbs equal-time value
\begin{equation}
C_{\rm G}^{(O)}(0)=\operatorname{Tr}[\hat\rho_G\hat O^2]>0,
 \label{eq:correlation_normalization}
\end{equation}
which avoids artificial divergences near zeros of $C_{\rm G}^{(O)}(t)$. We quantify accuracy using the normalized magnitudes
\begin{equation}
e_s^{(O)}(t)=\frac{|\delta C_s^{(O)}(t)|}{C_{\rm G}^{(O)}(0)}\geq0, \qquad s\in\{\mathrm{opt},\mathrm{rank},\mathrm{total}\},
 \label{eq:correlation_error_magnitude}
\end{equation}
which capture both amplitude and phase errors, and summarize them on a sampled time grid $\mathcal T$ via the maximum and root-mean-square values
\begin{equation}
\begin{aligned}
\epsilon_s^{(O)}&=\max_{t\in\mathcal T}e_s^{(O)}(t),\\
e_{{\rm rms},s}^{(O)}&= \left[\frac{1}{|\mathcal T|}\sum_{t\in\mathcal T} \bigl(e_s^{(O)}(t)\bigr)^2\right]^{1/2}.
\end{aligned}
\label{eq:correlation_summary_errors}
\end{equation}

\subsection{Density-imbalance and bond-current autocorrelations}
\label{sec:bh_correlations}

For the three-site, $N_{\rm tot}=9$ BH model, we evaluate two number-preserving complementary dynamical benchmarks: the density-imbalance autocorrelation and the bond-current autocorrelation. The density-imbalance observable is
\begin{equation}
\hat A_{\rm imb}=\hat N_0-\hat N_1,
 \label{eq:bh_imbalance_correlation}
\end{equation}
and the dimensionless bond-current observable is
\begin{equation}
\hat\jmath_{01}= i \left(\hat a_0^\dagger\hat a_1-\hat a_1^\dagger\hat a_0\right).
 \label{eq:bh_current_correlation}
\end{equation}
The corresponding physical particle-current operator is $\hat{\mathcal{J}}_{01}=(J/\hbar)\hat{\jmath}_{01}$. The imbalance autocorrelation $C_{\hat\rho}^{(\rm imb)}$ probes site-occupation fluctuations~\cite{RothBurnett2004}, while the bond-current autocorrelation $C_{\hat\rho}^{(j)}$ probes hopping coherences and particle-flow memory~\cite{VasicVucicevic2024}, which remain correlated even when the equilibrium mean current vanishes. Time is expressed in dimensionless units 
$\tau=tJ/\hbar$.

We test two $m=9$ cells from Sec.~\ref{sec:bh},
\begin{equation}
\begin{aligned}
\Lambda_{\rm BH}&=-3, & \beta J&\simeq 0.4631\\
\Lambda_{\rm BH}&=+3, & \beta J&\simeq 0.4599.
\end{aligned}
\label{eq:bh_correlation_cells}
\end{equation}
The corresponding ground-state populations in the full Gibbs ensembles are approximately $68\%$ and $39\%$, respectively, so both retain significant thermal excitations.

Fig.~\ref{fig:bh_correlation_real} shows that the prepared ensembles closely track the exact correlations for both observables. The unnormalized amplitudes are $C_{\rm G}^{(\rm imb)}(0)\simeq6.5$ and $C_{\rm G}^{(j)}(0)\simeq10$ for the repulsive case, compared with $16$ and $8.1$ for the attractive case, indicating larger imbalance fluctuations but smaller current fluctuations in the attractive regime. Comparable agreement also extends to the imaginary (commutator) parts.

Fig.~\ref{fig:bh_correlation_error} shows the magnitudes of the complex correlation errors $e_s^{(O)}(\tau)$, and Table~\ref{tab:bh_correlation_errors} reports the maximum sampled errors $\epsilon_s^{(O)}$, with the corresponding root-mean-square values $e_{{\rm rms},s}^{(O)}$ in parentheses for $0\leq\tau\leq20$. For both observables and interaction regimes, the rank-truncation errors exceed the preparation errors under both measures, indicating that finite retained rank is the dominant source of discrepancy with the full Gibbs dynamics.
\begin{table}[h]
 \centering
 \resizebox{\columnwidth}{!}{%
 \begin{tabular}{rlccc}
  \hline\hline
  $\Lambda_{\rm BH}$ & Observable & Preparation & \shortstack{Rank\\truncation} & Total \\
  \hline
  $-3$ & Imbalance & $0.42\%\;(0.26\%)$ & $2.9\%\;(1.3\%)$ & $3.1\%\;(1.4\%)$ \\
  $-3$ & Current & $0.34\%\;(0.18\%)$ & $2.6\%\;(1.1\%)$ & $2.8\%\;(1.2\%)$ \\
  $+3$ & Imbalance & $0.48\%\;(0.17\%)$ & $5.9\%\;(2.7\%)$ & $5.8\%\;(2.7\%)$ \\
  $+3$ & Current & $0.32\%\;(0.14\%)$ & $10.1\%\;(4.0\%)$ & $10.2\%\;(4.0\%)$ \\
  \hline\hline
 \end{tabular}%
 }
 \caption{BH correlation errors over $0\leq\tau\leq20$. Each entry gives the maximum sampled error, with the RMS value in parentheses. Errors are expressed as percentages of $C_{\rm G}^{(O)}(0)$.}
 \label{tab:bh_correlation_errors}
\end{table}

Across both regimes, maximum preparation errors remain below $0.5\%$ of $C_{\rm G}^{(O)}(0)$, and rank truncation accounts for most of the discrepancy with the full Gibbs dynamics. For both observables, the rank-truncation and total errors are larger in the attractive case, where the ground-state population is smaller ($39\%$ vs.\ $68\%$). The preparation error is larger for the attractive imbalance but slightly smaller for the attractive current.

\subsection{Electronic dipole autocorrelation}
\label{sec:molecule_correlations}

For the H$_2$/STO-3G molecule-cavity model with the cavity field polarized along the molecular axis $z$, the electronic dipole operator is
\begin{equation}
 \hat d_z = -e\sum_{i=1}^{N^{(q)}_{\rm tot}}\hat z_i.
 \label{eq:molecule_electronic_dipole}
\end{equation}
In the finite orbital basis, its second-quantized representation is
\begin{equation}
 \begin{aligned}
 \hat d_z &= -e\sum_{p,q,\sigma} z_{pq}\hat c_{p\sigma}^{\dagger}\hat c_{q\sigma}, \\
 z_{pq} &= \int\! \phi_p^*(\mathbf r)\,z\,\phi_q(\mathbf r)\,d\mathbf r.
 \end{aligned}
 \label{eq:molecule_dipole_orbital_basis}
\end{equation}
Here $\phi_p$ denotes a spatial orbital, $\sigma$ labels the electron spin projection, $z$ is the Cartesian coordinate along the $z$-axis, and $e>0$ is the elementary charge.

On the joint electronic-photon Hilbert space, we use
\begin{equation}
 \hat O_d = \hat d_z\otimes \hat{I}_{\rm cav},
 \label{eq:molecule_joint_dipole}
\end{equation}
evolving under the full coupled Pauli-Fierz Hamiltonian $\hat H_{\rm PF}$. The electronic dipole operator conserves electron number, spin, and photon-number parity. However, it reverses electronic inversion parity, thereby connecting states with opposite eigenvalues of $\hat\Pi_{\mathrm{PF}}$. We therefore perform the time evolution in the full $N^{(q)}_{\rm{tot}}=2, S_z=0$ sector. Although the equilibrium mean dipole vanishes, $C_{\hat\rho}^{(d)}(t)$ captures polarization-fluctuation memory and cavity-modified dipole transition energies and strengths~\cite{Flick2017QEDChemistry}. Time is expressed as
$\tau=tE_h/\hbar$ and unnormalized correlations have units $(ea_0)^2$, where $a_0$ is the Bohr radius. We evaluate two $m=9$ ensembles from the $D=32$ scan of Sec.~\ref{sec:chemistry}: $\beta E_h\simeq2.4$ and $\beta E_h\simeq4.4$, with exact full-Gibbs ground-state populations of $65\%$ and $90\%$, respectively.

\begin{figure}[!h]
 \centering
 \includegraphics[width=\columnwidth]{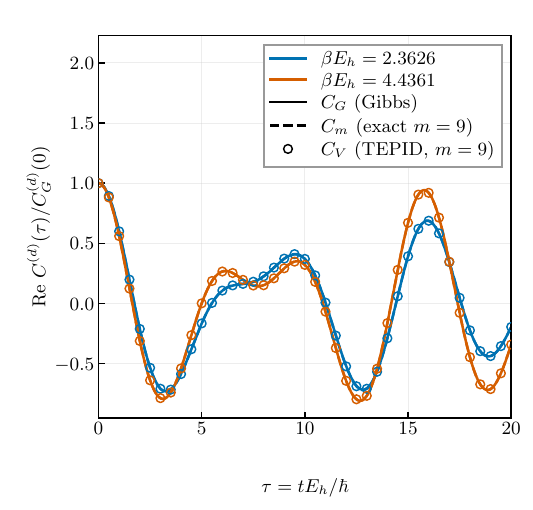}
 \caption{Real part of the normalized electronic dipole autocorrelation for the molecule-cavity model at $D=32$ and $m=9$. Blue denotes $\beta E_h\simeq2.4$ and orange denotes $\beta E_h\simeq4.4$, corresponding to full-Gibbs ground-state populations of $65\%$ and $90\%$, respectively. Solid curves, dashed curves, and open circles represent $C_{\rm G}$, $C_m$, and $C_{\rm V}$, respectively. Each temperature uses its own full-Gibbs equal-time value $C_{\rm G}^{(d)}(0)$ for normalization.}
 \label{fig:pf_dipole_correlation}
\end{figure}

Fig.~\ref{fig:pf_dipole_correlation} shows that the prepared ensembles closely reproduce the real part of the exact rank-nine dipole autocorrelation at both temperatures with comparable agreement for the imaginary part. The equal-time dipole fluctuations are approximately $1.3(ea_0)^2$ at both temperatures. 

\begin{table}[h]
\centering
\begingroup
\footnotesize
\setlength{\tabcolsep}{2pt}
\begin{tabular}{rccc}
\hline\hline
$\beta E_h$ & Preparation & \shortstack{Rank\\truncation} & Total \\
\hline
$2.3626$ & $3.1(1.9)\times10^{-2}\%$ & $3.9(2.0)\times10^{-1}\%$ & $4.2(2.1)\times10^{-1}\%$ \\
$4.4361$ & $4.7(2.6)\times10^{-4}\%$ & $1.6(1.0)\times10^{-3}\%$ & $1.8(1.1)\times10^{-3}\%$ \\
\hline\hline
\end{tabular}
\endgroup
\caption{Dipole-correlation errors for $D=32$ and $m=9$ over $0\leq\tau\leq20$. Each entry gives the maximum sampled normalized complex-error magnitude, with the root-mean-square value in parentheses.}
\label{tab:pf_dipole_correlation_errors}
\end{table}

\begin{figure}[!h]
 \centering
 \includegraphics[width=\columnwidth]{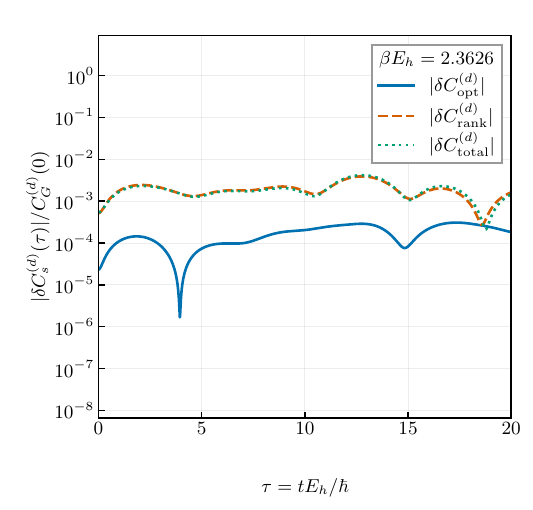}
 \caption{Normalized magnitudes of the complex dipole-correlation deviations at $\beta E_h\simeq2.4$, with $D=32$ and $m=9$, defined in Eq.~\eqref{eq:correlation_error_magnitude}. Solid, dashed, and dotted curves denote the preparation error $|C_{\rm V}-C_m|$, rank-truncation error $|C_m-C_{\rm G}|$, and total error $|C_{\rm V}-C_{\rm G}|$, respectively. All errors are normalized by $C_{\rm G}^{(d)}(0)$.}
 \label{fig:pf_dipole_correlation_errors}
\end{figure}

Fig.~\ref{fig:pf_dipole_correlation_errors} separates preparation and rank-truncation errors at $\beta E_h\simeq2.4$, and Table~\ref{tab:pf_dipole_correlation_errors} summarizes the complex errors over $0\leq\tau\leq20$. At both temperatures, rank truncation dominates preparation error in both maximum and RMS norms, and errors drop sharply at the colder endpoint. Supporting runs at $m=3,5,7$ confirm this trend: increasing $m$ from $3$ to $9$ reduces the maximum total error from $13\%$ to $0.42\%$ at $\beta E_h\simeq2.4$, and from $1.2\%$ to $0.0018\%$ at $\beta E_h\simeq4.4$. Increasing the photon cutoff to $D=64$ changes the normalized correlations by less than $10^{-10}$, showing that the tested photon-cutoff changes are negligible at these temperatures.
\section{Thermal out-of-time-ordered correlators (OTOCs)}
\label{sec:OTOCs}

In this section, we consider thermal out-of-time-ordered correlators (OTOCs). These quantities are used to study information scrambling~\cite{RobertsPRL2016}, quantum chaos~\cite{MaldacenaJHEP2016}, and black hole physics~\cite{ShenkerJHEP2014}, and quantify how a local perturbation spreads in a finite-temperature quantum system. For a perturbation $\hat W$ and probe $\hat V$, the regularized OTOC considered here is
\begin{equation}\label{eq:OTOCdefinition}
    F_{\beta}(t)=\frac{1}{Z}\Tr\left(
    e^{-\beta \hat H/2}\,\hat{W}^{\dagger}
    \hat{V}^{\dagger}(t)\hat{W}
    e^{-\beta \hat H/2}\,\hat{V}(t)
    \right),
\end{equation}
where $Z$ is the partition function at inverse temperature $\beta$, and $\hat{V}(t)=e^{\ii\hat Ht/\hbar}\hat{V}e^{-\ii\hat Ht/\hbar}$ is the time-evolved probe operator. Refs.~\cite{Lantagne-HurtubisePRR2020,SundarNJoP2022} introduce a quantum protocol to measure this form of the OTOC. It has been experimentally realized for a one-dimensional transverse-field Ising model on trapped-ion hardware~\cite{GreenPRL2022}. The protocol uses a thermofield double (TFD) state, a purification of the Gibbs state,
\begin{equation}
    \ket{\mathrm{TFD}} \equiv
    \frac{1}{\sqrt{Z}}
    \sum_k e^{-\beta E_k/2}
    \ket{E_k}\otimes\ket{\overline{E_k}},
\end{equation}
where $\{E_k,\ket{E_k}\}$ are the eigenenergies and eigenstates of $\hat H$, respectively, and the overbar denotes complex conjugation in the computational basis. Ref.~\cite{tepid2025} prepares an approximate low-temperature TFD by reusing the learned unitary from finite-rank thermal-state preparation without further circuit optimization. We apply the same construction to the continuous-variable setting.

\begin{figure}[t]
    \centering
    \includegraphics[width=\linewidth]{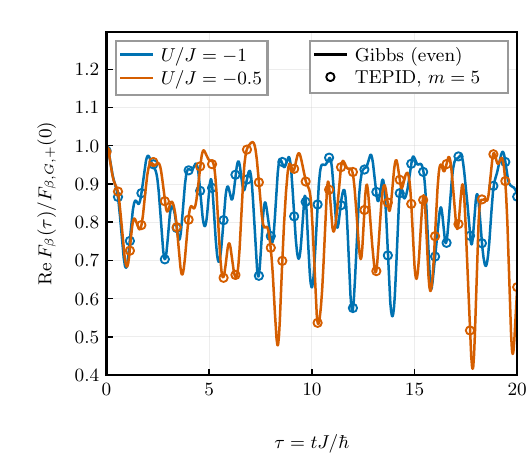}
    \caption{Real parts of the regularized OTOCs for the three-site BKC+Kerr model with $\Delta/J=0.5$, $\mu_{\mathrm{ch}}/J=-3.5$, periodic boundary conditions, local cutoff $D=6$, $\beta J=0.8$, and $m=5$. Blue and orange denote $U/J=-1$ and $-0.5$, respectively. Solid curves use the exact even-parity Gibbs ensemble and open circles use the corresponding TEPID-prepared TFDs.}
    \label{fig:BKC-Kerr-OTOC}
\end{figure}

Figure~\ref{fig:BKC-Kerr-OTOC} uses the selected rank-five BKC+Kerr circuits from the main scans of Sec.~\ref{sec:bkc_kerr}. For $U/J=-1$ and $-0.5$, these contain 170 and 167 gates and were optimized at $\beta J\simeq 0.80$ and $\beta J\simeq 0.88$, respectively. Both source states satisfy the free-energy targets at their optimization temperatures. To evaluate the OTOCs at the common inverse temperature $\beta J=0.8$, we hold the gate parameters and prepared branches fixed and reevaluate their probabilities using the Boltzmann weights of the branch-energy expectations, Eq.~\eqref{eq:profiledweights}. We construct the corresponding TFDs from these branches and reweighted probabilities without further circuit optimization.

We use three physical sites, $\Delta/J=0.5$, $\mu_{\mathrm{ch}}/J=-3.5$, periodic boundary conditions, and local cutoff $D=6$. The perturbation and probe are the photon-number parities on the first and second sites, $\hat W=(-1)^{\hat N_0}$ and $\hat V=(-1)^{\hat N_1}$. Both preserve global parity. The exact reference includes all 108 even-parity states at this cutoff; the trace, partition function, and TFD sum in this calculation are restricted to that sector. For each interaction strength, we normalize both the exact and TEPID curves by the exact zero-time OTOC in the even-parity Gibbs ensemble. Over $0\leq tJ/\hbar\leq20$, the maximum absolute differences between the normalized real OTOCs are $1.3\%$ and $1.6\%$ for $U/J=-1$ and $-0.5$, respectively.

The agreement shows that the selected thermal circuits can also reproduce this dynamical observable at the tested cutoff without optimizing their gates against the OTOC. OTOC cutoff convergence beyond $D=6$ has not been assessed. The small system exhibits oscillatory dynamics, while a larger lattice would be needed for a more faithful study of quantum chaos.

\section{Conclusions and outlook}
\label{sec:conclusions}

We have introduced an adaptive approach to finite-rank thermal-state preparation in interacting bosonic and hybrid qubit-qumode systems, encoding bosonic degrees of freedom directly in oscillator registers. Our numerical benchmarks quantify preparation accuracy and circuit resources across these models and assess how well the prepared ensembles reproduce equilibrium properties and real-time correlation functions.

To initialize these ensembles while preserving the symmetries of each model, we developed sideband-based loading sequences for fixed boson number, fixed bosonic parity, and unrestricted occupations, together with constructions for hybrid qubit-qumode reference states. Coherent preparation uses an auxiliary qubit register to encode the thermal probabilities and control the loading of each physical state. Alternatively, we can use classical sampling to reproduce the same ensemble without requiring a coherent purification.

We benchmarked the method across four models with different interactions and symmetry structures: the Bose-Hubbard model in repulsive and attractive regimes, the bosonic Kitaev chain with Kerr interactions, the Jaynes-Cummings-Hubbard model, and a molecular Pauli-Fierz Hamiltonian. Across the main scans, all selected circuits satisfy the $1\%$ accuracy target, including the coldest, highest-rank strongly attractive Bose-Hubbard case. To test higher-temperature regimes where many excited states contribute, we also extended the molecular Pauli-Fierz benchmark to thermal ranks up to $m=100$. All extended points satisfy their separate $10\%$ criterion, and the resulting thermodynamic observables approach the full Gibbs curves as the ensemble grows. Furthermore, our resource comparison shows that the number of native CV and hybrid gates required to implement the bosonic operations in our benchmark circuits is substantially lower than the corresponding generic CNOT-count upper bounds for qubit-only implementations.

Beyond equilibrium thermodynamics, we evaluated time-dependent thermal autocorrelations using the prepared ensembles. The density-imbalance and bond-current correlations of the Bose-Hubbard model and the electronic dipole correlations of the molecular Pauli-Fierz model closely reproduce their exact finite-rank references. For both models, deviations from the full Gibbs dynamics are dominated by rank truncation, with variational preparation errors remaining comparatively small. We further demonstrated that the optimized circuits can be reused to construct approximate thermofield double states without additional variational optimization, enabling the evaluation of thermal out-of-time-ordered correlators in the bosonic Kitaev chain. 

Several challenges remain before implementing the framework on quantum hardware. Practical implementations need to incorporate finite-shot statistics, hardware noise, measurement-aware optimization and a careful assessment of experimental resource costs, building on resource-efficient and hardware-aware adaptive strategies~\cite{Shkolnikov2023,Ramoa2026}. Future work will also investigate the performance and scalability of the approach in larger systems, drawing on developments in scalable adaptive circuit construction~\cite{farrell2024scadapt}.

\section*{Code availability}

The code developed for this work is available on GitHub at: \url{https://github.com/gloriatejegar/DV-CV-TEPID-ADAPT/tree/main}.

\section*{Acknowledgments}
F.~Ringer and G.~Tejedor-Garc\'ia are supported by the DOE, Office of Science, Office of Nuclear Physics, Early Career Program under contract DE-SC0025881 and by the Center for Distributed Quantum Processing at Stony Brook University. M. Ram\^oa, B. Sambasivam, and S. E. Economou are supported by the U.S. Department of Energy, Office of Science, Office of Advanced Scientific Computing Research under Award Number DE-SC0025430. This research used resources of the National Energy Research Scientific Computing Center (NERSC), a DOE Office of Science User Facility using NERSC award NP-ERCAP0037787. The authors would like to thank Stony Brook Research Computing and Cyberinfrastructure, and the Institute for Advanced Computational Science at Stony Brook University, for access to the SeaWulf computing system, made possible by grants from the National Science Foundation (\#1531492 and Major Research Instrumentation award \#2215987), with matching funds from Empire State Development's Division of Science, Technology and Innovation (NYSTAR) program (contract C210148).

\section*{Disclaimer}
This paper was prepared for information purposes and is not a product of HSBC Bank Plc. or its affiliates. Neither HSBC Bank Plc. nor any of its affiliates make any explicit or implied representation or warranty, and none of them accept any liability in connection with this paper, including, but not limited to, the completeness, accuracy, reliability of information contained herein, and the potential legal and compliance effects thereof.

\addtocontents{toc}{\protect\setcounter{tocdepth}{1}}
\appendix
\section[Loading details and resources]{Loading phases, controls, and resource counts}
\label{app:loading-details}

\subsection{Sideband evolution and branch phases}
\label{app:Sideband-evolution-and-branch-phases}

With the phase conventions of Eqs.~\eqref{eq:loading-rsb} and \eqref{eq:loading-bsb}, the two red-sideband pulses in the number-transfer motif give
\begin{equation}
\ket{\downarrow}_s\ket{n_a,n_b}_{ab}\longmapsto -e^{\ii(\phi_a-\phi_b)}\ket{\downarrow}_s\ket{n_a-1,n_b+1}_{ab}.
\label{eq:loading-number-phase}
\end{equation}
The blue-red pair-loading motif produces the same phase factor. Choosing $\phi_b=\phi_a+\pi$ cancels this phase, whereas setting both phases to zero introduces a factor of $-1$ for each completed motif. These phases drop out of the reduced thermal mixture because they multiply complete index branches, but must be tracked when a particular coherent purification is required.

\subsection{Exact flag control of a sideband}
\label{app:Exact-flag-control-of-a-sideband}

The flag-controlled sidebands used in the loading circuits can be decomposed without assuming a native flag-shuttle-qumode interaction. For either $\mathrm{SB}_r(\theta,\phi)\in\{\mathrm{RSB}_r(\theta,\phi),\mathrm{BSB}_r(\theta,\phi)\}$, conjugation by the shuttle Pauli operator reverses the gate amplitude,
\begin{equation}
\hat Z_s\,\mathrm{SB}_r(\theta,\phi)\,\hat Z_s=\mathrm{SB}_r(-\theta,\phi).
\label{eq:loading-sideband-sign}
\end{equation}

With the controlled-Z gate between the flag $f$ and shuttle $s$
\begin{equation}
\mathrm{CZ}_{fs}=\frac{\hat I_f+\hat Z_f}{2}\otimes\hat I_s+\frac{\hat I_f-\hat Z_f}{2}\otimes\hat Z_s,
\end{equation}
the flag-controlled sideband is
\begin{equation}
\hat C_f[\mathrm{SB}_r(\theta,\phi)]=\mathrm{SB}_r(\theta/2,\phi)\,\mathrm{CZ}_{fs}\,\mathrm{SB}_r(-\theta/2,\phi)\,\mathrm{CZ}_{fs}.
\label{eq:loading-controlled-echo}
\end{equation}
When the flag is in $\ket{\downarrow}_f$, the two sidebands cancel. When it is in $\ket{\uparrow}_f$, conjugation by $\hat Z_s$ flips the sign of the second sideband amplitude, so the two operations combine to give $\mathrm{SB}_r(\theta,\phi)$. A negative gate amplitude can equivalently be implemented by shifting the sideband phase by $\pi$.

Before gate cancellations, each flag-controlled sideband requires two ordinary sideband pulses and two $\mathrm{CZ}_{fs}$ gates. The compiled cost may differ depending on hardware connectivity and native interactions. The same construction applies to an encoded electronic sideband when an electronic phase operator reverses its sign, though its multiqubit implementation adds extra gate cost.

\subsection{Comparison logic and loading gate counts}
\label{app:Comparison-logic-and-complete-loading-cost}

The projector $\hat P_k^{(R)}$ onto the index state $\ket{\bm\eta^{(k)}}_R$ of Eq.~\eqref{eq:loading-multiplexer} can be expressed as
\begin{align}
\hat P_k^{(R)}&=\bigotimes_{j=0}^{n_R-1}\hat P_{R_j}(\eta_j^{(k)}), \nonumber\\
\hat P_{R_j}(\downarrow)&=\frac{\hat I_{R_j}+\hat Z_{R_j}}{2}, \qquad \hat P_{R_j}(\uparrow)=\frac{\hat I_{R_j}-\hat Z_{R_j}}{2}.
\label{eq:loading-index-projector}
\end{align}
The comparison circuit $\hat C_k$ is an $n_R$-controlled NOT that flips the flag $f$ when the index register is in $\ket{\bm\eta^{(k)}}_R$. Controls on $\ket{\downarrow}$ are implemented by conjugating the corresponding index qubits with $\hat X$ gates. The flag controls the entire seed operation $\hat V_k$, after which $\hat C_k^\dagger$ resets it to $\ket{\downarrow}_f$, so the comparison is performed once before and once after each nontrivial seed operation.

Let $\mathcal K_*$ denote the retained branches requiring nontrivial seed operations, and let $s_k$ count the sideband gates in the unconditioned loading sequence for branch $k$. The coherent loader requires
\begin{equation}
N_{\rm cSB}=\sum_{k\in\mathcal K_*}s_k, \qquad N_{\rm NOT}=2|\mathcal K_*|,
\label{eq:loading-total-logical}
\end{equation}
where $N_{\rm cSB}$ is the total number of flag-controlled sidebands and $N_{\rm NOT}$ counts the $n_R$-controlled NOT gates before decomposition into elementary gates. Using Eq.~\eqref{eq:loading-controlled-echo}, this requires $2N_{\rm cSB}$ ordinary sideband pulses and an equal number of $\mathrm{CZ}_{fs}$ gates. For unrestricted boson loading, each flag-controlled shuttle flip adds one $\mathrm{CNOT}_{fs}$.

\subsection{An orthogonal qubit-qumode seed set}
\label{app:An-orthogonal-qubit-qumode-seed-set}

A physical qubit $q_0$ and qumode $m_0$ admit four orthonormal reference states,
\begin{gather}
\ket{\downarrow}_{q_0}\ket{0}_{m_0},\quad \ket{\uparrow}_{q_0}\ket{0}_{m_0},\quad \ket{\downarrow}_{q_0}\ket{1}_{m_0},\nonumber\\
a\ket{\uparrow}_{q_0}\ket{1}_{m_0}+b\ket{\downarrow}_{q_0}\ket{2}_{m_0},\qquad |a|^2+|b|^2=1.
\label{eq:loading-four-hybrid-seeds}
\end{gather}
To prepare the fourth state, we perform two unrestricted boson additions, followed by a partial red-sideband  $\mathrm{RSB}_0(\theta,\phi)$ acting on $q_0$, $m_0$. Using the transformation in Eq.~\eqref{eq:loading-hybrid-partial}, we choose
\begin{align}
\theta&=\frac{1}{\sqrt{2}}\arcsin|a|=\frac{1}{\sqrt{2}}\arccos|b|,\nonumber\\
\phi&=\arg a-\arg b+\frac{\pi}{2}.
\label{eq:loading-hybrid-phase-choice}
\end{align}
When either coefficient vanishes, its phase is arbitrary. For $a=b=1/\sqrt{2}$, the gate parameters $\theta=\pi/(4\sqrt{2})$ and $\phi=\pi/2$ prepare the equal positive superposition.

\section[Reference states for the four benchmark models]{Reference states for the four benchmark models}
\label{app:references}

Each rank-$m$ calculation starts from an ordered set of $m$ orthonormal references $\{\ket{c_k}\}_{k=0}^{m-1}$, prepared by the circuits of Sec.~\ref{sec:loading} before applying $\hat U(\bm\vartheta)$ [Eq.~\eqref{eq:ansatz}]. Initial weights are the Boltzmann weights of the diagonal energies $\varepsilon_k^{(0)}=\bra{c_k}\hat H\ket{c_k}$, which are then optimized jointly with $\bm\vartheta$. Fresh starts and continuation share the same reference list and differ only in how $\bm\vartheta$ and the weights are initialized.

\subsection{Bose-Hubbard model}
\label{app:references-bh}

In the fixed-number sector ($N_{\rm tot}=9$, $d=55$), we order Fock products $\ket{n_0,n_1,n_2}$ by decreasing $n_0$ and then decreasing $n_1$. The first nine states ($m=9$) are

\begin{equation}
    \begin{split}
        &\ket{9,0,0},\ \ket{8,1,0},\ \ket{8,0,1},\\
        &\ket{7,2,0},\ \ket{7,1,1},\ \ket{7,0,2},\\
        &\ket{6,3,0},\ \ket{6,2,1},\ \ket{6,1,2}.
    \end{split}
    \label{eq:references-bh-list}
\end{equation}
We use the same ordering for attractive and repulsive interactions. Since hopping is off-diagonal in the Fock basis, the initial energies are $\varepsilon_k^{(0)}=-\frac{U}{2}\sum_{r=0}^{2}n_r^{(k)}(n_r^{(k)}-1)$.

\subsection{Bosonic Kitaev chain with Kerr interactions}
\label{app:references-bkc}

In the even-parity sector ($D=6$, $d=108$), we allocate the Fock references among fixed-number subspaces using an auxiliary noninteracting, number-conserving ring. For this allocation step, we set $\Delta=U=0$ while retaining the physical hopping and chemical potential. The auxiliary single-particle energies are
\begin{equation}
    \varepsilon_q^{\mathrm{aux}}=-\mu_{\mathrm{ch}}-2J\cos q,\qquad q\in\{0,\pm2\pi/3\}.
    \label{eq:references-bkc-auxiliary-dispersion}
\end{equation}
At $\mu_{\mathrm{ch}}/J=-3.5$, they take the values $(3/2,9/2,9/2)J$.

We form the auxiliary many-body levels by summing these single-particle energies over momentum-mode occupations with even total boson number. Levels are ordered by increasing energy, including multiplicities and breaking ties by smaller total boson number. The first seven auxiliary energies, in units of $J$, are $(0,3,6,6,6,9,9)$, with corresponding boson numbers $(0,2,2,2,4,2,2)$.

Each level selects the next unused site Fock state from its fixed-number subspace. Within each subspace, configurations are ordered by increasing $\sum_r n_r^2$, with lexicographic tie-breaking: occupation tuples are compared from left to right, giving priority to the state with the smaller occupation at the first differing site. For the repulsive interactions considered here, this coincides with increasing diagonal energy
\begin{equation}
    \begin{split}
        \varepsilon_k^{(0)}={}&-\mu_{\mathrm{ch}}\sum_r n_r^{(k)}\\
        &-\frac{U}{2}\sum_r n_r^{(k)}\bigl(n_r^{(k)}-1\bigr).
    \end{split}
    \label{eq:references-bkc-diagonal-energy}
\end{equation}
Here, $n_r^{(k)}$ denotes the occupation of site $r$ in the $k$th reference. The auxiliary spectrum determines the number-subspace allocation, whereas $\varepsilon_k^{(0)}$ is evaluated using the physical Hamiltonian.

For $\Delta/J=0.5$ and $\mu_{\mathrm{ch}}/J=-3.5$, the two interaction strengths $U/J=-0.5$ and $U/J=-1.0$ yield identical Fock reference states in the following order:
\begin{equation}
    \begin{split}
        &\ket{0,0,0},\ \ket{0,1,1},\ \ket{1,0,1},\\
        &\ket{1,1,0},\ \ket{1,1,2},\\
        &\ket{0,0,2},\ \ket{0,2,0}.
    \end{split}
    \label{eq:references-bkc-list}
\end{equation}
For both interaction strengths, the rank-$m$ input consists of the first $m$ entries, with $m\in\{3,5,7\}$.

\subsection{Jaynes-Cummings-Hubbard model}
\label{app:references-jch}

In the $Q=3$ sector ($D=4$, $d=38$), we use qubit-qumode product states $\ket{\chi_0\chi_1\chi_2;n_0,n_1,n_2}$ with $\sum_r(n_r+e_r)=3$, where $e_r=0,1$ for $\chi_r=\downarrow,\uparrow$. Hopping and local coupling are off-diagonal, so after subtracting $\omega_c Q$ the diagonal energy is $\varepsilon_k^{(0)}=\delta\sum_r e_r^{(k)}$. We order configurations by increasing diagonal energy and break ties by increasing $\sum_r(n_r^{(k)}+e_r^{(k)})^2$. Table~\ref{tab:references-jch} lists the first nine states at both detunings.

\begin{table}[h]
    \centering
    \begin{tabular}{ccc}
        \hline\hline
        $k$ & $\delta/g=0$ & $\delta/g=2$\\
        \hline
        0 & $\ket{\uparrow\uparrow\uparrow;0,0,0}$ & $\ket{\downarrow\downarrow\downarrow;1,1,1}$\\
        1 & $\ket{\uparrow\uparrow\downarrow;0,0,1}$ & $\ket{\downarrow\downarrow\downarrow;0,1,2}$\\
        2 & $\ket{\uparrow\downarrow\uparrow;0,1,0}$ & $\ket{\downarrow\downarrow\downarrow;0,2,1}$\\
        3 & $\ket{\uparrow\downarrow\downarrow;0,1,1}$ & $\ket{\downarrow\downarrow\downarrow;1,0,2}$\\
        4 & $\ket{\downarrow\uparrow\uparrow;1,0,0}$ & $\ket{\downarrow\downarrow\downarrow;1,2,0}$\\
        5 & $\ket{\downarrow\uparrow\downarrow;1,0,1}$ & $\ket{\downarrow\downarrow\downarrow;2,0,1}$\\
        6 & $\ket{\downarrow\downarrow\uparrow;1,1,0}$ & $\ket{\downarrow\downarrow\downarrow;2,1,0}$\\
        7 & $\ket{\downarrow\downarrow\downarrow;1,1,1}$ & $\ket{\downarrow\downarrow\downarrow;0,0,3}$\\
        8 & $\ket{\downarrow\uparrow\uparrow;0,0,1}$ & $\ket{\downarrow\downarrow\downarrow;0,3,0}$\\
        \hline\hline
    \end{tabular}
    \caption{Ordered reference states for the JCH model at $\delta/g=0$ and $2$. The notation $\ket{\chi_0\chi_1\chi_2;n_0,n_1,n_2}$ specifies the physical qubit states and photon occupations, respectively, with $\chi_r\in\{\downarrow,\uparrow\}$.}
    \label{tab:references-jch}
\end{table}

At resonance ($\delta=0$), all 38 configurations in the fixed-excitation sector have zero diagonal energy. At $\delta/g=2$, the ten configurations with all three qubits in their ground states also have zero diagonal energy. In both cases, all selected references start with uniform weights $\mu_k^{(0)}=1/m$.

\subsection{Pauli-Fierz molecule-cavity model}
\label{app:references-pf}

In the $N^{(q)}_{\rm{tot}}=2$, $S_z=0$ electronic sector with spin-orbital ordering $(g\alpha,g\beta,u\alpha,u\beta)$, we use the spin-adapted basis

\begin{align}
    \ket{\chi_0}_q&=\ket{\uparrow\uparrow\downarrow\downarrow},\nonumber\\
    \ket{\chi_1}_q&=\frac{\ket{\uparrow\downarrow\downarrow\uparrow}-\ket{\downarrow\uparrow\uparrow\downarrow}}{\sqrt{2}},\nonumber\\
    \ket{\chi_2}_q&=\frac{\ket{\uparrow\downarrow\downarrow\uparrow}+\ket{\downarrow\uparrow\uparrow\downarrow}}{\sqrt{2}},\nonumber\\
    \ket{\chi_3}_q&=\ket{\downarrow\downarrow\uparrow\uparrow},
    \label{eq:references-pf-electronic}
\end{align}
where $\ket{\chi_0}_q$, $\ket{\chi_1}_q$, and $\ket{\chi_3}_q$ are singlets, while $\ket{\chi_2}_q$ is the $S_z=0$ triplet component. The electronic inversion parities of the four states, in the order given in Eq.~\eqref{eq:references-pf-electronic}, are $+1,-1,-1,+1$, respectively. The light-matter coupling conserves the product of electronic inversion parity and photon-number parity, $\hat\Pi_{\mathrm{PF}}=(-1)^{\hat N_u+\hat N_{\mathrm{tot}}}$.

Coupled references are products $\ket{c_k}=\ket{\chi^{(k)}}_q\otimes\ket{n^{(k)}}_m$ ordered by increasing uncoupled energy $\mathcal{E}_k={}_q\bra{\chi^{(k)}}\hat H_e\ket{\chi^{(k)}}_q+\omega n^{(k)}$, breaking ties by the electronic ordering in Eq.~\eqref{eq:references-pf-electronic} and then by increasing photon number. At $\omega=1\,E_h$, the first nine states are identical for $D=16$ and $32$ (Table~\ref{tab:references-pf}).

\begin{table}[h]
    \centering
    \begin{tabular}{cccc}
        \hline\hline
        $k$ & $\ket{c_k}$ & $S$ & $\Pi_{\mathrm{PF}}$\\
        \hline
        0 & $\ket{\chi_0}_q\otimes\ket{0}_m$ & 0 & $+1$\\
        1 & $\ket{\chi_2}_q\otimes\ket{0}_m$ & 1 & $-1$\\
        2 & $\ket{\chi_1}_q\otimes\ket{0}_m$ & 0 & $-1$\\
        3 & $\ket{\chi_0}_q\otimes\ket{1}_m$ & 0 & $-1$\\
        4 & $\ket{\chi_3}_q\otimes\ket{0}_m$ & 0 & $+1$\\
        5 & $\ket{\chi_2}_q\otimes\ket{1}_m$ & 1 & $+1$\\
        6 & $\ket{\chi_1}_q\otimes\ket{1}_m$ & 0 & $+1$\\
        7 & $\ket{\chi_0}_q\otimes\ket{2}_m$ & 0 & $+1$\\
        8 & $\ket{\chi_3}_q\otimes\ket{1}_m$ & 0 & $-1$\\
        \hline\hline
    \end{tabular}
    \caption{Ordered reference states for the PF model at $\omega=1\,E_h$, with total electronic spin $S$ and combined parity eigenvalue $\Pi_{\mathrm{PF}}=(-1)^{N_u+N_{\rm tot}}$, where $N_u$ counts electrons in the antibonding orbital and $N_{\rm tot}$ is the photon number.}
    \label{tab:references-pf}
\end{table}

Because the linear dipole coupling has zero expectation value in a photon Fock state, the initial Boltzmann weights use $\varepsilon_k^{(0)}=\mathcal{E}_k+\frac{\lambda^2}{2}{}_q\bra{\chi^{(k)}}\hat d_z^2\ket{\chi^{(k)}}_q$, where $\hat d_z^2$ is the squared projected dipole operator of Appendix~\ref{app:chemistry}. Since the adaptive circuit preserves $N^{(q)}_{\rm tot}$, $S_z$, $S$, and $\Pi_{\mathrm{PF}}$, each reference evolves within its initial $(S,\Pi_{\mathrm{PF}})$ sector, so the number of references chosen in each sector bounds the rank attainable there (for example, the first three states in Table~\ref{tab:references-pf} leave the $(S,\Pi_{\mathrm{PF}})=(1,+1)$ sector unrepresented).

The extended-rank scan of Fig.~\ref{fig:pf_high_rank_thermodynamics} additionally allows discrete reference updates. Between chunks of at most ten ADAPT steps, we hold the shared unitary fixed and evaluate $\langle c|\hat U^\dagger\hat H_{\rm PF}\hat U|c\rangle$ for all 128 spin-adapted electronic-photon product configurations in the $D=32$ sector. We propose the $m$ configurations with the lowest branch energies and their diagonal Boltzmann probabilities. A changed subset is accepted only if its profiled physical free energy decreases by more than $10^{-12}E_h$, after which the circuit and weights are jointly reoptimized. Incumbent configurations are preferred at tied energies. This selection uses branch-energy expectation values rather than exact eigenvectors, and can change the number of references assigned to each $(S,\Pi_{\mathrm{PF}})$ sector. The two main cutoff scans retain the fixed references described above.

\section[Molecular Hamiltonian]{Molecular integrals and qubit-qumode Hamiltonian}
\label{app:chemistry}

\subsection{Finite-basis conventions}

The molecular benchmark uses the bonding and antibonding spatial orbitals $g$ and $u$, introduced in Sec. \ref{sec:Registers-and-notation}. Their phases are fixed by choosing a positive coefficient on the atomic orbital centered on the hydrogen nucleus at negative $z$. For this benchmark, we employ the Jordan-Wigner transformation, ordering the four spin orbitals $(g\alpha,g\beta,u\alpha,u\beta)$ by $r=0,1,2,3$, respectively. Each qubit $q_r$ represents a spin-orbital occupation, with $\ket{\downarrow}_r$ and $\ket{\uparrow}_r$ corresponding to empty and occupied spin orbitals. In this convention,
\begin{equation}
\hat c_r^\dagger=\left(\prod_{k<r}\hat Z_k\right)\hat\sigma_{r}^{+},\qquad
\hat c_r=\left(\prod_{k<r}\hat Z_k\right)\hat\sigma_{r}^{-}.
\label{jw_encoding}
\end{equation}
The Pauli-$Z$ strings enforce the correct fermionic anticommutation relations, and the occupation operator is $\hat c_r^\dagger\hat c_r=(\hat I_r-\hat Z_r)/2$.

In atomic units, the electronic Hamiltonian is
\begin{align}
\hat H_e={}&E_{\rm nuc}+\sum_{pq\sigma}h_{pq}\hat c_{p\sigma}^\dagger\hat c_{q\sigma}\nonumber\\
&+\frac12\sum_{pqrs\sigma\tau}(pq|rs)\hat c_{p\sigma}^\dagger\hat c_{r\tau}^\dagger\hat c_{s\tau}\hat c_{q\sigma}.
\label{eq:electronicsecondquantized}
\end{align}
Here, $E_{\rm nuc}$ is the nuclear repulsion energy, $p,q,r,s\in\{g,u\}$ label the bonding and antibonding spatial orbitals, and $\sigma,\tau\in\{\alpha,\beta\}$ denote the electron spin projections. 
The coefficients $h_{pq}$ and $(pq|rs)$ are the one- and two-electron integrals, respectively. At the equilibrium bond length $R=0.74\,\text{\AA}$, the independent coefficients, in Hartree units, are
\begin{align}
E_{\rm nuc}&\simeq0.72,\nonumber\\
h&\simeq\begin{pmatrix}-1.25&0\\0&-0.48\end{pmatrix},\nonumber\\
(gg|gg)&\simeq0.67,\nonumber\\
(uu|uu)&\simeq0.70,\nonumber\\
(gg|uu)&\simeq0.66,\nonumber\\
(gu|gu)&\simeq0.18.
\label{eq:integrals}
\end{align}
The remaining nonzero integrals follow from permutation symmetries, while those with an odd number of $u$ indices vanish by inversion symmetry. The electronic dipole integrals along the cavity polarization are
\begin{equation}
d^z_{pq}=-\langle p|\hat z|q\rangle\simeq
\begin{pmatrix}
0&0.93\\
0.93&0
\end{pmatrix}.
\label{eq:dipoleintegrals}
\end{equation}
For the centered molecular geometry, the nuclear dipole vanishes. Because $g$ and $u$ have opposite inversion parities and $\hat z$ is odd under inversion, only the off-diagonal elements survive.

\subsection{Explicit Pauli expansion}

Using the Jordan-Wigner encoding defined in Eq.~(\ref{jw_encoding}), the electronic Hamiltonian and finite-basis dipole square read
\begin{equation}
\hat H_e=\sum_{\boldsymbol\nu} h_{\boldsymbol\nu}\hat\sigma_{\boldsymbol\nu},\qquad \hat d_z^2=\sum_{\boldsymbol\nu} s_{\boldsymbol\nu}\hat\sigma_{\boldsymbol\nu},
\end{equation}
where $\hat\sigma_{\boldsymbol\nu}$ denotes a four-qubit Pauli string. Table~\ref{tab:paulicoefficients} lists the Pauli coefficients of the electronic Hamiltonian and finite-basis dipole square.

\begin{table}[b]
\centering
\begin{tabular}{crr}
\hline\hline
$\boldsymbol\nu$ & $h_{\boldsymbol\nu}$ & $s_{\boldsymbol\nu}$\\
\hline
$\mathrm{IIII}$ & $-0.10$ & $+0.87$\\
$\mathrm{IIIZ}$ & $-0.22$ & 0\\
$\mathrm{IIZI}$ & $-0.22$ & 0\\
$\mathrm{IIZZ}$ & $+0.17$ & 0\\
$\mathrm{IZII}$ & $+0.17$ & 0\\
$\mathrm{IZIZ}$ & $+0.12$ & $-0.43$\\
$\mathrm{IZZI}$ & $+0.17$ & 0\\
$\mathrm{XXYY}$ & $-0.05$ & $-0.43$\\
$\mathrm{XYYX}$ & $+0.05$ & $+0.43$\\
$\mathrm{YXXY}$ & $+0.05$ & $+0.43$\\
$\mathrm{YYXX}$ & $-0.05$ & $-0.43$\\
$\mathrm{ZIII}$ & $+0.17$ & 0\\
$\mathrm{ZIIZ}$ & $+0.17$ & 0\\
$\mathrm{ZIZI}$ & $+0.12$ & $-0.43$\\
$\mathrm{ZZII}$ & $+0.17$ & 0\\
\hline\hline
\end{tabular}
\caption{Pauli coefficients of the electronic Hamiltonian $\hat H_e$ and finite-basis dipole square $\hat d_z^2$. The coefficients $h_{\boldsymbol\nu}$ and $s_{\boldsymbol\nu}$ are given in $E_h$ and $(ea_0)^2$, respectively.}
\label{tab:paulicoefficients}
\end{table}

The electronic dipole operator has the Pauli expansion
\begin{equation}
\hat d_z=d_0\bigl(\hat\sigma_{\mathrm{IXZX}}+\hat\sigma_{\mathrm{IYZY}}+\hat\sigma_{\mathrm{XZXI}}+\hat\sigma_{\mathrm{YZYI}}\bigr),
\label{eq:paulidipole}
\end{equation}
where $d_0\simeq0.47$. The Pauli-Fierz Hamiltonian of Eq.~\eqref{eq:pf} can then be written as
\begin{align}
\hat H_{\rm PF}={}&\sum_{\boldsymbol\nu}\left(h_{\boldsymbol\nu}+\frac{\lambda^2}{2}s_{\boldsymbol\nu}\right)\hat\sigma_{\boldsymbol\nu}\otimes\hat I_m+\hat I_q^{\otimes4}\otimes\omega\hat a^\dagger\hat a\nonumber\\
&-\lambda\sqrt{\frac{\omega}{2}}\,\hat d_z\otimes(\hat a+\hat a^\dagger).
\label{eq:fullpaulihamiltonian}
\end{align}
Here, $\hat I_m$ and $\hat I_q^{\otimes4}$ are the identities on the cavity mode and on the four-qubit electronic register. The benchmark uses $\lambda=0.25$ and $\omega=1\,E_h$.
\begin{figure*}[!t]
\centering
\includegraphics[width=\textwidth]{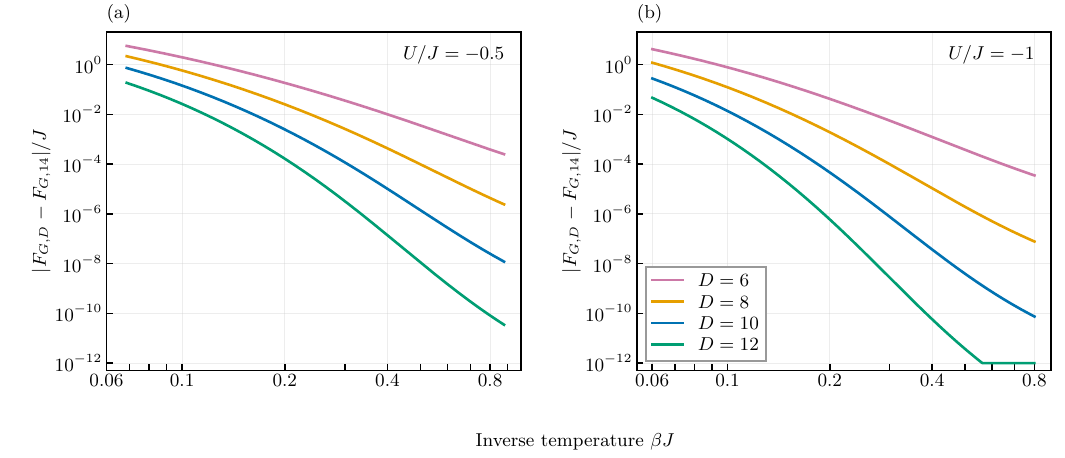}
\caption{Bosonic cutoff dependence of the exact Gibbs free energy for the three-site BKC+Kerr model with periodic boundary conditions, $\Delta/J=0.5$, $\mu_{\mathrm{ch}}/J=-3.5$, and even boson-number parity. Panels (a) and (b) correspond to $U/J=-0.5$ and $-1.0$, respectively. Curves show $|F_{\mathrm G,D}-F_{\mathrm G,14}|/J$ for $D=6,8,10,12$, using $D_{\mathrm{ref}}=14$ as the reference cutoff. Differences below $10^{-12}J$ are displayed at the plotting floor.}
\label{fig:bkc-cutoff-convergence}
\end{figure*}

\begin{figure}[!h]
\centering
\includegraphics[width=\columnwidth]{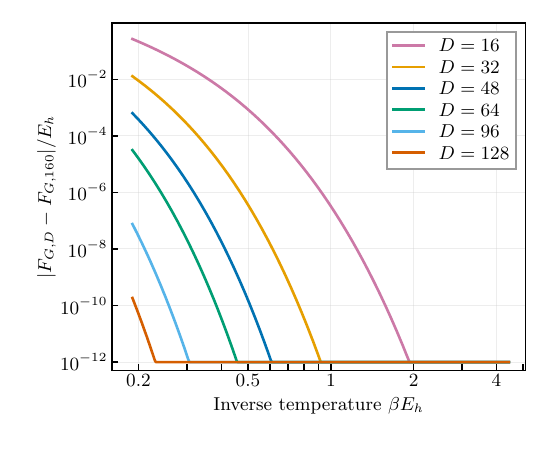}
\caption{Photon-cutoff dependence of the exact Gibbs free energy for the molecular PF model of H$_2$/STO-3G at $R=0.74$~\AA, $\lambda=0.25$, and $\omega=1E_h$. The calculation includes the complete $N^{(q)}_{\rm{tot}}=2$, $S_z=0$ sector, retaining both combined-parity sectors. Curves show $|F_{\mathrm G,D}-F_{\mathrm G,160}|/E_h$ for $D=16,32,48,64,96,128$, using $D_{\mathrm{ref}}=160$ as the reference cutoff. Differences below $10^{-12}E_h$ are displayed at the plotting floor.}
\label{fig:pf-cutoff-convergence}
\end{figure}

\section[Cutoff and resource checks]{Cutoff checks and compiled qubit-qumode resources}
\label{app:cutoffs}

\subsection{Bosonic and photonic cutoff convergence}
\label{app:cutoff-convergence}

The BH and JCH cutoffs span their complete fixed-number and fixed-excitation sectors, respectively, whereas BKC+Kerr and PF require finite bosonic cutoffs. To isolate cutoff effects, we compare the exact Gibbs free energy $F_{\mathrm G,D}$ at several cutoffs $D$ against a larger reference cutoff $D_{\mathrm{ref}}$ within the same benchmark symmetry sectors.

For the BKC+Kerr model, Fig.~\ref{fig:bkc-cutoff-convergence} shows  $|F_{\mathrm G,D}-F_{\mathrm G,14}|/J$ for both interaction strengths. The differences decrease systematically with increasing $D$ and $\beta$, and converge faster for $U/J=-1.0$ because stronger repulsion suppresses high occupations. At the lowest temperatures shown, the $D=6$ differences are of order $10^{-4}J$ ($U/J=-0.5$) and $10^{-5}J$ ($U/J=-1.0$), dropping by several orders of magnitude at larger $D$. At higher temperatures, cutoff dependence remains appreciable for $D=6$.

For the molecular PF model, Fig.~\ref{fig:pf-cutoff-convergence} compares $F_{\mathrm G,D}$ against $D_{\mathrm{ref}}=160$. Differences remain appreciable at high temperatures for $D=16$ and $32$, but drop rapidly upon cooling. Differences below $10^{-12}E_h$ are displayed at that plotting floor; the saved cold-endpoint differences are of order $10^{-15}E_h$. At $D=32$, the differences fall below the display threshold before the inverse temperatures $\beta E_h\simeq2.4$ and $4.4$ used for the dipole autocorrelations in Sec.~\ref{sec:molecule_correlations}, consistent with the separate $D=32$ versus $64$ correlation check reported there.

\begin{table}[b]
\centering
\begin{tabular}{lc}
\hline\hline
Pool operation & $N_g$ \\
\hline
Electronic double excitation ($X$) $\mathrm{DE}_X$ & 1 \\
Electronic double excitation ($Y$) $\mathrm{DE}_Y$ & 1 \\
Mode phase rotation $\mathrm{R}$ & 1 \\
Kerr gate $\mathrm{K}$ & 1 \\
Fixed-phase squeezing $\mathrm{S}(\theta,0)$ & 1 \\
Electronic orbital-population phase $\mathrm{R}_u$ & 2 \\
Transition-conditioned displacement ($X$) $\mathrm{CD}_T^X$ & 8 \\
Transition-conditioned displacement ($Y$) $\mathrm{CD}_T^Y$ & 14 \\
\hline\hline
\end{tabular}
\caption{Native cost per application of a molecular pool operation.}
\label{tab:molecular_gate_costs}
\end{table}

\subsection{Native gate counts for the molecular circuit}
\label{app:resources}

In this subsection, we count each fermionic Givens or double-excitation rotation, single-qubit $Z$ rotation, qumode displacement, phase rotation, squeezing or Kerr gate, and $Z$-conditioned displacement $\mathrm{CD}_Z$ as one native gate. Table~\ref{tab:molecular_gate_costs} lists the resulting costs per molecular pool operation, where all but $\mathrm{R}_u$, $\mathrm{CD}_T^X$, and $\mathrm{CD}_T^Y$ are native gates.

Up to a global phase, $\mathrm{R}_u(\theta)=e^{-\ii\theta\hat N_u}$ requires one single-qubit $Z$ rotation for each of the two antibonding spin orbitals. For the displacement $\mathrm{CD}_T^X$, four fermionic Givens rotations diagonalize the electronic transition operator and restore the original basis, while four $\mathrm{CD}_Z$ gates apply the displacement in the diagonal basis, giving $N_g[\mathrm{CD}_T^X]=4+4=8$. The chosen implementation of $\mathrm{CD}_T^Y$ adds four single-qubit $Z$ rotations and two qumode phase rotations, giving $N_g[\mathrm{CD}_T^Y]=8+4+2=14$.

Thus, the structured rescue block applies
\begin{equation}
\mathrm{CD}_T^X
\rightarrow \mathrm{DE}_Y
\rightarrow \mathrm{CD}_T^Y
\rightarrow \mathrm{R}
\rightarrow \mathrm{R}_u
\rightarrow \mathrm{S}(\theta,0),
\end{equation}
contributing $8+1+14+1+2+1=27$ native gates whenever it is retained in the circuit.

\vfill
\bibliography{references}

@misc{Araz:2026spn,
  author = {Araz, Jack Y. and Forshaw, Jeffrey and Jenkinson, Ross},
  title = {{Quantum simulation of real-time Yukawa dynamics with qubits and qumodes}},
  year = {2026},
  url = {https://arxiv.org/abs/2611.00201},
  eprint = {2611.00201},
  archivePrefix = {arXiv},
  primaryClass = {quant-ph}
}

@article{Shen:2017txh,
  author = {Shen, Yangchao and Lu, Yao and Zhang, Kuan and Zhang, Junhua and Zhang, Shuaining and
            others},
  title = {{Quantum optical emulation of molecular vibronic spectroscopy using a trapped-ion
           device}},
  journal = {Chem. Sci.},
  volume = {9},
  number = {4},
  pages = {836-840},
  year = {2018},
  doi = {10.1039/c7sc04602b},
  eprint = {1702.04859},
  archivePrefix = {arXiv},
  primaryClass = {quant-ph}
}

@article{Dutta:2024cso,
  author = {Dutta, Rishab and Cabral, Delmar G. A. and Lyu, Ningyi and Vu, Nam P. and Wang, Yuchen
            and others},
  title = {{Simulating chemistry on bosonic quantum devices}},
  journal = {J. Chem. Theory Comput.},
  volume = {20},
  number = {15},
  pages = {6426-6441},
  year = {2024},
  doi = {10.1021/acs.jctc.4c00544},
  eprint = {2404.10214},
  archivePrefix = {arXiv},
  primaryClass = {quant-ph}
}

@article{Kang:2023xfb,
  author = {Kang, Mingyu and Nuomin, Hanggai and Chowdhury, Sutirtha N. and Yuly, Jonathon L. and
            Sun, Ke and others},
  title = {{Seeking a quantum advantage with trapped-ion quantum simulations of condensed-phase
           chemical dynamics}},
  journal = {Nat. Rev. Chem.},
  volume = {8},
  number = {5},
  pages = {340-358},
  year = {2024},
  doi = {10.1038/s41570-024-00595-1},
  eprint = {2305.03156},
  archivePrefix = {arXiv},
  primaryClass = {quant-ph}
}

@article{Yung:2013ijb,
  author = {Yung, M.-H. and Casanova, J. and Mezzacapo, A. and McClean, J. and Lamata, L. and
            others},
  title = {{From transistor to trapped-ion computers for quantum chemistry}},
  journal = {Sci. Rep.},
  volume = {4},
  number = {1},
  pages = {3589},
  year = {2014},
  doi = {10.1038/srep03589},
  eprint = {1307.4326},
  archivePrefix = {arXiv},
  primaryClass = {quant-ph}
}

@misc{Athanasakos:2026vcx,
  author = {Athanasakos, Dimitrios and Hechenberger, Florian and Rainaldi, Tommaso and Ringer, Felix
            and Siopsis, George},
  title = {{Qubit-qumode simulation of molecular torsion in photoisomerization}},
  year = {2026},
  url = {https://arxiv.org/abs/2611.23408},
  eprint = {2611.23408},
  archivePrefix = {arXiv},
  primaryClass = {quant-ph}
}

@article{Navickas:2024pmm,
  author = {Navickas, Tomas and MacDonell, Ryan J. and Valahu, Christophe H. and Olaya-Agudelo,
            Vanessa C. and Scuccimarra, Frank and others},
  title = {{Experimental quantum simulation of chemical dynamics}},
  journal = {J. Am. Chem. Soc.},
  volume = {147},
  number = {27},
  pages = {23566-23573},
  year = {2025},
  doi = {10.1021/jacs.5c03336},
  eprint = {2409.04044},
  archivePrefix = {arXiv},
  primaryClass = {quant-ph}
}

@article{Valahu:2022kfg,
  author = {Valahu, Christophe H. and Olaya-Agudelo, V. C. and MacDonell, R. J. and Navickas, T. and
            Rao, A. D. and others},
  title = {{Direct observation of geometric-phase interference in dynamics around a conical
           intersection}},
  journal = {Nat. Chem.},
  volume = {15},
  number = {11},
  pages = {1503-1508},
  year = {2023},
  doi = {10.1038/s41557-023-01300-3},
  eprint = {2211.07320},
  archivePrefix = {arXiv},
  primaryClass = {quant-ph}
}

@article{MacDonell:2021xwm,
  author = {MacDonell, Ryan J. and Dickerson, Claire E. and Birch, Clare J. T. and Kumar, Alok and
            Edmunds, Claire L. and others},
  title = {{Analog quantum simulation of chemical dynamics}},
  journal = {Chem. Sci.},
  volume = {12},
  number = {28},
  pages = {9794-9805},
  year = {2021},
  doi = {10.1039/D1SC02142G},
  eprint = {2012.01852},
  archivePrefix = {arXiv},
  primaryClass = {quant-ph}
}

@misc{Taher:2026bqn,
  author = {Taher, Jaber I. and Asaduzzaman, Muhammad and Svedberg, Isaac and Kemper, Alexander F.},
  title = {{Open collective light-matter and phonon interactions on hybrid CV-DV quantum simulator}},
  year = {2026},
  url = {https://arxiv.org/abs/2612.27389},
  eprint = {2612.27389},
  archivePrefix = {arXiv},
  primaryClass = {quant-ph}
}

@misc{Wang:2026kcu,
  author = {Wang, Qingfeng and Yale, Christopher G. and Tortorici, Edward C. and McFarland, Brian K.
            and Lobser, Daniel and others},
  title = {{Quantum simulation of the static Yukawa model via effective particles on a trapped-ion
           quantum simulator}},
  year = {2026},
  url = {https://arxiv.org/abs/2610.28453},
  eprint = {2610.28453},
  archivePrefix = {arXiv},
  primaryClass = {quant-ph}
}

@misc{Abel:2026gao,
  author = {Abel, Steven and Spannowsky, Michael and Williams, Simon},
  title = {{Fermion scattering on quantum computers}},
  year = {2026},
  url = {https://arxiv.org/abs/2610.32882},
  eprint = {2610.32882},
  archivePrefix = {arXiv},
  primaryClass = {quant-ph},
  reportNumber = {IPPP/26/80}
}

@misc{Bharadwaj:2026byz,
  author = {Bharadwaj, Sriram and Luo, Di and Zhou, Leo},
  title = {{CV-QAOA: Efficient low-depth quantum optimization of continuous variables}},
  year = {2026},
  url = {https://arxiv.org/abs/2610.06815},
  eprint = {2610.06815},
  archivePrefix = {arXiv},
  primaryClass = {quant-ph}
}

@article{kaufman2012motion,
  author = {Kaufman, A. M. and Lester, B. J. and Regal, C. A.},
  title = {Cooling a Single Atom in an Optical Tweezer to Its Quantum Ground State},
  journal = {Phys. Rev. X},
  volume = {2},
  number = {4},
  pages = {041014},
  year = {2012},
  doi = {10.1103/PhysRevX.2.041014},
  url = {https://doi.org/10.1103/PhysRevX.2.041014},
  eprint = {1209.2087},
  archivePrefix = {arXiv},
  primaryClass = {physics.atom-ph}
}

@article{shaw2025motion,
  author = {Shaw, Adam L. and Scholl, Pascal and Finkelstein, Ran and Tsai, Richard Bing-Shiun and
            Choi, Joonhee and others},
  title = {Erasure cooling, control, and hyperentanglement of motion in optical tweezers},
  journal = {Science},
  volume = {388},
  number = {6749},
  pages = {845-849},
  year = {2025},
  doi = {10.1126/science.adn2618},
  url = {https://doi.org/10.1126/science.adn2618},
  eprint = {2311.15580},
  archivePrefix = {arXiv},
  primaryClass = {quant-ph}
}

@article{yordanov2021qeb,
  author = {Yordanov, Yordan S. and Armaos, V. and Barnes, Crispin H. W. and Arvidsson-Shukur, David
            R. M.},
  title = {Qubit-excitation-based adaptive variational quantum eigensolver},
  journal = {Commun. Phys.},
  volume = {4},
  number = {1},
  pages = {228},
  year = {2021},
  doi = {10.1038/s42005-021-00730-0},
  url = {https://doi.org/10.1038/s42005-021-00730-0},
  eprint = {2011.10540},
  archivePrefix = {arXiv},
  primaryClass = {quant-ph}
}

@article{zhang2021adaptx,
  author = {Zhang, Feng and Gomes, Niladri and Yao, Yongxin and Orth, Peter P. and Iadecola, Thomas},
  title = {Adaptive variational quantum eigensolvers for highly excited states},
  journal = {Phys. Rev. B},
  volume = {104},
  number = {7},
  pages = {075159},
  year = {2021},
  doi = {10.1103/PhysRevB.104.075159},
  url = {https://doi.org/10.1103/PhysRevB.104.075159},
  eprint = {2104.12636},
  archivePrefix = {arXiv},
  primaryClass = {quant-ph}
}

@article{huh2017thermal,
  author = {Huh, Joonsuk and Yung, Man-Hong},
  title = {Vibronic Boson Sampling: Generalized {Gaussian} Boson Sampling for Molecular Vibronic
           Spectra at Finite Temperature},
  journal = {Sci. Rep.},
  volume = {7},
  number = {1},
  pages = {7462},
  year = {2017},
  doi = {10.1038/s41598-017-07770-z},
  url = {https://doi.org/10.1038/s41598-017-07770-z}
}

@article{bangar2025cvqbm,
  author = {Bangar, Shikha and Sunny, Leanto and Yeter-Aydeniz, K{\"{u}}bra and Siopsis, George},
  title = {Continuous-variable quantum {Boltzmann} machine},
  journal = {Quantum Mach. Intell.},
  volume = {7},
  number = {1},
  pages = {33},
  year = {2025},
  doi = {10.1007/s42484-025-00259-3},
  url = {https://doi.org/10.1007/s42484-025-00259-3},
  eprint = {2405.06580},
  archivePrefix = {arXiv},
  primaryClass = {quant-ph}
}

@article{zhang2021cvthermal,
  author = {Zhang, Dan-Bo and Zhang, Guo-Qing and Xue, Zheng-Yuan and Zhu, Shi-Liang and Wang, Z.
            D.},
  title = {Continuous-Variable Assisted Thermal Quantum Simulation},
  journal = {Phys. Rev. Lett.},
  volume = {127},
  number = {2},
  pages = {020502},
  year = {2021},
  doi = {10.1103/PhysRevLett.127.020502},
  url = {https://doi.org/10.1103/PhysRevLett.127.020502},
  eprint = {2006.00471},
  archivePrefix = {arXiv},
  primaryClass = {quant-ph}
}

@article{than2025thermalqcd,
  author = {Than, Anton T. and Atas, Yasar Y. and Chakraborty, Abhijit and Zhang, Jinglei and Diaz,
            Matthew T. and others},
  title = {The phase diagram of quantum chromodynamics in one dimension on a quantum computer},
  journal = {Nat. Commun.},
  volume = {16},
  number = {1},
  pages = {10288},
  year = {2025},
  doi = {10.1038/s41467-025-65198-w},
  url = {https://doi.org/10.1038/s41467-025-65198-w},
  eprint = {2501.00579},
  archivePrefix = {arXiv},
  primaryClass = {quant-ph}
}

@misc{becker2026bosethermal,
  author = {Becker, Simon and Rouz{\'{e}}, Cambyse and Salzmann, Robert},
  title = {Simulating Thermal Properties of {Bose-Hubbard} Models on a Quantum Computer},
  year = {2026},
  url = {https://arxiv.org/abs/2604.06077},
  eprint = {2604.06077},
  archivePrefix = {arXiv},
  primaryClass = {quant-ph}
}

@article{adapt2019,
  author = {Grimsley, Harper R. and Economou, Sophia E. and Barnes, Edwin and Mayhall, Nicholas J.},
  title = {An adaptive variational algorithm for exact molecular simulations on a quantum computer},
  journal = {Nat. Commun.},
  volume = {10},
  number = {1},
  pages = {3007},
  year = {2019},
  doi = {10.1038/s41467-019-10988-2},
  url = {https://doi.org/10.1038/s41467-019-10988-2},
  eprint = {1812.11173},
  archivePrefix = {arXiv},
  primaryClass = {quant-ph}
}

@misc{tepid2025,
  author = {Sambasivam, Bharath and Sherbert, Kyle and Shirali, Karunya and Mayhall, Nicholas J. and
            Harrow, Aram W. and others},
  title = {{TEPID-ADAPT}: Adaptive variational method for simultaneous preparation of
           low-temperature {Gibbs} and low-lying eigenstates},
  year = {2025},
  url = {https://arxiv.org/abs/2503.14490},
  eprint = {2503.14490},
  archivePrefix = {arXiv},
  primaryClass = {quant-ph}
}

@article{cvadapt2026,
  author = {Athanasakos, Dimitrios and Tejedor-Garc{\'{i}}a, Gloria and Araz, Jack Y. and
            Ram{\^{o}}a, Mafalda and Sambasivam, Bharath and others},
  title = {Continuous-variable {ADAPT-VQE}},
  journal = {Quantum Sci. Technol.},
  volume = {11},
  number = {4},
  pages = {0450f5},
  year = {2026},
  doi = {10.1088/2058-9565/aec3d1},
  eprint = {2606.05297},
  archivePrefix = {arXiv},
  primaryClass = {quant-ph}
}

@misc{verdon2019,
  author = {Verdon, Guillaume and Marks, Jacob and Nanda, Sasha and Leichenauer, Stefan and Hidary,
            Jack},
  title = {Quantum {Hamiltonian}-Based Models and the Variational Quantum Thermalizer Algorithm},
  year = {2019},
  url = {https://arxiv.org/abs/1910.02071},
  eprint = {1910.02071},
  archivePrefix = {arXiv},
  primaryClass = {quant-ph}
}

@article{wuhsieh2019,
  author = {Wu, Jingxiang and Hsieh, Timothy H.},
  title = {Variational Thermal Quantum Simulation via Thermofield Double States},
  journal = {Phys. Rev. Lett.},
  volume = {123},
  number = {22},
  pages = {220502},
  year = {2019},
  doi = {10.1103/PhysRevLett.123.220502},
  url = {https://doi.org/10.1103/PhysRevLett.123.220502},
  eprint = {1811.11756},
  archivePrefix = {arXiv},
  primaryClass = {cond-mat.str-el}
}

@article{motta2020,
  author = {Motta, Mario and Sun, Chong and Tan, Adrian T. K. and O'Rourke, Matthew J. and Ye, Erika
            and others},
  title = {Determining eigenstates and thermal states on a quantum computer using quantum imaginary
           time evolution},
  journal = {Nat. Phys.},
  volume = {16},
  number = {2},
  pages = {205-210},
  year = {2020},
  doi = {10.1038/s41567-019-0704-4},
  url = {https://doi.org/10.1038/s41567-019-0704-4},
  eprint = {1901.07653},
  archivePrefix = {arXiv},
  primaryClass = {quant-ph}
}

@article{poulin2009,
  author = {Poulin, David and Wocjan, Pawel},
  title = {Sampling from the Thermal Quantum {Gibbs} State and Evaluating Partition Functions with a
           Quantum Computer},
  journal = {Phys. Rev. Lett.},
  volume = {103},
  number = {22},
  pages = {220502},
  year = {2009},
  doi = {10.1103/PhysRevLett.103.220502},
  url = {https://doi.org/10.1103/PhysRevLett.103.220502},
  eprint = {0905.2199},
  archivePrefix = {arXiv},
  primaryClass = {quant-ph}
}

@article{temme2011,
  author = {Temme, K. and Osborne, T. J. and Vollbrecht, K. G. and Poulin, D. and Verstraete, F.},
  title = {Quantum {Metropolis} sampling},
  journal = {Nature},
  volume = {471},
  number = {7336},
  pages = {87-90},
  year = {2011},
  doi = {10.1038/nature09770},
  url = {https://doi.org/10.1038/nature09770},
  eprint = {0911.3635},
  archivePrefix = {arXiv},
  primaryClass = {quant-ph}
}

@article{braunstein2005,
  author = {Braunstein, Samuel L. and van Loock, Peter},
  title = {Quantum information with continuous variables},
  journal = {Rev. Mod. Phys.},
  volume = {77},
  number = {2},
  pages = {513-577},
  year = {2005},
  doi = {10.1103/RevModPhys.77.513},
  url = {https://doi.org/10.1103/RevModPhys.77.513},
  eprint = {quant-ph/0410100},
  archivePrefix = {arXiv}
}

@article{weedbrook2012,
  author = {Weedbrook, Christian and Pirandola, Stefano and Garc{\'{i}}a-Patr{\'{o}}n, Ra{\'{u}}l
            and Cerf, Nicolas J. and Ralph, Timothy C. and others},
  title = {{Gaussian} quantum information},
  journal = {Rev. Mod. Phys.},
  volume = {84},
  number = {2},
  pages = {621-669},
  year = {2012},
  doi = {10.1103/RevModPhys.84.621},
  url = {https://doi.org/10.1103/RevModPhys.84.621},
  eprint = {1110.3234},
  archivePrefix = {arXiv},
  primaryClass = {quant-ph}
}

@article{lloyd1999,
  author = {Lloyd, Seth and Braunstein, Samuel L.},
  title = {Quantum Computation over Continuous Variables},
  journal = {Phys. Rev. Lett.},
  volume = {82},
  number = {8},
  pages = {1784-1787},
  year = {1999},
  doi = {10.1103/PhysRevLett.82.1784},
  url = {https://doi.org/10.1103/PhysRevLett.82.1784},
  eprint = {quant-ph/9810082},
  archivePrefix = {arXiv}
}

@article{araz2025,
  author = {Araz, Jack Y. and Grau, Matt and Montgomery, Jake and Ringer, Felix},
  title = {Hybrid quantum simulations with qubits and qumodes on trapped-ion platforms},
  journal = {Phys. Rev. A},
  volume = {112},
  number = {1},
  pages = {012620},
  year = {2025},
  doi = {10.1103/kbv4-jj51},
  url = {https://doi.org/10.1103/kbv4-jj51},
  eprint = {2410.07346},
  archivePrefix = {arXiv},
  primaryClass = {quant-ph}
}

@article{sutherland2021,
  author = {Sutherland, R. T. and Srinivas, R.},
  title = {Universal hybrid quantum computing in trapped ions},
  journal = {Phys. Rev. A},
  volume = {104},
  number = {3},
  pages = {032609},
  year = {2021},
  doi = {10.1103/PhysRevA.104.032609},
  url = {https://doi.org/10.1103/PhysRevA.104.032609},
  eprint = {2105.05768},
  archivePrefix = {arXiv},
  primaryClass = {quant-ph}
}

@article{law1996,
  author = {Law, C. K. and Eberly, J. H.},
  title = {Arbitrary Control of a Quantum Electromagnetic Field},
  journal = {Phys. Rev. Lett.},
  volume = {76},
  number = {7},
  pages = {1055-1058},
  year = {1996},
  doi = {10.1103/PhysRevLett.76.1055},
  url = {https://doi.org/10.1103/PhysRevLett.76.1055}
}

@article{leibfried2003,
  author = {Leibfried, D. and Blatt, R. and Monroe, C. and Wineland, D.},
  title = {Quantum dynamics of single trapped ions},
  journal = {Rev. Mod. Phys.},
  volume = {75},
  number = {1},
  pages = {281-324},
  year = {2003},
  doi = {10.1103/RevModPhys.75.281},
  url = {https://doi.org/10.1103/RevModPhys.75.281}
}

@article{mcdonald2018,
  author = {McDonald, A. and Pereg-Barnea, T. and Clerk, A. A.},
  title = {Phase-Dependent Chiral Transport and Effective Non-{Hermitian} Dynamics in a Bosonic
           {Kitaev-Majorana} Chain},
  journal = {Phys. Rev. X},
  volume = {8},
  number = {4},
  pages = {041031},
  year = {2018},
  doi = {10.1103/PhysRevX.8.041031},
  url = {https://doi.org/10.1103/PhysRevX.8.041031},
  eprint = {1805.12557},
  archivePrefix = {arXiv},
  primaryClass = {cond-mat.mes-hall}
}

@article{busnaina2024,
  author = {Busnaina, Jamal H. and Shi, Zheng and McDonald, Alexander and Dubyna, Dmytro and
            Nsanzineza, Ibrahim and others},
  title = {Quantum simulation of the bosonic {Kitaev} chain},
  journal = {Nat. Commun.},
  volume = {15},
  number = {1},
  pages = {3065},
  year = {2024},
  doi = {10.1038/s41467-024-47186-8},
  url = {https://doi.org/10.1038/s41467-024-47186-8},
  eprint = {2309.06178},
  archivePrefix = {arXiv},
  primaryClass = {quant-ph}
}

@article{wang2022,
  author = {Wang, Ya-Nan and You, Wen-Long and Sun, Gaoyong},
  title = {Quantum criticality in interacting bosonic {Kitaev-Hubbard} models},
  journal = {Phys. Rev. A},
  volume = {106},
  number = {5},
  pages = {053315},
  year = {2022},
  doi = {10.1103/PhysRevA.106.053315},
  url = {https://doi.org/10.1103/PhysRevA.106.053315},
  eprint = {2206.11827},
  archivePrefix = {arXiv},
  primaryClass = {cond-mat.quant-gas}
}

@article{jaynes1963,
  author = {Jaynes, E. T. and Cummings, F. W.},
  title = {Comparison of quantum and semiclassical radiation theories with application to the beam
           maser},
  journal = {Proc. IEEE},
  volume = {51},
  number = {1},
  pages = {89-109},
  year = {1963},
  doi = {10.1109/PROC.1963.1664},
  url = {https://doi.org/10.1109/PROC.1963.1664}
}

@article{shore1993,
  author = {Shore, Bruce W. and Knight, Peter L.},
  title = {The {Jaynes-Cummings} Model},
  journal = {J. Mod. Opt.},
  volume = {40},
  number = {7},
  pages = {1195-1238},
  year = {1993},
  doi = {10.1080/09500349314551321},
  url = {https://doi.org/10.1080/09500349314551321}
}

@article{hartmann2006,
  author = {Hartmann, Michael J. and Brand{\~{a}}o, Fernando G. S. L. and Plenio, Martin B.},
  title = {Strongly interacting polaritons in coupled arrays of cavities},
  journal = {Nat. Phys.},
  volume = {2},
  number = {12},
  pages = {849-855},
  year = {2006},
  doi = {10.1038/nphys462},
  url = {https://doi.org/10.1038/nphys462},
  eprint = {quant-ph/0606097},
  archivePrefix = {arXiv}
}

@article{greentree2006,
  author = {Greentree, Andrew D. and Tahan, Charles and Cole, Jared H. and Hollenberg, Lloyd C. L.},
  title = {Quantum phase transitions of light},
  journal = {Nat. Phys.},
  volume = {2},
  number = {12},
  pages = {856-861},
  year = {2006},
  doi = {10.1038/nphys466},
  url = {https://doi.org/10.1038/nphys466},
  eprint = {cond-mat/0609050},
  archivePrefix = {arXiv},
  primaryClass = {cond-mat.other}
}

@article{angelakis2007,
  author = {Angelakis, Dimitris G. and Santos, Marcelo Franca and Bose, Sougato},
  title = {Photon-blockade-induced {Mott} transitions and {XY} spin models in coupled cavity arrays},
  journal = {Phys. Rev. A},
  volume = {76},
  number = {3},
  pages = {031805},
  year = {2007},
  doi = {10.1103/PhysRevA.76.031805},
  url = {https://doi.org/10.1103/PhysRevA.76.031805},
  eprint = {quant-ph/0606159},
  archivePrefix = {arXiv}
}

@article{ruggenthaler2023,
  author = {Ruggenthaler, Michael and Sidler, Dominik and Rubio, Angel},
  title = {Understanding Polaritonic Chemistry from Ab Initio Quantum Electrodynamics},
  journal = {Chem. Rev.},
  volume = {123},
  number = {19},
  pages = {11191-11229},
  year = {2023},
  doi = {10.1021/acs.chemrev.2c00788},
  url = {https://doi.org/10.1021/acs.chemrev.2c00788},
  eprint = {2211.04241},
  archivePrefix = {arXiv},
  primaryClass = {quant-ph}
}

@article{rokaj2018,
  author = {Rokaj, Vasil and Welakuh, Davis M. and Ruggenthaler, Michael and Rubio, Angel},
  title = {Light-matter interaction in the long-wavelength limit: no ground-state without dipole
           self-energy},
  journal = {J. Phys. B: At. Mol. Opt. Phys.},
  volume = {51},
  number = {3},
  pages = {034005},
  year = {2018},
  doi = {10.1088/1361-6455/aa9c99},
  url = {https://doi.org/10.1088/1361-6455/aa9c99},
  eprint = {1807.03635},
  archivePrefix = {arXiv},
  primaryClass = {quant-ph}
}

@article{chiari2025,
  author = {Chiari, Even and Makhlouf, Wafa and Pepe, Lucie and Koridon, Emiel and Klein, Johanna
            and others},
  title = {Ab initio polaritonic chemistry on diverse quantum computing platforms: Ansatz circuit
           design for qubit, qudit, and hybrid qubit-qumode architectures},
  journal = {Phys. Rev. A},
  volume = {112},
  number = {5},
  pages = {052433},
  year = {2025},
  doi = {10.1103/1l5j-dfh4},
  url = {https://doi.org/10.1103/1l5j-dfh4},
  eprint = {2506.12504},
  archivePrefix = {arXiv},
  primaryClass = {quant-ph}
}

@article{sun2018,
  author = {Sun, Qiming and Berkelbach, Timothy C. and Blunt, Nick S. and Booth, George H. and Guo,
            Sheng and others},
  title = {{PySCF}: the {Python}-based simulations of chemistry framework},
  journal = {WIREs Comput. Mol. Sci.},
  volume = {8},
  number = {1},
  pages = {e1340},
  year = {2018},
  doi = {10.1002/wcms.1340},
  url = {https://doi.org/10.1002/wcms.1340},
  eprint = {1701.08223},
  archivePrefix = {arXiv},
  primaryClass = {physics.chem-ph}
}

@article{hotadapt2025,
  author = {Grimsley, Harper R. and Evangelista, Francesco A.},
  title = {Thermal Weight Determination and Interstate Coupling in State-Averaged {ADAPT-VQE}},
  journal = {J. Chem. Theory Comput.},
  volume = {21},
  number = {24},
  pages = {12557-12572},
  year = {2025},
  doi = {10.1021/acs.jctc.5c01313},
  url = {https://doi.org/10.1021/acs.jctc.5c01313}
}

@article{liu2026hybrid,
  author = {Liu, Yuan and Singh, Shraddha and Smith, Kevin C. and Crane, Eleanor and Martyn, John M.
            and others},
  title = {Hybrid Oscillator-Qubit Quantum Processors: Instruction Set Architectures, Abstract
           Machine Models, and Applications},
  journal = {PRX Quantum},
  volume = {7},
  number = {1},
  pages = {010201},
  year = {2026},
  doi = {10.1103/4rf7-9tfx},
  url = {https://doi.org/10.1103/4rf7-9tfx},
  eprint = {2407.10381},
  archivePrefix = {arXiv},
  primaryClass = {quant-ph}
}

@article{ale2025qed,
  author = {Ale, Victor and Rainaldi, Tommaso and Rico, Enrique and Ringer, Felix and Siopsis,
            George},
  title = {Simulating quantum electrodynamics in 2+1 dimensions with qubits and qumodes},
  journal = {J. High Energy Phys.},
  volume = {2026},
  number = {4},
  pages = {122},
  year = {2026},
  doi = {10.1007/JHEP04(2026)122},
  url = {https://doi.org/10.1007/JHEP04(2026)122},
  eprint = {2511.14506},
  archivePrefix = {arXiv},
  primaryClass = {quant-ph}
}

@misc{ale2026gkp,
  ids = {Ale:2026hqe},
  author = {Ale, Victor and Rainaldi, Tommaso and Rico, Enrique and Ringer, Felix and Siopsis,
            George},
  title = {Encoding Compact {U(1)} Gauge Fields in Bosonic Modes with {GKP} Stabilization},
  year = {2026},
  url = {https://arxiv.org/abs/2609.00167},
  eprint = {2609.00167},
  archivePrefix = {arXiv},
  primaryClass = {quant-ph}
}

@article{davoudi2021phonon,
  author = {Davoudi, Zohreh and Linke, Norbert M. and Pagano, Guido},
  title = {Toward simulating quantum field theories with controlled phonon-ion dynamics: A hybrid
           analog-digital approach},
  journal = {Phys. Rev. Res.},
  volume = {3},
  number = {4},
  pages = {043072},
  year = {2021},
  doi = {10.1103/PhysRevResearch.3.043072},
  url = {https://doi.org/10.1103/PhysRevResearch.3.043072},
  eprint = {2104.09346},
  archivePrefix = {arXiv},
  primaryClass = {quant-ph}
}

@article{than2026spinphonon,
  ids = {Than:2025gso},
  author = {Than, Anton T. and Kadam, Saurabh V. and Vikramaditya, Vinay and Nguyen, Nhung H. and
            Liu, Xingxin and others},
  title = {Quantum field theory dynamics on a spin-phonon quantum computer},
  journal = {Nat. Phys.},
  volume = {22},
  number = {10},
  pages = {1557-1564},
  year = {2026},
  doi = {10.1038/s41567-026-03402-4},
  url = {https://doi.org/10.1038/s41567-026-03402-4},
  eprint = {2509.11477},
  archivePrefix = {arXiv},
  primaryClass = {quant-ph},
  reportNumber = {UMD-PP-025-05, IQuS@UW-21-107}
}

@misc{chalermpusitarak2025fourier,
  author = {Chalermpusitarak, Teerawat and Schwennicke, Kai and Kassal, Ivan and Tan, Ting Rei},
  title = {Programmable generation of arbitrary continuous-variable anharmonicities and nonlinear
           couplings},
  year = {2025},
  url = {https://arxiv.org/abs/2511.22286},
  eprint = {2511.22286},
  archivePrefix = {arXiv},
  primaryClass = {quant-ph}
}

@article{rainaldi2026trig,
  author = {Rainaldi, Tommaso and Ale, Victor and Grau, Matt and Kharzeev, Dmitri and Rico, Enrique
            and others},
  title = {Trigonometric continuous-variable gates and hybrid quantum simulations of the
           {sine-Gordon} model},
  journal = {J. High Energy Phys.},
  volume = {2026},
  number = {3},
  pages = {125},
  year = {2026},
  doi = {10.1007/JHEP03(2026)125},
  url = {https://doi.org/10.1007/JHEP03(2026)125},
  eprint = {2512.19582},
  archivePrefix = {arXiv},
  primaryClass = {quant-ph}
}

@article{farrell2024scadapt,
  author = {Farrell, Roland C. and Illa, Marc and Ciavarella, Anthony N. and Savage, Martin J.},
  title = {Scalable Circuits for Preparing Ground States on Digital Quantum Computers: The
           {Schwinger} Model Vacuum on 100 Qubits},
  journal = {PRX Quantum},
  volume = {5},
  number = {2},
  pages = {020315},
  year = {2024},
  doi = {10.1103/PRXQuantum.5.020315},
  url = {https://doi.org/10.1103/PRXQuantum.5.020315},
  eprint = {2308.04481},
  archivePrefix = {arXiv},
  primaryClass = {quant-ph}
}

@article{tang2021qubitadapt,
  author = {Tang, Ho Lun and Shkolnikov, V. O. and Barron, George S. and Grimsley, Harper R. and
            Mayhall, Nicholas J. and others},
  title = {{Qubit-ADAPT-VQE}: An Adaptive Algorithm for Constructing Hardware-Efficient
           Ans{\"{a}}tze on a Quantum Processor},
  journal = {PRX Quantum},
  volume = {2},
  number = {2},
  pages = {020310},
  year = {2021},
  doi = {10.1103/PRXQuantum.2.020310},
  url = {https://doi.org/10.1103/PRXQuantum.2.020310},
  eprint = {1911.10205},
  archivePrefix = {arXiv},
  primaryClass = {quant-ph}
}

@article{martyn2019,
  author = {Martyn, John and Swingle, Brian},
  title = {Product spectrum ansatz and the simplicity of thermal states},
  journal = {Phys. Rev. A},
  volume = {100},
  number = {3},
  pages = {032107},
  year = {2019},
  doi = {10.1103/PhysRevA.100.032107},
  url = {https://doi.org/10.1103/PhysRevA.100.032107},
  eprint = {1812.01015},
  archivePrefix = {arXiv},
  primaryClass = {cond-mat.str-el}
}

@article{consiglio2024,
  author = {Consiglio, Mirko and Settino, Jacopo and Giordano, Andrea and Mastroianni, Carlo and
            Plastina, Francesco and others},
  title = {Variational {Gibbs} state preparation on noisy intermediate-scale quantum devices},
  journal = {Phys. Rev. A},
  volume = {110},
  number = {1},
  pages = {012445},
  year = {2024},
  doi = {10.1103/PhysRevA.110.012445},
  url = {https://doi.org/10.1103/PhysRevA.110.012445},
  eprint = {2303.11276},
  archivePrefix = {arXiv},
  primaryClass = {quant-ph}
}

@article{wang2021thermal,
  author = {Wang, Youle and Li, Guangxi and Wang, Xin},
  title = {Variational Quantum {Gibbs} State Preparation with a Truncated {Taylor} Series},
  journal = {Phys. Rev. Applied},
  volume = {16},
  number = {5},
  pages = {054035},
  year = {2021},
  doi = {10.1103/PhysRevApplied.16.054035},
  url = {https://doi.org/10.1103/PhysRevApplied.16.054035},
  eprint = {2005.08797},
  archivePrefix = {arXiv},
  primaryClass = {quant-ph}
}

@article{gao2019exchange,
  author = {Gao, Yvonne Y. and Lester, Brian J. and Chou, Kevin S. and Frunzio, Luigi and Devoret,
            Michel H. and others},
  title = {Entanglement of bosonic modes through an engineered exchange interaction},
  journal = {Nature},
  volume = {566},
  number = {7745},
  pages = {509-512},
  year = {2019},
  doi = {10.1038/s41586-019-0970-4},
  url = {https://doi.org/10.1038/s41586-019-0970-4},
  eprint = {1806.07401},
  archivePrefix = {arXiv},
  primaryClass = {quant-ph}
}

@article{chapman2023beamsplitter,
  author = {Chapman, Benjamin J. and de Graaf, Stijn J. and Xue, Sophia H. and Zhang, Yaxing and
            Teoh, James and others},
  title = {High-On-Off-Ratio Beam-Splitter Interaction for Gates on Bosonically Encoded Qubits},
  journal = {PRX Quantum},
  volume = {4},
  number = {2},
  pages = {020355},
  year = {2023},
  doi = {10.1103/PRXQuantum.4.020355},
  url = {https://doi.org/10.1103/PRXQuantum.4.020355},
  eprint = {2212.11929},
  archivePrefix = {arXiv},
  primaryClass = {quant-ph}
}

@article{eickbusch2022universal,
  author = {Eickbusch, Alec and Sivak, Volodymyr and Ding, Andy Z. and Elder, Salvatore S. and Jha,
            Shantanu R. and others},
  title = {Fast universal control of an oscillator with weak dispersive coupling to a qubit},
  journal = {Nat. Phys.},
  volume = {18},
  number = {12},
  pages = {1464-1469},
  year = {2022},
  doi = {10.1038/s41567-022-01776-9},
  url = {https://doi.org/10.1038/s41567-022-01776-9},
  eprint = {2111.06414},
  archivePrefix = {arXiv},
  primaryClass = {quant-ph}
}

@article{yalouz2021,
  author = {Yalouz, Saad and Senjean, Bruno and Miatto, Filippo and Dunjko, Vedran},
  title = {Encoding strongly-correlated many-boson wavefunctions on a photonic quantum computer:
           application to the attractive {Bose-Hubbard} model},
  journal = {Quantum},
  volume = {5},
  pages = {572},
  year = {2021},
  doi = {10.22331/q-2021-11-08-572},
  url = {https://doi.org/10.22331/q-2021-11-08-572},
  eprint = {2103.15021},
  archivePrefix = {arXiv},
  primaryClass = {quant-ph}
}

@article{fisher1989,
  author = {Fisher, Matthew P. A. and Weichman, Peter B. and Grinstein, G. and Fisher, Daniel S.},
  title = {Boson localization and the superfluid-insulator transition},
  journal = {Phys. Rev. B},
  volume = {40},
  number = {1},
  pages = {546-570},
  year = {1989},
  doi = {10.1103/PhysRevB.40.546},
  url = {https://doi.org/10.1103/PhysRevB.40.546}
}

@article{RothBurnett2004,
  author = {Roth, Robert and Burnett, Keith},
  title = {Dynamic structure factor of ultracold {Bose} and {Fermi} gases in optical lattices},
  journal = {J. Phys. B: At. Mol. Opt. Phys.},
  volume = {37},
  number = {19},
  pages = {3893-3907},
  year = {2004},
  doi = {10.1088/0953-4075/37/19/009},
  url = {https://doi.org/10.1088/0953-4075/37/19/009}
}

@article{VasicVucicevic2024,
  author = {Vasi{\'{c}}, Ivana and Vu{\v{c}}i{\v{c}}evi{\'{c}}, Jak{\v{s}}a},
  title = {Conductivity in the {Bose-Hubbard} model at high temperatures},
  journal = {Phys. Rev. B},
  volume = {110},
  number = {6},
  pages = {064501},
  year = {2024},
  doi = {10.1103/PhysRevB.110.064501},
  url = {https://doi.org/10.1103/PhysRevB.110.064501}
}

@article{Flick2017QEDChemistry,
  author = {Flick, Johannes and Ruggenthaler, Michael and Appel, Heiko and Rubio, Angel},
  title = {Atoms and molecules in cavities, from weak to strong coupling in quantum-electrodynamics
           ({QED}) chemistry},
  journal = {Proc. Natl. Acad. Sci. U.S.A.},
  volume = {114},
  number = {12},
  pages = {3026-3034},
  year = {2017},
  doi = {10.1073/pnas.1615509114},
  url = {https://doi.org/10.1073/pnas.1615509114}
}

@article{saner_aharonovbohm_2026,
  author = {Saner, S. and B{\u a}z{\u a}van, O. and Webb, D. J. and Araneda, G. and Ballance, C. J.
            and others},
  title = {{Aharonov-Bohm} interference in a {$\mathbb{Z}_2$} lattice gauge theory on a hybrid
           qubit-oscillator quantum computer},
  journal = {Nat. Phys.},
  volume = {22},
  number = {10},
  pages = {1565-1571},
  year = {2026},
  doi = {10.1038/s41567-026-03400-6},
  url = {https://doi.org/10.1038/s41567-026-03400-6}
}

@article{crane_hybrid_2026,
  author = {Crane, Eleanor and Smith, Kevin C. and Tomesh, Teague and Eickbusch, Alec and Martyn,
            John M. and others},
  title = {Hybrid oscillator-qubit quantum processors: Simulating fermions, bosons, and gauge
           fields},
  journal = {Phys. Rev. X},
  volume = {16},
  number = {4},
  pages = {041008},
  year = {2026},
  doi = {10.1103/s5bn-z4jq},
  url = {https://doi.org/10.1103/s5bn-z4jq}
}

@article{virtanen_scipy_2020,
  author = {Virtanen, Pauli and Gommers, Ralf and Oliphant, Travis E. and Haberland, Matt and Reddy,
            Tyler and others},
  title = {{SciPy} 1.0: Fundamental algorithms for scientific computing in {Python}},
  journal = {Nat. Methods},
  volume = {17},
  number = {3},
  pages = {261-272},
  year = {2020},
  doi = {10.1038/s41592-019-0686-2},
  url = {https://doi.org/10.1038/s41592-019-0686-2},
  eprint = {1907.10121},
  archivePrefix = {arXiv},
  primaryClass = {cs.MS}
}

@article{RobertsPRL2016,
  author = {Roberts, Daniel A. and Swingle, Brian},
  title = {{Lieb-Robinson} Bound and the Butterfly Effect in Quantum Field Theories},
  journal = {Phys. Rev. Lett.},
  volume = {117},
  number = {9},
  pages = {091602},
  year = {2016},
  doi = {10.1103/PhysRevLett.117.091602},
  url = {https://doi.org/10.1103/PhysRevLett.117.091602}
}

@article{MaldacenaJHEP2016,
  author = {Maldacena, Juan and Shenker, Stephen H. and Stanford, Douglas},
  title = {A bound on chaos},
  journal = {J. High Energy Phys.},
  volume = {2016},
  number = {8},
  pages = {106},
  year = {2016},
  doi = {10.1007/JHEP08(2016)106},
  url = {https://doi.org/10.1007/JHEP08(2016)106}
}

@article{ShenkerJHEP2014,
  author = {Shenker, Stephen H. and Stanford, Douglas},
  title = {Black holes and the butterfly effect},
  journal = {J. High Energy Phys.},
  volume = {2014},
  number = {3},
  pages = {067},
  year = {2014},
  doi = {10.1007/JHEP03(2014)067},
  url = {https://doi.org/10.1007/JHEP03(2014)067}
}

@article{Lantagne-HurtubisePRR2020,
  author = {Lantagne-Hurtubise, {\'E}tienne and Plugge, Stephan and Can, Oguzhan and Franz, Marcel},
  title = {Diagnosing quantum chaos in many-body systems using entanglement as a resource},
  journal = {Phys. Rev. Res.},
  volume = {2},
  number = {1},
  pages = {013254},
  year = {2020},
  doi = {10.1103/PhysRevResearch.2.013254},
  url = {https://doi.org/10.1103/PhysRevResearch.2.013254}
}

@article{SundarNJoP2022,
  author = {Sundar, Bhuvanesh and Elben, Andreas and Joshi, Lata Kh and Zache, Torsten V},
  title = {Proposal for measuring out-of-time-ordered correlators at finite temperature with coupled
           spin chains},
  journal = {New J. Phys.},
  volume = {24},
  number = {2},
  pages = {023037},
  year = {2022},
  doi = {10.1088/1367-2630/ac5002},
  url = {https://doi.org/10.1088/1367-2630/ac5002}
}

@article{GreenPRL2022,
  author = {Green, Alaina M. and Elben, A. and Huerta Alderete, C. and Joshi, Lata Kh and Nguyen,
            Nhung H. and others},
  title = {Experimental Measurement of Out-of-Time-Ordered Correlators at Finite Temperature},
  journal = {Phys. Rev. Lett.},
  volume = {128},
  number = {14},
  pages = {140601},
  year = {2022},
  doi = {10.1103/PhysRevLett.128.140601},
  url = {https://doi.org/10.1103/PhysRevLett.128.140601}
}

@article{Shkolnikov2023,
  author = {Shkolnikov, V. O. and Mayhall, Nicholas J. and Economou, Sophia E. and Barnes, Edwin},
  title = {Avoiding symmetry roadblocks and minimizing the measurement overhead of adaptive
           variational quantum eigensolvers},
  journal = {Quantum},
  volume = {7},
  pages = {1040},
  year = {2023},
  doi = {10.22331/q-2023-06-12-1040},
  eprint = {2109.05340},
  archivePrefix = {arXiv},
  primaryClass = {quant-ph}
}

@misc{Ramoa2026,
  author = {Ram{\^o}a, Mafalda and Santos, Luis Paulo and Mayhall, Nicholas J. and Barnes, Edwin and
            Economou, Sophia E.},
  title = {Co-Designed Adaptive Quantum State Preparation Protocols},
  year = {2026},
  url = {https://arxiv.org/abs/2601.20681},
  eprint = {2601.20681},
  archivePrefix = {arXiv},
  primaryClass = {quant-ph}
}

@article{Sawaya2020QuditEncoding,
  author = {Sawaya, Nicolas P. D. and Menke, Tim and Kyaw, Thi Ha and Johri, Sonika and
            Aspuru-Guzik, Al{\'a}n and others},
  title = {Resource-efficient digital quantum simulation of {$d$}-level systems for photonic,
           vibrational, and spin-{$s$} {Hamiltonians}},
  journal = {npj Quantum Inf.},
  volume = {6},
  pages = {49},
  year = {2020},
  doi = {10.1038/s41534-020-0278-0},
  eprint = {1909.12847},
  archivePrefix = {arXiv},
  primaryClass = {quant-ph}
}

@article{Somma:2001kjh,
  author = {Somma, R. and Ortiz, G. and Gubernatis, J. E. and Knill, E. and Laflamme, R.},
  title = {{Simulating physical phenomena by quantum networks}},
  journal = {Phys. Rev. A},
  volume = {65},
  number = {4},
  pages = {042323},
  year = {2002},
  doi = {10.1103/PhysRevA.65.042323},
  eprint = {quant-ph/0108146},
  archivePrefix = {arXiv}
}

@article{Sun:2020dzq,
  author = {Sun, Shi-Ning and Motta, Mario and Tazhigulov, Ruslan N. and Tan, Adrian T. K. and Chan,
            Garnet Kin-Lic and others},
  title = {{Quantum computation of finite-temperature static and dynamical properties of spin
           systems using quantum imaginary time evolution}},
  journal = {PRX Quantum},
  volume = {2},
  number = {1},
  pages = {010317},
  year = {2021},
  doi = {10.1103/PRXQuantum.2.010317},
  eprint = {2009.03542},
  archivePrefix = {arXiv},
  primaryClass = {quant-ph}
}

@article{Cohen:2021imf,
  author = {Cohen, Thomas D. and Lamm, Henry and Lawrence, Scott and Yamauchi, Yukari},
  collaboration = {NuQS},
  title = {{Quantum algorithms for transport coefficients in gauge theories}},
  journal = {Phys. Rev. D},
  volume = {104},
  number = {9},
  pages = {094514},
  year = {2021},
  doi = {10.1103/PhysRevD.104.094514},
  eprint = {2104.02024},
  archivePrefix = {arXiv},
  primaryClass = {hep-lat},
  reportNumber = {FERMILAB-PUB-21-091-T}
}

@article{Ding2026Thermal,
  author = {Ding, Zhiyan and Zhan, Yongtao and Preskill, John and Lin, Lin},
  title = {Simple and efficient end-to-end quantum thermal and ground state preparation},
  journal = {Nat. Phys.},
  volume = {22},
  number = {10},
  pages = {1679-1683},
  year = {2026},
  doi = {10.1038/s41567-026-03389-y},
  eprint = {2508.05703},
  archivePrefix = {arXiv},
  primaryClass = {quant-ph}
}

@misc{Farrell2026Thermal,
  author = {Farrell, Roland C. and Zhan, Yongtao and Katschke, Lucas and Pollet, Lode and Rosen,
            Ilan T. and others},
  title = {Preparing thermal states of frustrated quantum spin systems using 139 qubits},
  year = {2026},
  url = {https://arxiv.org/abs/2605.26245},
  eprint = {2605.26245},
  archivePrefix = {arXiv},
  primaryClass = {quant-ph}
}

@article{Shende:2006onn,
  author = {Shende, Vivek V. and Bullock, Stephen S. and Markov, Igor L.},
  title = {{Synthesis of quantum-logic circuits}},
  journal = {IEEE Trans. Comput.-Aided Des. Integr. Circuits Syst.},
  volume = {25},
  number = {6},
  pages = {1000-1010},
  year = {2006},
  doi = {10.1109/TCAD.2005.855930},
  eprint = {quant-ph/0406176},
  archivePrefix = {arXiv}
}

@article{DiMatteo:2020dhe,
  author = {Di Matteo, Olivia and McCoy, Anna and Gysbers, Peter and Miyagi, Takayuki and Woloshyn,
            R. M. and others},
  title = {{Improving Hamiltonian encodings with the Gray code}},
  journal = {Phys. Rev. A},
  volume = {103},
  number = {4},
  pages = {042405},
  year = {2021},
  doi = {10.1103/PhysRevA.103.042405},
  eprint = {2008.05012},
  archivePrefix = {arXiv},
  primaryClass = {quant-ph}
}

@article{Macridin:2018oli,
  author = {Macridin, Alexandru and Spentzouris, Panagiotis and Amundson, James and Harnik, Roni},
  title = {{Digital quantum computation of fermion-boson interacting systems}},
  journal = {Phys. Rev. A},
  volume = {98},
  number = {4},
  pages = {042312},
  year = {2018},
  doi = {10.1103/PhysRevA.98.042312},
  eprint = {1805.09928},
  archivePrefix = {arXiv},
  primaryClass = {quant-ph},
  reportNumber = {FERMILAB-PUB-18-215-CD-T}
}

@article{Krol:2021jpg,
  author = {Krol, A. M. and Sarkar, A. and Ashraf, I. and Al-Ars, Z. and Bertels, K.},
  title = {{Efficient decomposition of unitary matrices in quantum circuit compilers}},
  journal = {Appl. Sci.},
  volume = {12},
  pages = {759},
  year = {2022},
  doi = {10.3390/app12020759},
  eprint = {2101.02993},
  archivePrefix = {arXiv},
  primaryClass = {quant-ph}
}

@article{zhu2024optimizing,
  author = {Zhu, Linghua and Liang, Senwei and Yang, Chao and Li, Xiaosong},
  title = {Optimizing Shot Assignment in Variational Quantum Eigensolver Measurement},
  journal = {J. Chem. Theory Comput.},
  volume = {20},
  number = {6},
  pages = {2390-2403},
  year = {2024},
  doi = {10.1021/acs.jctc.3c01113},
  url = {https://doi.org/10.1021/acs.jctc.3c01113},
  eprint = {2307.06504},
  archivePrefix = {arXiv},
  primaryClass = {quant-ph}
}

@misc{dai2026stratified,
  author = {Dai, Joshua W. and Koczor, B{\'a}lint},
  title = {Stratified Sampling for Quasi-Probability Decompositions},
  year = {2026},
  url = {https://arxiv.org/abs/2602.11245},
  eprint = {2602.11245},
  archivePrefix = {arXiv},
  primaryClass = {quant-ph}
}

@misc{warren2022adaptivevariationalalgorithmsquantum,
  author = {Ada Warren and Linghua Zhu and Nicholas J. Mayhall and Edwin Barnes and Sophia E.
            Economou},
  title = {Adaptive variational algorithms for quantum {Gibbs} state preparation},
  year = {2022},
  url = {https://arxiv.org/abs/2203.12757},
  eprint = {2203.12757},
  archivePrefix = {arXiv},
  primaryClass = {quant-ph}
}

@misc{lloyd2000hybridquantumcomputing,
  author = {Seth Lloyd},
  title = {Hybrid quantum computing},
  year = {2000},
  url = {https://arxiv.org/abs/quant-ph/0008057},
  eprint = {quant-ph/0008057},
  archivePrefix = {arXiv}
}

@article{PhysRevX.14.011055,
  author = {Diringer, Asaf A. and Blumenthal, Eliya and Grinberg, Avishay and Jiang, Liang and
            Hacohen-Gourgy, Shay},
  title = {Conditional-not Displacement: Fast Multioscillator Control with a Single Qubit},
  journal = {Phys. Rev. X},
  volume = {14},
  number = {1},
  pages = {011055},
  year = {2024},
  doi = {10.1103/PhysRevX.14.011055},
  url = {https://doi.org/10.1103/PhysRevX.14.011055}
}

@misc{chen2023efficient,
  author = {Chen, Chi-Fang and Kastoryano, Michael J. and Gily{\'e}n, Andr{\'a}s},
  title = {An efficient and exact noncommutative quantum {Gibbs} sampler},
  year = {2023},
  url = {https://arxiv.org/abs/2311.09207},
  eprint = {2311.09207},
  archivePrefix = {arXiv},
  primaryClass = {quant-ph}
}

@article{liu2021betavqe,
  author = {Liu, Jin-Guo and Mao, Liang and Zhang, Pan and Wang, Lei},
  title = {Solving quantum statistical mechanics with variational autoregressive networks and
           quantum circuits},
  journal = {Mach. Learn.: Sci. Technol.},
  volume = {2},
  number = {2},
  pages = {025011},
  year = {2021},
  doi = {10.1088/2632-2153/aba19d}
}

@misc{guo2024concurrentvqe,
      title={Concurrent VQE for Simulating Excited States of the Schwinger Model}, 
      author={Yibin Guo and Takis Angelides and Karl Jansen and Stefan Kühn},
      year={2024},
      eprint={2407.15629},
      archivePrefix={arXiv},
      primaryClass={quant-ph},
      url={https://arxiv.org/abs/2407.15629}, 
}

@article{grimsley2025more,
  author = {Grimsley, Harper R. and Evangelista, Francesco A.},
  title = {Challenging excited states from adaptive quantum eigensolvers: subspace expansions vs.
           state-averaged strategies},
  journal = {Quantum Sci. Technol.},
  volume = {10},
  number = {2},
  pages = {025003},
  year = {2025},
  doi = {10.1088/2058-9565/ad9fa2}
}

@article{vishveshwara2021paired,
  author = {Vishveshwara, Smitha and Weld, David M.},
  title = {{$\mathbb{Z}_2$} phases and {Majorana} spectroscopy in paired {Bose-Hubbard} chains},
  journal = {Phys. Rev. A},
  volume = {103},
  number = {5},
  pages = {L051301},
  year = {2021},
  doi = {10.1103/PhysRevA.103.L051301}
}

@article{peruzzo2014variational,
  author = {Peruzzo, Alberto and McClean, Jarrod and Shadbolt, Peter and Yung, Man-Hong and Zhou,
            Xiao-Qi and others},
  title = {A variational eigenvalue solver on a photonic quantum processor},
  journal = {Nat. Commun.},
  volume = {5},
  pages = {4213},
  year = {2014},
  doi = {10.1038/ncomms5213}
}

@article{Skolik:2020jvn,
  author = {Skolik, Andrea and McClean, Jarrod R. and Mohseni, Masoud and van der Smagt, Patrick and
            Leib, Martin},
  title = {{Layerwise learning for quantum neural networks}},
  journal = {Quantum Mach. Intell.},
  volume = {3},
  number = {1},
  pages = {5},
  year = {2021},
  doi = {10.1007/s42484-020-00036-4},
  eprint = {2006.14904},
  archivePrefix = {arXiv},
  primaryClass = {quant-ph}
}

@article{nakanishi2019subspace,
  author = {Nakanishi, Ken M. and Mitarai, Kosuke and Fujii, Keisuke},
  title = {Subspace-search variational quantum eigensolver for excited states},
  journal = {Phys. Rev. Res.},
  volume = {1},
  number = {3},
  pages = {033062},
  year = {2019},
  doi = {10.1103/PhysRevResearch.1.033062},
  url = {https://doi.org/10.1103/PhysRevResearch.1.033062}
}

@article{chen2025efficient,
  author = {Chen, Chi-Fang and Kastoryano, Michael and Brand{\~a}o, Fernando G. S. L. and
            Gily{\'e}n, Andr{\'a}s},
  title = {Efficient quantum thermal simulation},
  journal = {Nature},
  volume = {646},
  number = {8085},
  pages = {561-566},
  year = {2025},
  doi = {10.1038/s41586-025-09583-x}
}
\end{document}